\documentclass[aps,prx,twocolumn,footinbib,longbibliography]{revtex4-2}
\usepackage{amsmath}
\usepackage{amssymb}
\usepackage{tikz}
\usepackage{graphicx}
\usepackage{booktabs}
\usepackage{dcolumn}
\usepackage{bm}
\usepackage{epsfig}
\usepackage{psfrag}
\usepackage{color}
\usepackage{xcolor}
\usepackage{gensymb}
\usepackage{hyperref}
\usepackage[T1]{fontenc}
\usepackage[normalem]{ulem}
\usepackage{subcaption}
\usepackage{ragged2e}
\usepackage[compatibility=false]{caption}

\newcommand{\vsev}[1]{\textbf{#1}}
\begin{document}
\title{Complex-Plane Resonance Statistics Reveal Hidden Time-Reversal Symmetry Breaking in Open Chaotic Systems}
\author{Afshin Akhshani}
\email{akhshani@ifpan.edu.pl}
\thanks{Corresponding author.}
\author{Ma{\l}gorzata Bia{\l}ous}
\author{Leszek Sirko}
\email{sirko@ifpan.edu.pl}
\thanks{Corresponding author.}
\affiliation{Institute of Physics, Polish Academy of Sciences, Aleja Lotnik\'{o}w 32/46, 02-668 Warsaw, Poland}
\date{\today}
\begin{abstract} 
Resonances of open chaotic systems are the complex eigenvalues of a non-Hermitian effective Hamiltonian. Nevertheless, their spectral statistics are often analyzed using only the resonance positions along the real axis. We demonstrate that such a simplified approach can lead to erroneous conclusions about the time-reversal symmetry of a system. To this end, we experimentally and numerically investigate a quantum graphs wave simulator consisting of a microwave network with a circulator that breaks time-reversal ($\mathcal T$) invariance. We show that its real-axis spectral statistics can mimic those of an incorrect symmetry class. In the dissipationless limit, the spectral statistics of the closed network follow the Gaussian unitary ensemble (GUE), as expected for a system with broken $\mathcal T$ symmetry. However, this behavior changes when internal absorption is introduced and the network is opened. Although the breaking of $\mathcal T$ invariance is confirmed by the elastic enhancement factor, the spectral statistics, such as the nearest-neighbor spacing distribution, become close to that of the Gaussian orthogonal ensemble (GOE). We show that this apparent discrepancy is a manifestation of weak non-Hermiticity, for which no closed-form expression for the level-spacing statistics is available. To identify the correct symmetry class, we therefore compare the data with Monte Carlo ensembles of effective Hamiltonians belonging to classes A and AI$^{\dagger}$, corresponding to systems without and with $\mathcal T$ invariance, respectively.  We focus on observables that cannot be reproduced by uncorrelated resonances. Our analysis assigns the measured resonances to class A and rules out class AI$^{\dagger}$. In particular, numerical spectra generated for systems of class A are never misidentified as class AI$^{\dagger}$. Moreover, the class-A ensembles reproduce the measured real-part gap ratio, demonstrating that the GOE-like statistics observed along the real axis are compatible with the projection of class-A resonances onto that axis. Our results demonstrate that complex-plane resonance statistics provide essential information for identifying the symmetry class of open chaotic systems that may remain hidden in conventional real-axis analyses.
\end{abstract}

\bigskip
\maketitle
\section{Introduction}
 
The statistical properties of energy spectra provide a powerful diagnostic of the underlying dynamics of complex quantum systems: classically integrable systems exhibit Poissonian level statistics, whereas classically chaotic systems display the eigenvalue correlations of random-matrix theory (RMT)~\cite{Wigner1955,Haake2010,Stockmann2006}. By the Bohigas--Giannoni--Schmit conjecture~\cite{Bohigas1984}, closed chaotic systems follow the Wigner--Dyson classes set by the discrete symmetries of the Hermitian Hamiltonian: the Gaussian orthogonal (GOE, $\beta=1$), unitary (GUE, $\beta=2$), and symplectic (GSE, $\beta=4$) ensembles, corresponding respectively to time-reversal ($\mathcal{T}$) invariant systems, $\mathcal{T}$-broken systems, and $\mathcal{T}$-invariant systems with half-integer spin~\cite{Haake2010,Dietz2019a}. This framework, however, is defined for closed systems. Realistic systems are open and coupled to a continuum of scattering channels~\cite{Stockmann2006}. Their resonances are the complex eigenvalues of an effective non-Hermitian Hamiltonian $\hat{H}_{\mathrm{eff}}=\hat{H}_0-\frac{i}{2}\hat{W}\hat{W}^\dagger$, where $\hat W$ couples the internal states to the $M$ open channels~\cite{MahauxWeidenmuller1969,Mitchell2010,FyodorovSommers1997}, and they lie in the lower half of the complex plane.

The statistics of complex eigenvalues depend on the degree of non-Hermiticity, that is, on the size of the anti-Hermitian part of the matrix relative to its Hermitian part~\cite{Fyodorov1997,FyodorovSommers2003}. At weak non-Hermiticity the imaginary part of typical eigenvalues is of the order of the mean separation $\Delta_{\mathrm W}$ between neighboring eigenvalues along the real axis \cite{FyodorovSommers2003}. Their local bulk statistics are then considered universal. Among the symmetry classes of non-Hermitian matrices~\cite{Kawabata2019}, they form three universality classes~\cite{Hamazaki2020,Akemann2026}.
 One is that of the Ginibre ensembles~\cite{Ginibre1965} and includes class A, which has no symmetry; the other two are defined by transposition symmetry, which weakens or strengthens the effective repulsion between neighboring eigenvalues~\cite{Akemann2022}, and include class AI$^\dagger$ of complex symmetric matrices~\cite{Hamazaki2020}. These statistics are probed by the nearest-neighbor spacing distribution in the complex
plane~\cite{Akemann2019}, the complex spacing ratio (CSR)~\cite{Sa2020}, and the dissipative spectral form factor~\cite{Li2021}. The CSR has recently distinguished chaotic from integrable dynamics in dissipative quantum maps reconstructed on a superconducting processor~\cite{Wold2025}. At weak non-Hermiticity which occurs when the anti-Hermitian part is small, of relative order $N^{-1/2}$ with $N$ the matrix size, or when its rank is small compared with
$N$~\cite{Fyodorov1997,FyodorovSommers1997,FyodorovSommers2003}, the eigenvalues form a band along the real axis. Their correlations depend on the ratio of
the typical imaginary part to the mean spacing. They reduce to the
Wigner--Dyson statistics of the Hermitian part when this ratio vanishes and
approach those of strong non-Hermiticity only when it becomes
large~\cite{Fyodorov1997,FyodorovSommers2003}.

Open wave systems with internal weak dissipation (e.g., weak absorption in microwave networks) and a few channels belong to the regime of weak
non-Hermiticity~\cite{FyodorovSommers2003,Hul2004}. The resonance widths are then of the
order of the mean level spacing, and only for many open channels do the
statistics of the resonances approach those of strong
non-Hermiticity~\cite{FyodorovKhoruzhenko1999,FyodorovSommers2003,Ermann2026,Signor2025}. The symmetry classes are defined in both regimes. An open system with broken $\mathcal T$ invariance belongs to class A, whereas a $\mathcal T$-invariant system belongs to class AI$^\dagger$, since its effective Hamiltonian is complex
symmetric~\cite{Sommers1999,Hamazaki2020}; in the Hermitian limit the two classes reduce to the GUE and the GOE, respectively. At weak non-Hermiticity, however, the theory of the two classes is incomplete. For a fixed number of channels, all correlation functions of the resonances are known for class
A~\cite{FyodorovKhoruzhenko1999,FyodorovSommers2003,FyodorovSavin2026}, whereas for class AI$^\dagger$ only their density is known beyond a single channel~\cite{Sommers1999,FyodorovSavin2026}. In the narrow band, moreover, the complex spacing ratio no longer removes the local density, and even uncorrelated eigenvalues give anisotropic ratios~\cite{Akemann2026}. Measured spectra are, in addition, affected by absorption~\cite{Kuhl2008} and by unresolved resonances. A test of the symmetry class of an open wave system therefore requires reference ensembles of the effective Hamiltonian of both classes with the parameters of the
system, namely the number of channels, their coupling, the absorption, and the
fraction of unresolved resonances, and observables checked against
uncorrelated resonances.

Quantum graphs, introduced by Pauling~\cite{Pauling1936}, are paradigmatic
exactly solvable models for quantum chaos and complex wave dynamics~\cite{Kottos1997,Hul2004,Kottos2003,Gnutzmann2006,Lawniczak2010,Rehemanjiang2016,Lawniczak2023}. They are physically realized through microwave networks by virtue of the equivalence between the one-dimensional (1D) Schr\"odinger equation and the telegrapher's equations of microwave propagation~\cite{Hul2004,Hul2012}. Such networks have served as wave simulators of all three Wigner--Dyson classes. For example, the standard networks considered in this paper reproduce the GOE~\cite{Hul2004,Lawniczak2023}, while the GUE is
realized by inserting three-port microwave circulators that break $\mathcal{T}$ invariance through non-reciprocal phase shifts~\cite{Lawniczak2010,Bialous2016}. Graphs with attached leads are also models of chaotic scattering~\cite{Kottos2000}, and their resonance widths may show graph-specific deviations from RMT~\cite{KottosSchanz2004,Gnutzmann2013}. In microwave graphs, resonance
poles have been counted through complex time delays~\cite{Chen2021} and followed in the complex plane by harmonic inversion~\cite{Lu2024}. The short- and long-range spectral correlations of microwave networks, however, have so far been analyzed through the real parts of the resonances only.

Although each resonance is intrinsically 2D, characterized by a real frequency
and a width, this practice retains only the real parts and analyzes them as a
1D spectrum. The projection is not innocuous. It brings resonances of
different widths into near-coincidence on the real axis and weakens the level
repulsion~\cite{Fyodorov1998,Poli2012}. For an open graph with broken $\mathcal T$
invariance, the nearest-neighbor spacing distribution (NNSD) of the resonance
positions can therefore approach a GOE-like form. Real-axis statistics compared with the Wigner--Dyson ensembles then mimic a change of symmetry class; the class of the open graph has to be determined by comparison with non-Hermitian ensembles, from its resonances in the complex plane.

In this paper we combine experiment and numerical simulation to identify the symmetry class of an open $\mathcal T$-broken microwave graph from its resonances. The graph with internal absorption is coupled to two single-mode leads (channels) with a large transmission coefficient, $T_c=0.854$. Its resonances are nevertheless at weak non-Hermiticity, with a mean width of $0.75$ mean level spacings. In order to analyze this system, we first demonstrate that this graph, when considered as a closed system with no internal absorption, follows the GUE. When the graph is opened, the real-axis NNSD approaches a GOE-like form, whereas the elastic enhancement factor, $\mathcal{W}^{(2)}_2(\nu)\approx1$, which is evaluated from the continuous scattering matrix and therefore does not depend on missing levels, shows that $\mathcal T$ invariance remains broken~\cite{Lawniczak2010}. We resolve this contradiction in the complex plane. We compare the NNSD in the complex plane, moments of the CSR, and the real-part gap ratio with reference ensembles of the effective Hamiltonian of classes A and AI$^\dagger$ matched to the data, use only observables for which uncorrelated resonances cannot mimic class AI$^\dagger$, and evaluate the significance for the effective number of independent realizations, which we obtain from the persistence of the resonances. The measured spectra are assigned to class A and class AI$^\dagger$ is rejected; numerical spectra of the same graph, which belong to class A by construction, are never assigned to class AI$^\dagger$. The GOE-like
real-axis statistics are compatible with the projection of the class-A
resonance spectrum onto the real axis and do not require a restoration of
$\mathcal T$ invariance. The mean width of the complete resonance spectrum
obeys the Moldauer--Simonius relation, but the widths fluctuate much less than
RMT predicts at the measured coupling and cannot serve as a symmetry test. To our knowledge, this is the first test of the non-Hermitian symmetry class A
against class AI$^\dagger$ from the complex-plane spacing statistics of
measured scattering resonances.

The paper is organized as follows. Section~\ref{sec:experiment} describes the
experimental realization of the $\mathcal T$-broken microwave network.
Section~\ref{sec:theory} presents the secular equation and the statistical
methods for the real-axis and complex-plane analyses, including the reference
ensembles and the class assignment. Section~\ref{sec:results} presents the GUE baseline for the closed graph; the elastic enhancement factor and real-axis statistics for the open graph; and the complex-plane statistics, class assignment, resonance widths, and frequency dependence of the circulator vertex. Section~\ref{sec:conclusion}
summarizes our findings and concludes. Appendix~\ref{app:neff} obtains the effective number of independent realizations from the persistence of the resonances and gives the class
assignment for other values of it; Appendix~\ref{app:widths} gives the
analysis of the resonance widths.

\section{Experiment} \label{sec:experiment}

\begin{figure*}
    \begin{center}
            \rotatebox{0}{\includegraphics[width=0.9\textwidth,
                   height=0.9\textheight, keepaspectratio]{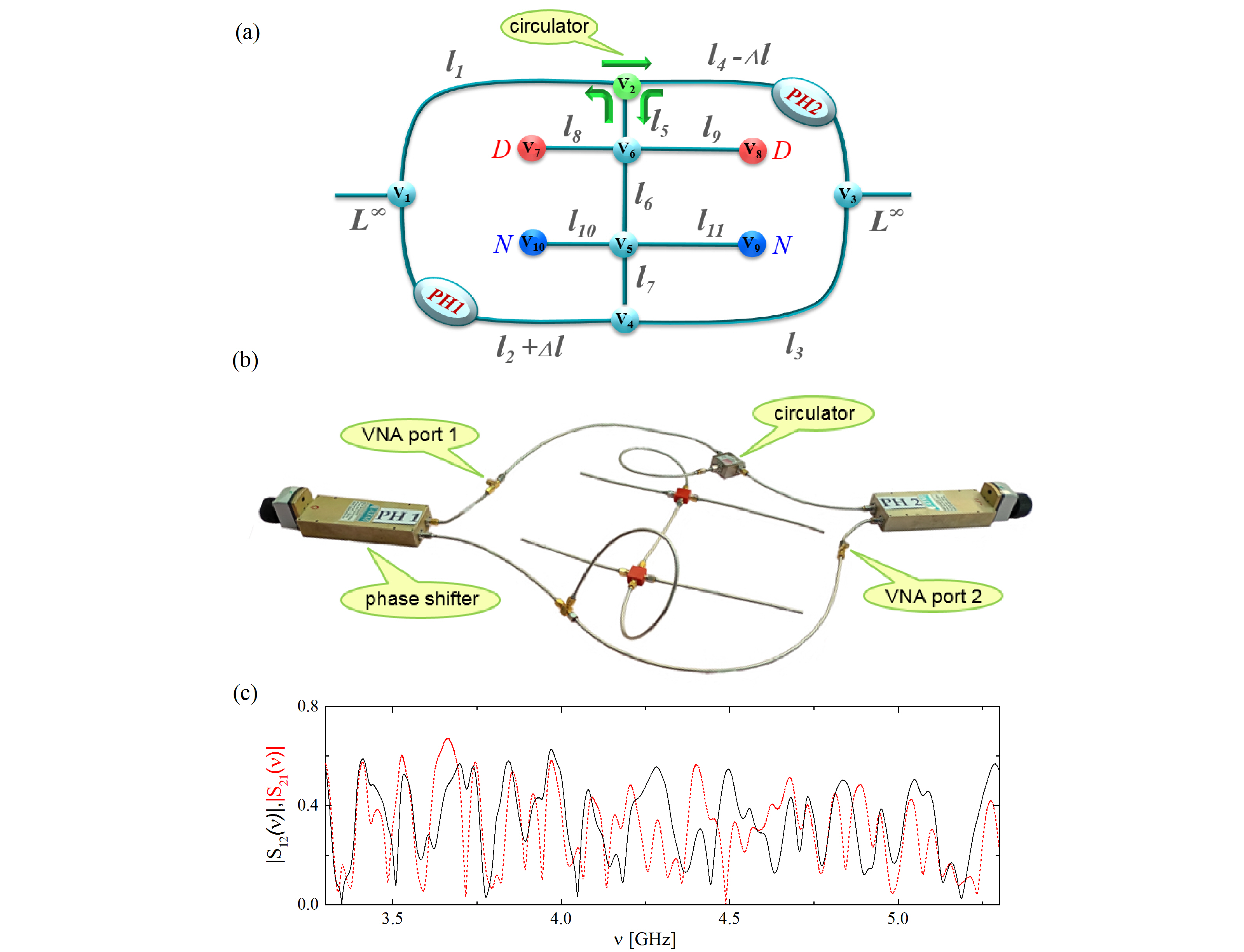}}
            \caption{(a) Scheme of a graph with violated time-reversal ($\mathcal{T}$) invariance. Mixed boundary conditions are imposed on the graph: Dirichlet (D) at vertices $V_7$ and $V_8$, and Neumann (N) at vertices $V_9$ and $V_{10}$. (b) Photograph of the experimental setup. The network is connected through two ports to the VNA using flexible microwave cables. The microwave network exhibits violated time-reversal ($\mathcal{T}$) invariance induced by a circulator placed at vertex $V_2$. The two-port scattering matrix $\hat{S}$, comprising the reflection and transmission spectra, is measured in the frequency range $\nu \in [3.3, 8]$~GHz. Different realizations of the network are obtained by increasing the length of one bond and decreasing the length of the opposite bond by $\Delta l = 1.5$ mm per realization, so that the total length of the network is preserved. (c) Representative experimental transmission spectra $|S_{12}(\nu)|$ (black solid line) and $|S_{21}(\nu)|$ (red dashed line). The pronounced difference between the two spectra is a direct manifestation of the induced time-reversal symmetry violation.}
\label{fig:experiment}
	\end{center}
\end{figure*}

To study the spectral statistics of an open quantum chaotic graph with broken time-reversal ($\mathcal{T}$) symmetry, we designed and measured a ten-vertex ($V_1$--$V_{10}$), eleven-bond ($L_1$--$L_{11}$) microwave network whose topology is shown in Figure~\ref{fig:experiment}(a). The experimental microwave network shown in Figure~\ref{fig:experiment}(b) was constructed using microwave coaxial SMA-RG402 cables (bonds) connected via microwave joints (vertices). The coaxial cables consist of an inner conductor of radius $r_1 = 0.05$~cm and an outer concentric conductor of inner radius $r_2 = 0.15$~cm. The space between the conductors is filled with a dielectric material (Teflon) characterized by a dielectric constant $\varepsilon \simeq 2.06$. Below the cut-off frequency of the first higher-order mode, $\nu_c = \frac{c}{\pi(r_1+r_2)\sqrt{\varepsilon}} \simeq 33$~GHz, only the fundamental TEM mode propagates in the network. This ensures the system is well described by the 1D Schr\"{o}dinger equation along each bond $b=(ij)$:$$-\frac{d^2}{dx^2} \psi_{ij}(x) - \varepsilon k^2\psi_{ij}(x) = 0$$ where $k = 2\pi\nu/c$ is the wavenumber. The natural occurrence of ohmic and dielectric losses in the cables leads to the broadening of resonances. We account for this numerically by introducing an effective imaginary contribution to the wavenumber, implemented as a frequency-dependent attenuation factor, $e^{(ik - \alpha_0 \sqrt{k})L^{\mathrm{opt}}_j}$, where $L^{\mathrm{opt}}_j=\sqrt{\varepsilon} L_j$ is the optical length of the bond $L_j$.

Bond lengths related by a geometric symmetry would block-diagonalize the secular equation into independent symmetry sectors, and the superposition of their spectra would drive the statistics toward Poisson. To lift this symmetry, we imposed mixed boundary conditions: Dirichlet (D) conditions, $\psi=0$, at the dead-end vertices $V_7$ and $V_9$, and Neumann (N) conditions at the dead-end vertices $V_8$ and $V_{10}$. Standard Kirchhoff (Neumann) boundary conditions, ensuring continuity of the wavefunction and zero sum of outgoing derivatives, were applied at the internal nodes $V_4$, $V_5$, and $V_6$. The $\mathcal{T}$-invariance in the network was locally broken at vertex $V_2$ by the three-port microwave circulator. While the physical Aerotek circulator (G98-1FFF) acts as a passive device that enforces non-reciprocal circulation (port 1 $\to$ 2, 2 $\to$ 3, 3 $\to$ 1) with low, yet finite, insertion loss, its dominant non-reciprocal physics is captured in our numerical model by the idealized unitary vertex scattering matrix:
\begin{equation}
	S^{(V_2)} = \begin{pmatrix} 0 & 0 & 1 \\ 1 & 0 & 0 \\ 0 & 1 & 0
	\end{pmatrix}.
	\label{eq:circulator}
\end{equation}
As a consequence of the nonreciprocal scattering at $V_2$, the measured transmission spectra $|S_{12}(\nu)|$ and $|S_{21}(\nu)|$ exhibit different resonance line shapes, amplitudes, and apparent peak positions, as shown in Fig.~\ref{fig:experiment}(c). These differences arise from the distinct residues of the two transmission amplitudes and from their different interference between overlapping resonances; the complex resonance poles are common to both scattering-matrix elements. Therefore, the closed graph is expected to exhibit spectral statistics of the GUE, whereas the consequences of opening the system are investigated in Subsection~\ref{subsec:open}.

To measure the two-port scattering matrix $S(\nu)$ and open the system to the continuum, the network was connected to an Agilent E8364B vector network analyzer (VNA) via two flexible microwave cables (HP 85133-616 and HP 85133-617) at the T-junction vertices $V_1$ and $V_3$. These VNA cables act as semi-infinite leads, coupling the closed effective Hamiltonian $\hat{H}_0$ to the continuum limit. The scattering matrices were recorded for successive network realizations over the $3.3-8.0$~GHz operating range of the circulator.

 To generate an ensemble of network realizations, the length of one bond was increased using a phase shifter (ATM PNR P1507D), while the length of a counter bond was simultaneously decreased with a second phase shifter in equal steps of $\Delta l = \pm 1.5$ mm around their mean lengths. This procedure ensured that the total optical length of the network, $L^{\mathrm{opt}} = \sum_{j =1}^{11} \sqrt{\varepsilon} L_{j} = 5.040 \pm 0.008$ m, remained constant across all realizations. Successive realizations differ by small length steps and are therefore correlated; we quantify this correlation in Appendix~\ref{app:neff}.

The positions and widths of the resonances extracted from the complex scattering matrix yield the complex eigenvalues of the corresponding effective non-Hermitian Hamiltonian, $\hat H_{\mathrm{eff}}$. For each network realization in the considered frequency range we identified on average 65 eigenfrequencies across the $3.3-5.3$~GHz band. A comparison with the Weyl formula, $N_{av}(\nu) = 2L^{\mathrm{opt}}\nu/c$, where $c$ is the speed of light in vacuum~\cite{Kottos1999}, indicated that only about $6\%$ of the eigenvalues were missing.

 \section{Theoretical Framework and Spectral Properties} \label{sec:theory}
 To analyze the spectral properties of the quantum graph introduced in Sec.~\ref{sec:experiment}, we construct the global bond scattering matrix and derive the secular equation whose solutions yield the eigenvalue spectrum in both the closed and open regimes. 
 
 \subsection{Secular equation and eigenvalue spectrum}
 To formally describe the resonance spectrum of the microwave network and establish the theoretical foundation for our statistical analysis, we employed the standard graph formalism based on the directed bond representation. The internal dynamics of a graph with B bonds is governed by the $2B \times 2B$ (where $B=11$, resulting in $22 \times 22$ matrix) evolution operator $U(k) = S_B D(k)$. Here, $D(k)$ is a diagonal matrix containing the phase shifts $e^{ikL^{\mathrm{opt}}_b}$ acquired along each directed bond $b$ of optical length $L^{\mathrm{opt}}_b$, and $S_B$ is the constant bond scattering matrix describing the transition amplitudes between directed bonds at the vertices. The matrix $S_B$ incorporates all local vertex boundary conditions. The graph's eigenvalues are calculated by applying the secular equation:
 \begin{equation}
 \det(I - S_B D(k)) = 0\label{eq:secular}
 \end{equation}
 For the closed graph (completely isolated), the leads are disconnected and $V_1$, $V_3$ are treated as standard Neumann--Kirchhoff vertices, ensuring all vertex scattering matrices are unitary. In this configuration, the block matrix $S_B$ is strictly unitary, and the evolution operator $U(k)$ is unitary for all continuous $k \in \mathbb{R}$. As a direct mathematical consequence, Eq.~\eqref{eq:secular} admits solutions exclusively on the real axis ($k_n \in \mathbb{R}$). These discrete real roots define the closed-graph spectrum, which, due to the localized breaking of time-reversal symmetry at $V_2$, is expected to exhibit local fluctuation properties consistent with the Gaussian Unitary Ensemble (GUE).
 
However, the experimental reality is different. In addition to the internal dissipation, the graph is connected to the VNA by the coupling vertices $V_1$ and $V_3$. This opens the system and permits energy to escape into the continuum. Consequently, the internal-bond blocks of the vertex scattering matrices at $V_1$ and $V_3$ become subunitary, and $D(k)$ includes the attenuation along the bonds. The secular equation for this modified evolution operator admits complex solutions $\kappa_n = k_n - \frac{i}{2}\Gamma_n$ with $\Gamma_n > 0$. These complex wavenumbers $\kappa_n $ are the resonances of the open system. Their imaginary parts satisfy $\operatorname{Im}\kappa_n=-\Gamma_n/2$, where $\Gamma_n=-2\operatorname{Im}\kappa_n$ is the total resonance-width parameter in wavenumber units. These widths are physically related to the finite lifetimes arising from leakage into the continuum through the two ports, supplemented by internal absorption, which we model numerically via a frequency‑dependent attenuation factor $e^{(ik-\alpha_0 \sqrt{k})L^{\mathrm{opt}}_{b}}$ along each bond $b$, consistent with the measured coaxial cable losses.

This transition from real to complex spectra is understood through the framework of effective non-Hermitian Hamiltonian. The dynamics of the open quantum graph can be mapped to an effective Hamiltonian $\hat H_{\mathrm{eff}}$ that describes the $N$ internal resonant states coupled to the $M$ open continuum channels:
\begin{equation}
	\begin{aligned}
		\hat{H}_{\mathrm{eff}}
		&= \hat{H}_0
		- \frac{i}{2}\hat{W}_{\mathrm{lead}}
		\hat{W}_{\mathrm{lead}}^{\dagger} \\
		&\quad
		- \frac{i}{2}\hat{W}_{\mathrm{abs}}
		\hat{W}_{\mathrm{abs}}^{\dagger} \\
		&= \hat{H}_0-\frac{i}{2}\hat{W}\hat{W}^{\dagger},
		\qquad
		\hat{W}=(\hat{W}_{\mathrm{lead}},
		\hat{W}_{\mathrm{abs}}).
	\end{aligned}
	\label{eq:effectiveH}
\end{equation}

Here, $\hat{H}_0$ is the $N\times N$ Hermitian Hamiltonian of the closed, lossless network. The $N\times M$ matrix $\hat{W}_{\mathrm{lead}}$ couples the internal states to the $M$ scattering channels of the VNA leads, and the $N\times M_{\mathrm{abs}}$ matrix $\hat{W}_{\mathrm{abs}}$ couples them to $M_{\mathrm{abs}}$ fictitious absorption channels; the two anti-Hermitian terms describe leakage into the leads and internal absorption, respectively. For the reference ensembles constructed below, the couplings are taken to be independent of $k$, and direct processes are neglected. Uniform absorption corresponds to $\hat{W}_{\mathrm{abs}}\hat{W}_{\mathrm{abs}}^{\dagger}=\Gamma_{\mathrm{abs}}I_N$, which shifts every pole by $-i\Gamma_{\mathrm{abs}}/2$. For fixed $N$, statistically equivalent, isotropically distributed absorption channels approach this limit as $M_{\mathrm{abs}}\to\infty$ at fixed total absorption~\cite{FyodorovSavin2026}; a finite $M_{\mathrm{abs}}$ instead produces fluctuating absorption widths. In the wavenumber representation, an attenuation $\alpha(k)$ per unit optical length that is uniform on the bonds corresponds locally to $\Gamma_{\mathrm{abs}}(k)=2\alpha(k)$, giving the pole shift $-i\alpha(k)$. The scattering matrix measured by the VNA involves only the lead couplings,
\begin{equation}
	S(k) = I_M - i \hat{W}_{\mathrm{lead}}^{\dagger}
	(k I_N - \hat{H}_{\mathrm{eff}})^{-1} \hat{W}_{\mathrm{lead}} ,
	\label{eq:heidelberg}
\end{equation}
where $I_M$ and $I_N$ are identity matrices of dimensions $M$ and $N$, respectively. For real $k$, absorption makes $S(k)$ subunitary, $S(k)S^{\dagger}(k)\leq I_M$, with equality when $\hat W_{\mathrm{abs}}=0$. Equation~\eqref{eq:heidelberg} explicitly demonstrates that the resonances of the physical scattering matrix correspond precisely to the poles of the resolvent $(k I_N - \hat H_{\mathrm{eff}})^{-1}$. Formulated in the wavenumber representation, the eigenvalues of the open system are precisely the complex wavenumbers $\kappa_n = k_n - \frac{i}{2}\Gamma_n$. Because the wavenumber $k = 2\pi\nu/c$ is strictly linear with respect to the VNA frequency $\nu$, this representation maps directly to the experimental observables. The real part $k_n$ of $\kappa_n$ corresponds to the resonance position, which is generally shifted away from the unperturbed closed graph eigenvalues, while $\Gamma_n$ physically represents the full width at half maximum (FWHM) in wavenumber units induced by the coupling to the external leads and internal dissipation. This fundamental non-Hermiticity necessitates the analysis of the spectral statistics of the open graph in the complex plane rather than relying solely on the projections of the eigenfrequencies onto the real axis.

A conventional approach in experimental studies of open quantum graphs and microwave networks with small dissipation is to analyze only the real-axis projection $\{k_n\} = \{\mathrm{Re}(\kappa_n)\}$ of the resonance spectrum.
In many such studies of open graphs with broken $\mathcal{T}$-symmetry, the real-axis NNSD has been reported to remain consistent with the GUE Wigner surmise, reflecting the symmetry class inherited from the underlying closed graph~\cite{Lawniczak2010,Bialous2016}. However, in the present system, which is characterized by stronger dissipation, we observe markedly different behavior: the real-axis NNSD of the open graph follows the GOE, exhibiting linear level repulsion ($P(s)\sim s$) at small spacings deviating substantially from the GUE prediction in both the numerical simulations and the microwave experiment.

This apparent GOE behavior does not indicate a restoration of time-reversal symmetry or a genuine change in the fundamental universality class of the system. To circumvent this projection artifact and to correctly identify the universality class of the open graph, the full resonance spectrum $\{\kappa_n\}$ must be treated as a 2D point process in the complex $k$-plane, and compared with reference ensembles of $\hat H_{\mathrm{eff}}$ in classes A and AI$^\dagger$ matched to the data (Sec.~\ref{subsec:matched}). Bulk Ginibre statistics~\cite{Ginibre1965,Grobe1988} do not apply here: with two lead channels and nearly uniform absorption, the resonances are weakly non-Hermitian, whereas in open systems Ginibre-like local statistics emerge only in the limit of many open channels~\cite{FyodorovKhoruzhenko1999}.

\subsection{Statistical analysis on the real axis}\label{sec:Statistical_real_complex}
 Raw resonance frequencies $\nu_n = \mathrm{Re}(\tilde{\nu}_n)$, extracted from the complex poles $\tilde{\nu}_n = \nu_n - i\gamma_n/2$, are unfolded to dimensionless levels $e_n = \nu_n/\Delta_\mathrm{glob}$, where $\Delta_\mathrm{glob}$ is the mean level spacing pooled across all realizations in the chosen frequency window. The nearest-neighbor spacings $s_n = e_{n+1} - e_n$ satisfy $\langle s \rangle = 1$ by construction. The Weyl law for quantum graphs predicts a constant density of states. Consequently, the global scalar unfolding serves as the exact natural Weyl unfolding. We apply this uniform scaling to both short- and long-range statistics, avoiding local polynomial unfolding techniques that are known to artificially suppress number variance $\Sigma^2(L)$ and spectral rigidity $\Delta_3(L)$~\cite{Gomez2002,AbulMagd2014}.

The short-range fluctuations of the unfolded sequence are characterized by the
NNSD, $P(s)$, and its associated cumulative distribution function (CDF),
$F(s) = \int_{0}^{s} P(s')\,ds'$, which suppresses the binning artifacts
inherent in probability density histograms. We compare the empirical $P(s)$ to
the standard analytical surmises as follows:
\begin{equation*}
	P_{\mathrm{GOE}}(s) = \frac{\pi}{2}s e^{-\frac{\pi}{4}s^2},\quad
	P_{\mathrm{GUE}}(s) = \frac{32}{\pi^2}s^2 e^{-\frac{4}{\pi}s^2},
\end{equation*}
which describe the GOE (chaotic, preserved
$\mathcal{T}$-symmetry) and GUE (chaotic, broken
$\mathcal{T}$-symmetry) statistics.

Experimental spectra are in general incomplete. If levels are missing at random, the fraction $\varphi$ of detected levels, $0<\varphi\leq1$, enters the statistical measures explicitly~\cite{Bohigas2004}. Throughout, quantities evaluated for an incomplete
spectrum are denoted by lower-case symbols, and reduce to their
complete-spectrum counterparts for $\varphi=1$. For $\varphi$ close to unity
the NNSD of an incomplete spectrum is
\begin{equation*}
	p(s) \simeq P\!\left(\frac{s}{\varphi}\right)
	+ (1-\varphi)\,P\!\left(1,\frac{s}{\varphi}\right) + \dots ,
\end{equation*}
where $P(n,s)$ is the $(n+1)$th nearest-neighbor spacing distribution, with
$P(0,s)=P(s)$, which is well approximated by $P(n,s) \simeq \zeta s^{\mu}
e^{-\varkappa s^{2}}$ for $n = 0$ and $1$, with $\mu = 1$ and $4$ in GOE case and $\mu = 2$ and $7$ in the GUE case; the coefficients $\zeta$ and $\varkappa$ follow from the normalization
of $P(n,s)$ and from the scaling of $s$ to unit mean spacing
~\cite{Bialous2016,Lawniczak2018}.

To probe long-range spectral correlations along the real axis, we evaluate the
level number variance $\Sigma^2(L)$ and the Dyson--Mehta spectral rigidity
$\Delta_3(L)$ from the unfolded spectrum. The \emph{level number variance} is
defined as
\begin{equation*}
	\Sigma^2(L) = \Biggl\langle \bigl\langle n^2(\alpha, L)\bigr\rangle_\alpha -
	\bigl\langle n(\alpha, L)\bigr\rangle_\alpha^2 \Biggr\rangle_m,
\end{equation*}
where $n(\alpha, L)$ counts the number of unfolded levels in
$[\alpha, \alpha + L]$, $\langle\cdot\rangle_\alpha$ denotes a sliding-window
average over starting positions with step $\delta\alpha = 0.05$, and
$\langle\cdot\rangle_m$ denotes the subsequent average over all $N_{\mathrm r}$ realizations.

The \emph{Dyson--Mehta spectral rigidity} is
\begin{equation*}
	\Delta_3(L) = \Biggl\langle \left\langle \min_{a,b} \frac{1}{L}
	\int_\alpha^{\alpha+L} \bigl[N(x) - ax - b\bigr]^2 \, dx
	\right\rangle_\alpha \Biggr\rangle_m,
\end{equation*}
where $N(x) = \#\{\, e_i \mid e_i \le x \,\}$ is the spectral staircase
function and the minimization over the linear fit $(a,b)$ is performed
analytically per window via the exact piecewise-constant representation of
$N(x)$. The RMT predictions are evaluated
numerically by integrating the two-point cluster function $Y_2(r)$ for each
symmetry class~\cite{Mehta2004,Haake2010}. For Poisson statistics, the
integral formulas reduce to the closed forms $\Sigma^2_\mathrm{P}(L) = L$ and
$\Delta_3^\mathrm{P}(L) = L/15$. For an incomplete spectrum these two measures can be expressed in terms of their complete-spectrum counterparts as~\cite{Bohigas2004,Bialous2016}
\begin{align}
	\sigma^{2}(L) &= (1-\varphi)L
	+ \varphi^{2}\,\Sigma^{2}\!\left(\frac{L}{\varphi}\right),
	\label{eq:sigma_missing}\\
	\delta_{3}(L) &= (1-\varphi)\frac{L}{15}
	+ \varphi^{2}\,\Delta_{3}\!\left(\frac{L}{\varphi}\right).
	\label{eq:delta3_missing}
\end{align}
so that the logarithmic growth of the complete-spectrum measures is replaced
by a linear increase of slope $(1-\varphi)$ and $(1-\varphi)/15$,
respectively. The missing resonances of the open graph are expected to be predominantly the broadest, and the numerical spectra are reduced by removing the broadest; such a removal is not random, so that Eqs.~\eqref{eq:sigma_missing} and \eqref{eq:delta3_missing} serve only as a reference.\\
	
\subsection{Statistical analysis in the complex plane}\label{sec:complex_plane}

In the complex frequency plane the resonances are the poles, given by the relation:
	$ \tilde\nu_n = \nu_n - i\gamma_n/2 $,
	where $\gamma_n=-2\,\mathrm{Im}\,\tilde\nu_n$ is the resonance-width parameter in frequency units; for an isolated resonance it equals the FWHM. In wavenumber units the width is $\Gamma_n=2\pi\gamma_n/c$. The resonance cloud in the complex frequency plane can be characterized by two moments,
\begin{equation}
	\mathcal K=\frac{\langle\gamma\rangle}{\Delta_{\mathrm W}} ,
	\qquad
	\xi=\frac{\langle\sigma_\gamma^{(m)}\rangle_m}{\Delta_{\mathrm W}} ,
	\label{eq:kappa_xi}
\end{equation}
the resonance overlap parameter and the normalized width dispersion, with
$\langle\gamma\rangle$ the mean width of all poles pooled over realizations,
$\sigma_\gamma^{(m)}$ the standard deviation of the widths within realization
$m$, and $\langle\cdot\rangle_m$ the average over realizations. The moments are expressed in the units of the Weyl spacing
$\Delta_{\mathrm W}=c/(2L^{\mathrm{opt}})$. The coefficient
of variation of the pooled widths, $c_v=\sigma_\gamma/\langle\gamma\rangle$,
satisfies $\xi \approx\mathcal K c_v$. A width $\gamma_0$ common to all
resonances translates the cloud rigidly,
$\tilde\nu_n\to\tilde\nu_n-i\gamma_0/2$: it leaves every displacement
$\tilde\nu_m-\tilde\nu_n$, and with it every spacing observable and $\xi$,
unchanged, whereas $\mathcal K\to\mathcal K+\gamma_0/\Delta_{\mathrm W}$.

The mean width is fixed by the loss budget. For channels without direct
coupling (diagonal $\langle S\rangle$), the Moldauer--Simonius
relation~\cite{Moldauer1967,Simonius1974,FyodorovSavin2026} gives for the
complete spectrum of either symmetry class
\begin{equation}
	\mathcal K=-\frac{1}{2\pi}\sum_{c=1}^{M}\ln(1-T_c)+\mathcal K_{\mathrm{abs}} ,
	\label{eq:kappa_budget}
\end{equation}
with $T_c$ the transmission coefficients of the $M$ leads, whose sum is the lead contribution $\mathcal K_{\mathrm{leads}}$, and
$\mathcal K_{\mathrm{abs}}$ the contribution of the internal absorption. It is
exact for a graph whose vertex scattering and attenuation do not depend on
frequency, and is applied to the local mean width for the frequency-dependent
circulator and attenuation of the present graph
(Appendix~\ref{app:widths}). An attenuation $\alpha(k)$ per unit
optical length, which is uniform on the bonds, shifts every pole by
$\Delta(\mathrm{Im}\,\kappa)\simeq-\alpha(k)$. In the conductor-dominated regime
$\alpha(k)=\alpha_0 k^{1/2}$~\cite{Pozar2011}, with $\alpha_0$ measured for
the cables, so that at the band-center wavenumber $k_{0,c}$
\begin{equation}
	\mathcal K_{\mathrm{abs}}=\frac{2L^{\mathrm{opt}}k_{0,c}^{1/2}}{\pi}\alpha_0 ,
	\label{eq:kappa_abs}
\end{equation}
and $\mathcal K_{\mathrm{abs}}(\nu)=\mathcal K_{\mathrm{abs}}(\nu/\bar\nu)^{1/2}$
across the band, with $\bar\nu$ its center.

With $M=2$ open channels the resonances lie in the regime of weak
non-Hermiticity~\cite{FyodorovSommers1997,Fyodorov1997,FyodorovSommers2003}:
within a realization their imaginary parts scatter by $\xi\Delta_{\mathrm W}/2$, at
most of the order of the mean spacing. The dispersion $\xi$ is the non-Hermitian control parameter:
at fixed $M$ and $\mathcal K_{\mathrm{abs}}$ it increases monotonically with
the lead coupling $g$ on the branch $g<1$ and fixes $g$ for each class
(Sec.~\ref{subsec:matched}). Matching $\xi$ fixes, approximately, the product
$\mathcal K c_v$ but not its factors; since $\mathcal K_{\mathrm{abs}}$ is
pinned by Eq.~\eqref{eq:kappa_abs}, $\mathcal K$ of the matched ensembles is not
fitted. Because $c_v$ depends on the class, so do the matched coupling and the
implied $\mathcal K$ and $T_c$, and the agreement of $T_c(g)$ with the measured
$T_c$ tests the shape of the width distribution.

Spacings in the complex plane require local unfolding~\cite{Akemann2026}. Each
nearest-neighbor distance
$R_n^{(1)}=\min_{m\neq n}|\tilde\nu_n-\tilde\nu_m|$ is multiplied by the square
root of the local pole density~\cite{Hamazaki2020}, estimated within each
realization as
\begin{equation}
	\hat\rho_n=\frac{k_{\mathrm{nn}}-1}{\pi\big[R_n^{(k_{\mathrm{nn}})}\big]^2} ,
	\label{eq:knn}
\end{equation}
with $R_n^{(j)}$ the distance to the $j$th nearest neighbor and
$k_{\mathrm{nn}}=7$; the results are pooled over realizations and normalized
to unit mean, $d_n$. Because
$R_n^{(k_{\mathrm{nn}})}\gtrsim k_{\mathrm{nn}}\Delta_{\mathrm W}/2$ exceeds the
transverse extent $\xi\Delta_{\mathrm W}/2$ of the cloud, $\hat\rho_n^{1/2}$ follows the
pole density along the real axis: slow variations of that density drop out of
$d_n$, whereas the transverse profile of the cloud is retained. Measured,
numerical, and reference spectra are unfolded identically.

We use three kinds of short-range observables. (i) The nearest-neighbor
spacing distribution (NNSD) $P(d)$ and its variance
$\sigma_d^2=\langle d^2\rangle-\langle d\rangle^2$. As an idealized
benchmark, the $N=2$ surmise of the Ginibre unitary ensemble
(GinUE)~\cite{Ginibre1965,Grobe1988,Akemann2022},
\begin{equation}
	P_{\mathrm{GinUE}}(d)=2\left(\frac{9\pi}{16}\right)^{2}d^{3}
	\exp\!\left(-\frac{9\pi}{16}d^{2}\right) ,
	\label{eq:ghs}
\end{equation}
with cumulative distribution
\begin{equation}
	F_{\mathrm{GinUE}}(d)=1-\left(1+\frac{9\pi}{16}d^{2}\right)
	\exp\!\left(-\frac{9\pi}{16}d^{2}\right) ,
	\label{eq:ghs_cdf}
\end{equation}
shows cubic repulsion, the factor $d^2$ arising from the squared Vandermonde
determinant and the factor $d$ from the planar measure~\cite{Haake2010}. Unlike the Wigner surmise for real spectra, the $N=2$ surmise is not a good approximation to the large-$N$ GinUE spacing distribution~\cite{Akemann2022,Akemann2026}. The
small-$d$ exponent does not discriminate between the classes~\cite{Grobe1989}:
it persists at large $N$ in the GinUE~\cite{Grobe1988,Akemann2022,Akemann2026},
and the $N=2$ law $P(d)\propto-d^{3}\ln d$ as $d\to0^{+}$ for complex symmetric matrices, class
AI$^\dagger$ with $\hat H_{\mathrm{eff}}=\hat H_{\mathrm{eff}}^{T}$~\cite{Kawabata2019,Jaiswal2019,Hamazaki2020},
is not distinguished from it numerically at large $N$~\cite{Akemann2026}. For
$\xi\lesssim1$ these laws hold only below the transverse scale
$\xi\Delta_{\mathrm W}/2$; above it, the spacings inherit the repulsion of the Hermitian
part along the band, linear (GOE) in class AI$^\dagger$ and quadratic (GUE) in
class A~\cite{Fyodorov1998,FyodorovSommers2003}, so that class AI$^\dagger$
has more small spacings (Sec.~\ref{subsubsec:res_nnsd}).
(ii) The complex spacing ratio (CSR)~\cite{Sa2020}
\begin{equation}
	q_n=\frac{\tilde\nu^{\,\mathrm{NN}}_n-\tilde\nu_n}
	{\tilde\nu^{\,\mathrm{NNN}}_n-\tilde\nu_n}=r_ne^{i\theta_n} ,
	\label{eq:csr}
\end{equation}
with $\tilde\nu^{\,\mathrm{NN}}_n$ and $\tilde\nu^{\,\mathrm{NNN}}_n$ the
nearest and next-to-nearest neighbors of $\tilde\nu_n$ in the same
realization, so that $\theta_n=0$ ($\pi$) for aligned (anti-aligned)
displacements. Averaged over all poles and realizations, we use $\langle r\rangle$ and $-\langle\cos\theta\rangle$~\cite{Sa2020}; $\langle\cos^2\theta\rangle$~\cite{Akemann2026}, which measures the collinearity of the two displacements and equals $1$ for poles on a line; and two quantities introduced here, the fraction $\mathcal C_0$ of poles whose two displacements point within $\pi/6$ of each other, $|\theta_n|\le\pi/6$, and $\langle r_{\mathrm{long}}\rangle$, the mean of $r_n$ over poles whose two displacements $\delta$ both satisfy $|\mathrm{Im}\,\delta|\le|\mathrm{Re}\,\delta|$.
For the homogeneous two-dimensional Poisson process, $\langle r\rangle=2/3$,
$\langle\cos\theta\rangle=0$, and $\langle\cos^2\theta\rangle=1/2$. The local
density cancels in the ratio only where it varies slowly on the scale of the
next-to-nearest-neighbor distance~\cite{Sa2020,Akemann2026}. For
$\xi\lesssim1$ the cloud is narrower than this distance, of order $\Delta_{\mathrm W}$,
so that even uncorrelated poles give an anisotropic CSR; the uncorrelated
control of Sec.~\ref{subsec:matched} measures this effect. (iii) The mean ratio
$\langle\tilde r\rangle_{\mathrm{Re}}$ of consecutive spacings $s_n$ of the
ordered real parts~\cite{Oganesyan2007,Atas2013}, $\tilde r_n=\min(s_n,s_{n+1})/\max(s_n,s_{n+1})$, which links the
complex-plane analysis to the real-axis statistics of
Sec.~\ref{sec:Statistical_real_complex}.

At weak non-Hermiticity, closed-form results exist for the density of the
widths in both classes~\cite{FyodorovSommers1997,Sommers1999} and for the pole
correlation functions in class A~\cite{Fyodorov1997,FyodorovKhoruzhenko1999,FyodorovSommers2003},
but not for $P(d)$ or the CSR distribution of the retained, unfolded poles in
either class~\cite{Akemann2026}. The class assignment therefore rests on Monte
Carlo reference ensembles matched to the data.

\subsection{Reference ensembles and class assignment}\label{subsec:matched}

The reference spectra are the eigenvalues of $\hat H_{\mathrm{eff}}=\hat H_0-\tfrac{i}{2}\hat W\hat W^\dagger$,
Eq.~\eqref{eq:effectiveH}, with $\hat H_0$ an $N\times N$ matrix, $N=1000$,
from the GUE (class A) or the GOE (class AI$^\dagger$), scaled to the spacing
$\Delta_{\mathrm W}$ at the band center. The matrix $\hat W$ couples the internal states
to $M=2$ lead channels and $M_{\mathrm{abs}}=45$ absorption channels; its
elements are independent zero-mean Gaussian variables, complex in class A and
real in class AI$^\dagger$, so that $\hat H_{\mathrm{eff}}=\hat H_{\mathrm{eff}}^{T}$ in class AI$^\dagger$. For the leads, $\langle|W_{\mu c}|^2\rangle=2g\Delta_{\mathrm W}/\pi$ in the normalization of Eq.~\eqref{eq:effectiveH}, so that $T_c=4g/(1+g)^2$ with $g<1$; $g$ is the coupling $\kappa_c$ of
Ref.~\cite{FyodorovSavin2026}, and the branch $g>1$, which gives the same
$T_c$, leads to resonance trapping~\cite{FyodorovSavin2026}. The identical,
weakly coupled absorption channels~\cite{Che2022,FyodorovSavin2026} have a
coupling independent of $g$ that reproduces $\mathcal K_{\mathrm{abs}}$,
Eq.~\eqref{eq:kappa_abs}, in Eq.~\eqref{eq:kappa_budget}. At fixed $M$ this
family does not approach Ginibre statistics, which require $M\to\infty$~\cite{FyodorovKhoruzhenko1999,FyodorovSommers2003}. For $T_c\to0$, the partial width of each channel is $\chi^2$ distributed with two degrees of freedom in class A~\cite{FyodorovSommers1997} and one in class AI$^\dagger$~\cite{PorterThomas1956}, so that the lead width summed over the $M=2$ equivalent channels is $\chi^2$ distributed with four and two degrees of freedom, respectively~\cite{FyodorovSommers1997}.

In each reference realization we retain the eigenvalues in a window of $W_x$ mean spacings, with $W_x$ the Weyl number of levels in the analysis band, centered up to a random offset uniform over one spacing, so that their number fluctuates as in the data. Of the $n$ retained eigenvalues, the $\mathrm{round}[(1-\varphi)n]$ broadest are removed, with $1-\varphi$ the fraction of resonances missing from the measured spectra (Sec.~\ref{sec:experiment}); the numerical spectra are reduced by the same rule, the measured spectra are used as recorded, and unfolded spacings $d<0.02$ are discarded in all spectra. For each class and dataset, $g$ is set to reproduce $\xi$ of the dataset by interpolating Monte Carlo estimates on the grid $0.02\le g\le0.6$. The sampling uncertainty of $\xi$ is not propagated into the class means and covariances. Each matched ensemble comprises $10^5$ realizations, of which $N_{\mathrm s}=2\times10^4$ are stored for the tests; each dataset is compared only with its own matched ensembles.

Of the width observables only $\xi$ enters the matching; the others test the
width model, not the class, and are defined in Appendix~\ref{app:widths}.

The uncorrelated control of a dataset comprises $2000$ spectra whose numbers
of poles and imaginary parts are drawn with replacement from the dataset and
whose real parts are uniform over the band, all independently; it is analyzed
like the data. Each candidate observable, $\langle r\rangle$, $-\langle\cos\theta\rangle$, $\langle\cos^2\theta\rangle$, $\mathcal C_0$,
$\langle r_{\mathrm{long}}\rangle$, $\langle\tilde r\rangle_{\mathrm{Re}}$, and
$\sigma_d^2$, enters the vector $\mathbf y$ of the class assignment only if the
control lies beyond class AI$^\dagger$, on the side opposite to class A, by
more than the separation of the two classes ($\delta_{\mathrm P}>1$ in
Table~\ref{tab:obs}). The criterion depends on the data only through $\xi$, $\varphi$, the numbers of poles, and the distribution of the imaginary parts, not
through the values of the observables.

Successive realizations differ by small bond-length changes and are correlated. Within a realization, the short-range statistics are spectral averages over about $65$ spacings. For incommensurate bond lengths and vertex scattering independent of the wavenumber, the average over the wavenumber is equivalent to an average over an ensemble of graphs with independent bond phases~\cite{Barra2000,Gnutzmann2004,Pluhar2014}; this holds locally for vertex scattering, such as that of the circulator, that varies slowly on the scale of the mean spacing. Within this picture, the correlation between realizations does not bias the average over realizations relative to the ensemble average for the graph; it determines only its uncertainty, which enters the tests through the number of independent realizations. For a mean over
$N_{\mathrm r}$ realizations with correlation $\rho_j$ between realizations
$j$ steps apart, the variance is that of
\begin{equation}
	N_{\mathrm{eff}}=\frac{N_{\mathrm r}^2}
	{N_{\mathrm r}+2\sum_{j=1}^{N_{\mathrm r}-1}(N_{\mathrm r}-j)\,\rho_j}
	\label{eq:neff}
\end{equation}
independent realizations~\cite{BayleyHammersley1946}. We estimate $\rho_j$
from the persistence of the resonance positions between realizations
(Appendix~\ref{app:neff}), between the most conservative choice,
$\rho_j=\mathcal P(j)$, and the persistence model for observables that depend
on at least three poles, $\rho_j=\mathcal P(j)^3$. The integrated
autocorrelation time of the observables~\cite{MadrasSokal1988} misses a
component common to the whole sequence and overestimates $N_{\mathrm{eff}}$. The principal tests use samples of $N_{\mathrm{eff}}=3$ realizations, the rounded value obtained from the persistence model $\rho_j=\mathcal P(j)^3$ for observables that depend on at least three poles; the most conservative choice, $\rho_j=\mathcal P(j)$, gives smaller values. The numerical persistence estimates are given in Appendix~\ref{app:neff}, and reference distributions for samples of $1$, $2$, $5$, $10$, and $15$ realizations show how the class assignment depends on this choice (Table~\ref{tab:assign} and Appendix~\ref{app:neff}).

For each class, a Monte Carlo test~\cite{DavisonHinkley1997} compares the data
with $N_{\mathrm{rep}}=9999$ samples, each of $N_{\mathrm{eff}}$ realizations
drawn without replacement from the stored ensemble and analyzed as the data. Three statistics enter: the Kolmogorov--Smirnov
distance and the Cram\'er--von Mises distance $\omega^2=\int[F(d)-F_X(d)]^2\,dF_X(d)$ of
the distribution of $d$ from that of the ensemble, and the squared Mahalanobis
distance $D^2_X=(\mathbf y-\bar{\mathbf y}_X)^T\Sigma_X^{-1}(\mathbf y-\bar{\mathbf y}_X)$, $X=\mathrm A,\mathrm{AI}^\dagger$, with $\bar{\mathbf y}_X$ and $\Sigma_X$ the mean and covariance of the class-$X$ samples. The $p$ value of a statistic is
$(1+N_\ge)/(1+N_{\mathrm{rep}})$, with $N_\ge$ the number of samples at least
as large as the data, so that $10^{-4}$ is the smallest attainable value; a
Monte Carlo probability $P$ has the standard error $[P(1-P)/N_{\mathrm{rep}}]^{1/2}$. This binomial error omits the Monte Carlo uncertainty associated with constructing the reference ensembles, including their sampling, the estimation of the class means and covariances, and the matching of $g$. The corresponding seed-to-seed variability is reported with the class-assignment results in Sec.~\ref{subsubsec:res_assign}. The data, a mean over $N_{\mathrm r}$ correlated realizations, fluctuate as a mean over the number of independent realizations given by Eq.~\eqref{eq:neff}; for samples of up to this number of realizations the tests are conservative, and for larger $N_{\mathrm{eff}}$ they overstate the significance. Single observables are compared through $z_X=(y-\bar y_X)/s_X$, with $s_X$ the standard deviation over the
class-$X$ samples.

The class assignment proceeds in two stages. (i) A class is rejected if any of
its three $p$ values, Holm-corrected method~\cite{Holm1979} within one class, dataset,
and $N_{\mathrm{eff}}$, is at most $0.05$. (ii) The classes are compared through
the Gaussian log-likelihood ratio
\begin{equation}
	\ell=\frac{1}{2}\left(D^2_{\mathrm{AI}^\dagger}-D^2_{\mathrm A}\right)
	+\frac{1}{2}\ln\frac{\det\Sigma_{\mathrm{AI}^\dagger}}{\det\Sigma_{\mathrm A}} ,
	\label{eq:loglr}
\end{equation}
whose distribution under each class follows from its samples. Class A is
assigned if it is not rejected and $P_{\mathrm{AI}^\dagger}(\ell\ge\ell_{\mathrm{obs}})<0.05$, class AI$^\dagger$
if it is not rejected and $P_{\mathrm A}(\ell\le\ell_{\mathrm{obs}})<0.05$. If
both or neither condition holds, no class is assigned.

\subsection{Frequency dependence of the circulator vertex}
\label{subsec:circulator_vertex}

The circulator vertex requires a separate discussion, because the matrix that
describes the physical device differs from the vertex scattering matrix of the
corresponding quantum graph. For a vertex defined by a frequency-independent condition, the vertex
scattering matrices at two frequencies $\nu$ and $\nu_0$ are related by the
frequency continuation~\cite{Lawniczak2020,Exner2018,BerkolaikoKuchment2013}
\begin{equation}
	\hat{S}_v(\nu) = \frac{(\nu+\nu_0)\hat{S}_v(\nu_0) + (\nu-\nu_0)\hat{I}}
	{(\nu+\nu_0)\hat{I} + (\nu-\nu_0)\hat{S}_v(\nu_0)},
	\label{eq:continuation}
\end{equation}
understood as the multiplication of the numerator with the inverse of the
denominator. For the microwave T-junctions, with vertex scattering matrix
\begin{equation}
	\hat{S}_v(\nu_0) = \frac{1}{3}
	\begin{pmatrix} -1 & 2 & 2\\ 2 & -1 & 2\\ 2 & 2 & -1 \end{pmatrix},
	\label{eq:Tjunction}
\end{equation}
which is unitary and Hermitian with $\hat{S}_v^{2}(\nu_0)=\hat{I}$,
Eq. (\ref{eq:continuation}) reduces to $\hat{S}_v(\nu)=\hat{S}_v(\nu_0)$; the
frequency independence of the physical T-junction is consistent with the
quantum-graph vertex conditions. The circulator matrix $S^{(V_2)}$ of
Eq.(\ref{eq:circulator}) is also unitary, but its eigenvalues are the cube
roots of unity $\{1,e^{\pm 2\pi i/3}\}$, and it is not Hermitian. Inserted
into Eq. (\ref{eq:continuation}) it therefore acquires a frequency dependence
that the physical device does not possess~\cite{Lawniczak2020}. 
The frequency-independent matrix $S^{(V_2)}$ reproduces the circulator's flat response over its operating band. In contrast, Eq. (\ref{eq:continuation}) generates the frequency dependence required by a fixed quantum-graph vertex condition. The two coincide at the reference frequency only.

To examine the consequences of this difference we take
Eq. (\ref{eq:continuation}) as the definition of the frequency-dependent
circulator vertex
with the reference frequency $\nu_0$ fixed at the center of the analysis band. At the reference frequency $\nu_0$ the construction returns the ideal circulator,
$\hat{S}_v(\nu_0)=S^{(V_2)}$. For
real $\nu$ the matrix $\hat{S}_v(\nu)$ is unitary, as follows from the
unitarity of $S^{(V_2)}$. Since Eq.~(\ref{eq:continuation}) is a rational function of $S^{(V_2)}$ with real
coefficients, the two matrices commute and share their eigenvectors, so that
the frequency dependence affects only the eigenvalues. The symmetric mode
$v_0=(1,1,1)^{T}/\sqrt{3}$ keeps the eigenvalue $+1$ at all frequencies, while
the two chiral eigenvalues remain a complex-conjugate pair
$e^{\pm i\theta(\nu)}$ on the unit circle, with $\theta(\nu_0)=2\pi/3$. They
stay distinct throughout the band, so that
$\hat{S}_v(\nu)\neq\hat{S}_v(\nu)^{T}$ and time-reversal symmetry remains
broken at every frequency. We therefore have two descriptions of the same vertex: the frequency-independent model, in which $S^{(V_2)}$ is used at all frequencies (Eq. (\ref{eq:circulator})),
and the frequency-dependent model of Eq. (\ref{eq:continuation}).
For either model the closed network is quantized through the unitary evolution
map $U(k)=S_B D(k)$~\cite{Gnutzmann2006}, and the unitarity of $S_B$
alone guarantees that the spectrum is real. The two models yielding very close results are compared in
Sec. \ref{subsec:equivalence}, where the spectral statistics obtained with the
frequency-independent matrix $S^{(V_2)}$ (Eq. (\ref{eq:circulator})) and with the frequency-dependent
vertex of Eq. (\ref{eq:continuation}) are evaluated numerically for the same set of network realizations.

\section{Results}\label{sec:results}

\subsection{Spectral statistics of the closed quantum graph} \label{subsec:closed}
We begin by assessing the spectral universality class of the closed quantum graph, which serves as the reference against which all open-system results in the subsequent subsections are compared.
The eigenfrequency spectra of the closed quantum graph were analyzed numerically across the full available range of $3.3 - 8.0$~GHz. The resulting $N_{\mathrm{tot}} \approx$ 55000 unfolded spacings pooled across $N_{\mathrm r} = 349$ graph realizations provide the statistical resolution necessary to discriminate between universality classes at both short- and long ranges. The spectrum was unfolded using the global Weyl law. As a consistency check, a second-order polynomial fit to the staircase function was also performed. Both unfolding procedures yielded indistinguishable results for the short-range statistics; we retained the global Weyl unfolding to prevent the artificial suppression of long-range correlations.

\begin{figure*}[htb]
	\begin{center}
			\rotatebox{0}{\includegraphics[width=0.85\textwidth, 
					height=0.85\textheight, keepaspectratio]{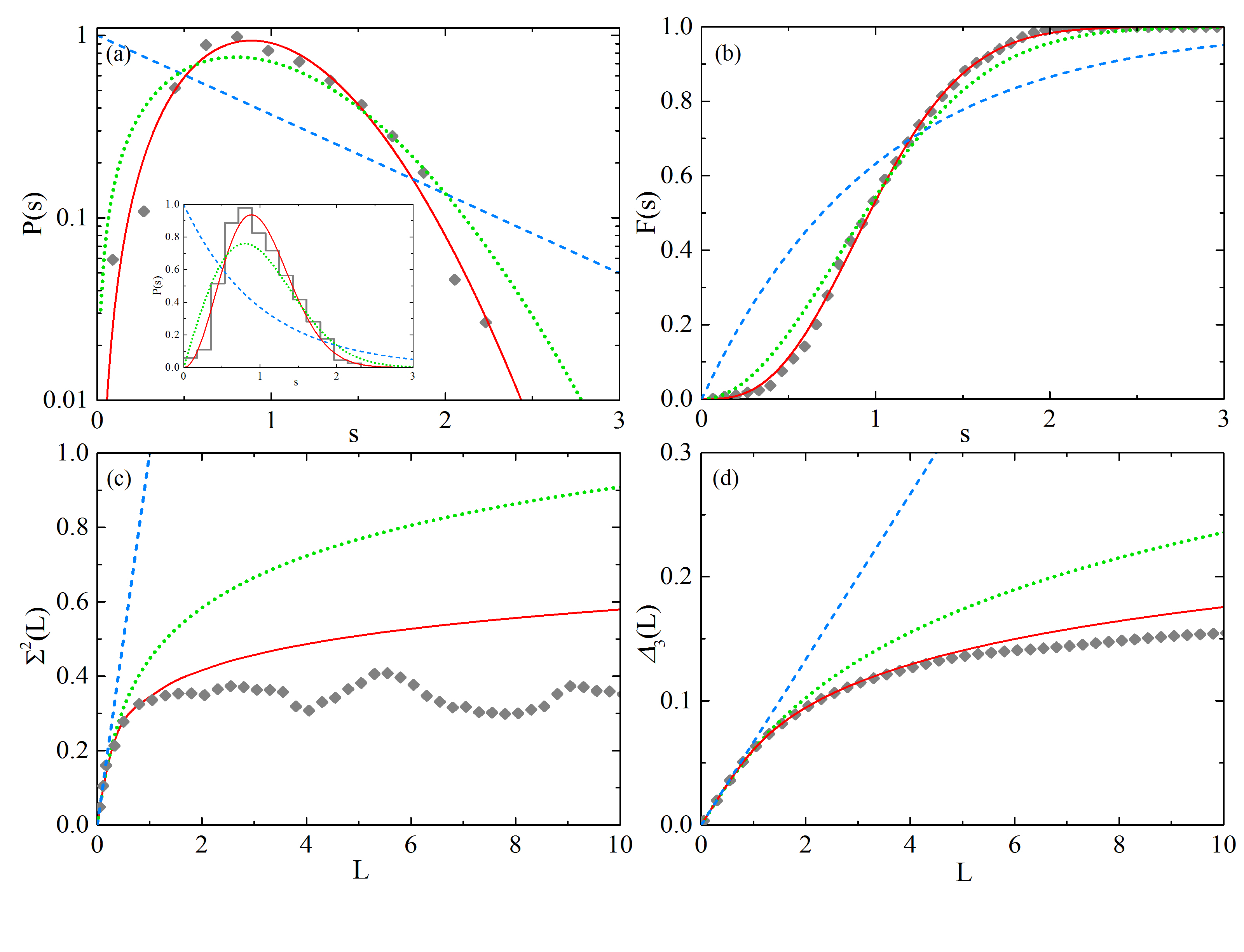}}
			\caption{Spectral statistics of the closed GUE graph shown in Fig. \ref{fig:experiment}(a), obtained from numerical calculations in the frequency range $\nu \in [3.3, 8.0]$~GHz. The statistics are accumulated over $349$ realizations of the graph, yielding a total of approximately $55\,000$ unfolded spacings. (a) The NNSD $P(s)$ (gray histogram), shown on a semi-logarithmic scale to emphasize the small- and large-spacing behavior, with the inset showing the same distribution on a linear scale. (b) The corresponding CDF $F(s)$ (gray diamonds). Both are obtained after local (polynomial) unfolding of the spectra. (c) The level number variance $\Sigma^2(L)$ and (d) the Dyson--Mehta spectral rigidity $\Delta_3(L)$ (gray diamonds) both evaluated after global unfolding via the Weyl law. In all panels the theoretical RMT curves for the Poisson (blue dashed), GOE (green dotted), and GUE (red solid) ensembles are shown for comparison.}\label{fig:closed}
		\end{center}
\end{figure*}

\textbf{Short-range statistical analysis:} The numerical NNSD $P(s)$ is compared to the Poisson, GOE, and GUE reference surmises in Figure \ref{fig:closed}(a). The NNSD (gray diamonds and inset histogram) demonstrates a clear suppression of small spacings, indicative of level repulsion, a maximum near $s\approx0.8$, and a tail that agrees with the GUE and differs clearly from the GOE and Poisson curves. Essentially throughout the entire range of $s$, the numerical $P(s)$ closely follows the GUE curve~\cite{Kottos1999}. We note a slight, marginal elevation of the first histogram bin near $s \approx 0$ relative to the GUE prediction. This minor excess is consistent with a small residual population of near-degenerate spacings associated with the approximate length pairings in the network topology, and does not affect the global symmetry-class assignment, as confirmed by the CDF and the long-range statistics~\cite{Hul2004}. The CDF, $F(s)$, accumulates all spacings without binning. As shown in Fig.~\ref{fig:closed}(b), it follows the GUE curve closely over the entire range of $s$. As an additional scalar summary, the spacing variance $\sigma_s^2=\langle s^2\rangle-1\approx0.176$ is close to the GUE-surmise value $\sigma_{s,\mathrm{GUE}}^2=3\pi/8-1\approx0.178$, further supporting the assignment of the closed system to the GUE universality class.

\textbf{Long-range statistical analysis:} The long-range spectral correlations are probed through the Dyson--Mehta spectral rigidity $\Delta_3(L)$ and the level number variance $\Sigma^2(L)$, calculated from the globally unfolded spectrum over the full numerical range $3.3$--$8.0$~GHz.
Figures \ref{fig:closed}(c) and \ref{fig:closed}(d) show $\Sigma^2(L)$ and $\Delta_3(L)$ over the range $L \in [0,10]$ compared with the theoretical predictions of Poisson, GOE, and GUE. At short and intermediate scales, the numerical data (gray diamonds) exhibit excellent agreement with the GUE reference prediction. Specifically, the spectral rigidity tightly follows the GUE curve up to $L \approx 5$, whereas the number variance tracks the GUE logarithmic growth up to $L \approx 1.5$. Together with the nearest-neighbor statistics, the agreement of both observables with the GUE confirms that the closed graph follows GUE statistics, as expected for $\mathcal{T}$ invariance broken by the circulator. As $L$ increases further, we observe a systematic departure from the universal RMT curves. The spectral rigidity $\Delta_3(L)$ bends below the GUE curve and flattens. This phenomenon is even more pronounced in the number variance $\Sigma^2(L)$, which drops below the GUE prediction and oscillates for $L>2$ with a period of about $3.5$. A similar pattern appears in the spectra of the open graph (Sec.~\ref{subsec:open}); these deviations are therefore properties of the graph, set by its bond lengths and topology.
Universal RMT statistics govern the spectral correlations up to a system-specific saturation scale $L_{\max} = T_H / T_{\min}$, which is semiclassically dictated by the ratio of the Heisenberg time $T_H$ to the period of the shortest classical orbit $T_{\min}$~\cite{Berry1985}. For a quantum graph, the sparse and discrete nature of the periodic orbit spectrum implies that the approach to this asymptotic limit is highly observable-dependent. Because the number variance $\Sigma^2(L)$ is not smoothed, it is more sensitive to the contributions of individual discrete orbits. Consequently, it diverges from the GUE prediction early ($L \approx 1$) and exhibits weak, quasi-oscillatory deviations rather than a smooth saturation. These oscillations are the direct topological echoes of the shortest periodic loops in the graph, which appear as discrete delta-like peaks in the spectral form factor~\cite{Kottos1997, Kottos1999}. 

In contrast, the spectral rigidity $\Delta_3(L)$ involves an additional least-squares averaging over the evaluation window. Since $\Delta_3(L)=(2/L^4)\int_0^L(L^3-2L^2r+r^3)\,\Sigma^2(r)\,dr$~\cite{Mehta2004}, this smoothing suppresses the individual-orbit oscillations, and for $L\gtrsim5$ the accumulated deficit of $\Sigma^2$ makes $\Delta_3(L)$ bend below the GUE curve. Saturation of $\Delta_3(L)$ is expected for $L\gtrsim L_{\max}=2L^{\mathrm{opt}}/\ell_{\min}$~\cite{Berry1985}, with $\ell_{\min}$ the optical length of the shortest periodic orbit. Taken together, this closed-graph analysis confirms two distinct regimes: a universal GUE regime at short spectral ranges, governed by the chaotic network topology and the explicitly broken $\mathcal{T}$-symmetry, and a non-universal, topology-driven regime at long spectral ranges where coherent periodic-orbit contributions dictate the spectral statistics.
We emphasize that the same GUE behavior is obtained when the closed-graph spectrum is restricted to the narrower $(3.3\text{–}5.3\, \mathrm{~GHz})$ sub-band used later for the open system, indicating that the extended $(3.3\text{–}8.0\, \mathrm{~GHz})$ range merely improves statistics without altering the underlying fluctuation properties.

\subsection{The elastic enhancement factor}\label{subsec:eef}

To test independently whether the anomaly observed in the 1D spectral statistics is a dynamical consequence of projecting a strongly coupled non-Hermitian spectrum and not a physical partial restoration of time-reversal ($\mathcal{T}$) symmetry, we evaluate the underlying symmetries of the system directly from the raw scattering amplitudes. Unlike the extracted spectral pole positions ($\nu_n$), the global statistical characteristics of the two-port scattering matrix $\hat{S}$ are evaluated directly from the continuous frequency spectrum. Therefore, they are do not depend on the identification of individual resonances and are therefore insensitive to resonance loss in the pole-extraction procedure~\cite{Bohigas2004,Lawniczak2010,Dietz2010}.

The elastic enhancement factor, which quantifies the ratio of the variance of the reflection amplitudes (diagonal elements) to the transmission amplitudes (off-diagonal elements), is an indicator of $\mathcal{T}$-invariance violation. To account for differences between the two leads, the EEF for our two-port system ($M=2$ channels) is evaluated using the geometric mean of the reflection variances~\cite{Fyodorov2004,Savin2005,Lawniczak2010}:
\begin{equation} 
	\mathcal{W}_{2}^{(\beta)}(\nu) = \frac{\sqrt{\mathrm{var}(S_{11})\mathrm{var}(S_{22})}}{\mathrm{var}(S_{12})},
	\label{eq:eef}
\end{equation}
where $\mathrm{var}(S_{ij}) \equiv \langle |S_{ij}|^2\rangle - |\langle S_{ij} \rangle|^2$ denotes the variance of the matrix element evaluated over the realizations within a local frequency window. By subtracting the squared mean $|\langle S_{ij} \rangle|^2$, this formulation isolates the fluctuating part of the compound scattering processes, while reducing the influence of system-specific direct reflections at the leads. The theoretical limits of the EEF are parameterized by the Dyson index $\beta$ and the degree of resonance overlap. In the isolated resonance limit (weak coupling and negligible absorption), the EEF approaches $2/\beta + 1$. However, as resonances begin to overlap driven either by strong coupling to the continuum or by substantial internal absorption, the $S$-matrix elements transition into the Ericson regime of complex Gaussian fluctuations, causing the EEF to converge asymptotically to $2/\beta$~\cite{Fyodorov2004,Savin2005}. The elastic enhancement factor has been studied in nuclear physics \cite{Verbaarschot1986,Kharkov2013} and verified as a probe of quantum chaos in experimental microwave networks \cite{Lawniczak2010,Bialous2020,Bialous2022,Bialous2019}.

\begin{figure*}[htb]
	\begin{center}
		\rotatebox{0}{\includegraphics[width=0.8\textwidth, 
			height=0.6\textheight, keepaspectratio]{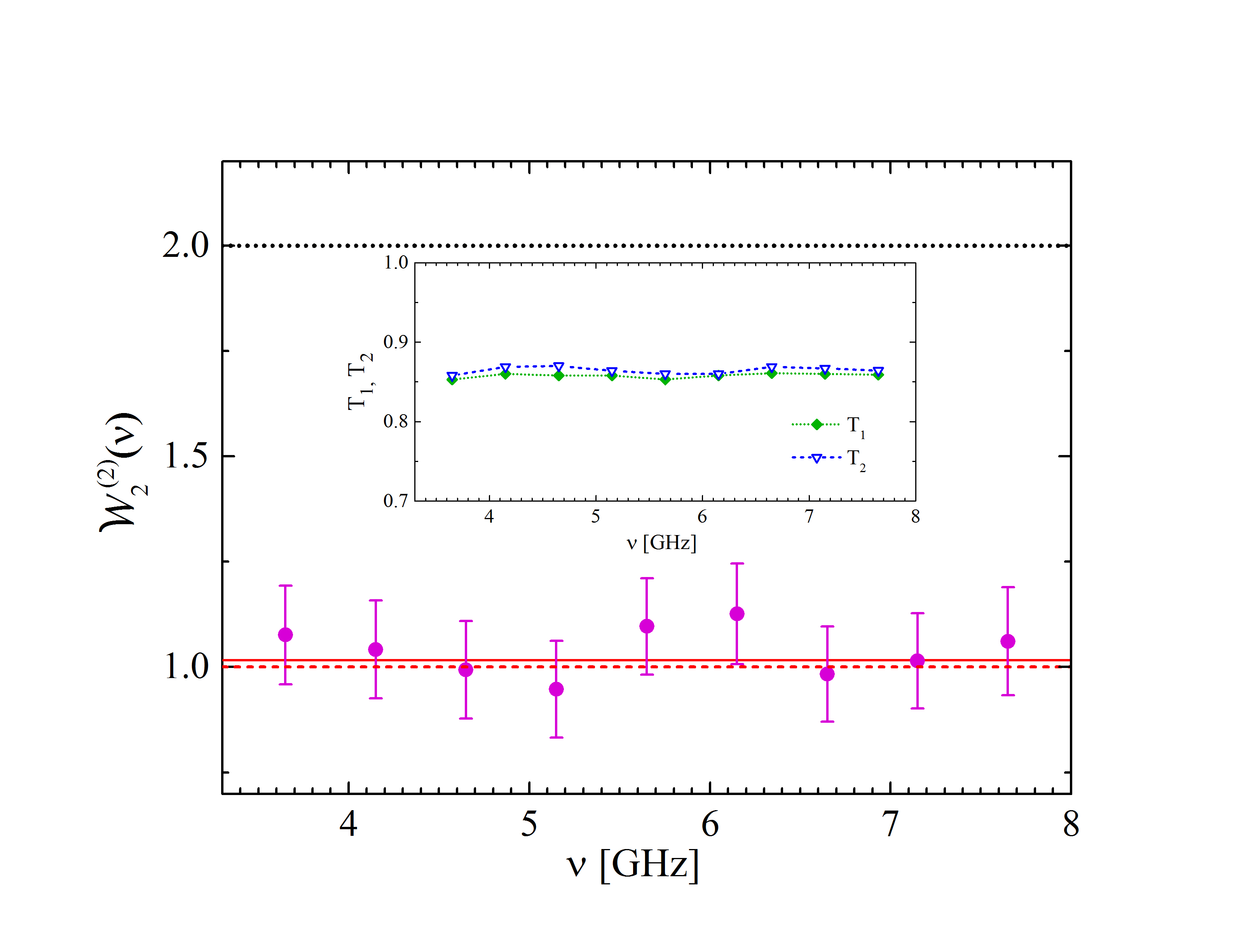}}
		\caption{Experimental elastic enhancement factor $\mathcal{W}^{(2)}_2(\nu)$ (pink circles) evaluated for the network presented in Fig. 1(b) in the frequency range $3.3\text{--}8.0$~GHz. Each data point is obtained as an ensemble average over $60$ network realizations within frequency window of width $0.5$~GHz. The error bars correspond to one standard deviation of the ensemble. The horizontal dotted and dashed lines indicate the theoretical asymptotic lower limits for systems exhibiting very strong absorption with preserved ($\beta=1$, GOE, $\mathcal{W}^{(1)}_2(\nu)=2$) and fully broken ($\beta=2$, GUE, $\mathcal{W}^{(2)}_2(\nu)=1$) time-reversal symmetry, respectively. The experimental data are consistent with the theoretically evaluated GUE value, $\mathcal{W}^{(2)}_2(\nu) =1.02 \pm 0.01$, red full line, across the entire frequency range. Inset: Average transmission coefficients $T_{1}$ (green diamonds) and $T_{2}$ (blue open downward triangles), evaluated within frequency window of width $0.5$~GHz. Both channels exhibit transmission values $T_{1}$ and $T_{2}$ close to $0.86$ over the considered frequency range.}\label{fig:eef}
	\end{center}
\end{figure*}

The elastic enhancement factor can be compared with the theoretical predictions for GUE systems with internal absorption. To do this, in accordance with Refs.~\cite{Lawniczak2015,Sokolov2015}, the following system parameters should be determined: the total absorption strength $\gamma^{tot}$ of the network, the transmission coefficients $T_{1}$, $T_{2}$ of the antennas and the internal absorption strength $\alpha_0$ of the network. 
The total absorption strength $\gamma^{tot}$, evaluated on the basis of the resonance widths measurements, varied from $3.7$ to $10.8$ ($\pm 0.2$) over the frequency range $3.3-8.0$~GHz.
As shown in the inset of Fig. \ref{fig:eef}, the transmission coefficients $T_c = 1 - |\langle S_{cc} \rangle|^{2}$, for both channels are strongly coupled to the continuum ($T_{1,2} = 0.86 \pm 0.02$), close to the value $8/9$ of an ideal T-junction across the entire frequency range. The absorption strength follows from Eq.~\eqref{eq:kappa_budget} as $2\pi\mathcal K_{\mathrm{abs}}=2\pi\mathcal K+\ln(1-T_1)+\ln(1-T_2)$. For $T_1,T_2\ll1$, this reduces to the linearized budget $2\pi\mathcal K\simeq T_1+T_2+2\pi\mathcal K_{\mathrm{abs}}$, corresponding to the decomposition $\gamma=T_a+T_b+\alpha$ used in Ref.~\cite{Lawniczak2015}. Because the measured spectra lack their broadest resonances, we calculate $2\pi\mathcal K_{\mathrm{abs}}$ from the attenuation coefficient $\alpha_0$ used in the numerical graph model according to Eq.~\eqref{eq:kappa_abs}; for the complete numerical spectra, Eq.~\eqref{eq:kappa_budget} then gives $\mathcal K=0.802$, compared with $\mathcal K=\langle\Gamma\rangle/\Delta_{\mathrm W}=0.805$ obtained directly from the resonance widths.

Figure~\ref{fig:eef} presents the empirical elastic enhancement factor $\mathcal{W}_{2}^{(2)}(\nu)$ (pink filled circles) for the microwave network, evaluated using $0.5$~GHz sliding windows and $30$ realizations. The empirical data closely follow the theoretically evaluated GUE prediction~\cite{Sokolov2015}, $\mathcal{W}^{(2)}_2(\nu) = 1.02 \pm 0.01$ (red solid line), across the entire frequency range, while remaining well below the GOE strong-overlap reference value $\mathcal{W}_{2}^{(1)}(\nu) = 2$.

 In the analysis band $3.30$--$5.3$~GHz, the resonance overlap parameter of Eq.~\eqref{eq:kappa_xi} is $\mathcal K_{\mathrm{num}}=0.805\pm0.002$ for the complete numerical spectra, in agreement with the value $0.802$ of Eq.~\eqref{eq:kappa_budget}; the mean width is thus comparable to the mean spacing. The measured spectra give $\mathcal K_{\mathrm{exp}}=$~0.747$\pm0.007$, and the numerical spectra reduced by the removal rule of Sec.~\ref{subsec:matched} give 0.744. This agreement is consistent with the broadest, overlapping resonances, which are the hardest to resolve, being the ones missing from the measured spectra. The widths are dominated by the coupling to the leads, $\mathcal K_{\mathrm{leads}}=0.61$ against $\mathcal K_{\mathrm{abs}}=0.19$ at the band center.

The measured $\mathcal W_2\approx1$ supports broken $\mathcal{T}$ invariance in the open graph and is consistent with the $\beta=2$ scattering prediction associated with a GUE Hamiltonian $\hat H_0$, rather than the $\beta=1$ reference. This agrees with the earlier finding that circulators break $\mathcal T$ invariance in microwave networks~\cite{Lawniczak2010}. Consequently, the excess of small real-axis spacings (Sec.~\ref{subsec:open}) does not, by itself, indicate restored $\mathcal{T}$ invariance; it is compatible with the projection of the poles onto the real axis (Sec.~\ref{sec:theory}). The symmetry class of the resonances themselves is tested in the complex plane in Sec.~\ref{subsubsec:res_assign}.

\subsection{Real-axis statistics of the open quantum graph: The projection anomaly}\label{subsec:open}
\begin{figure*}[htb]
	\begin{center}
		\rotatebox{0}{\includegraphics[width=0.9\textwidth, 
			height=0.9\textheight, keepaspectratio]{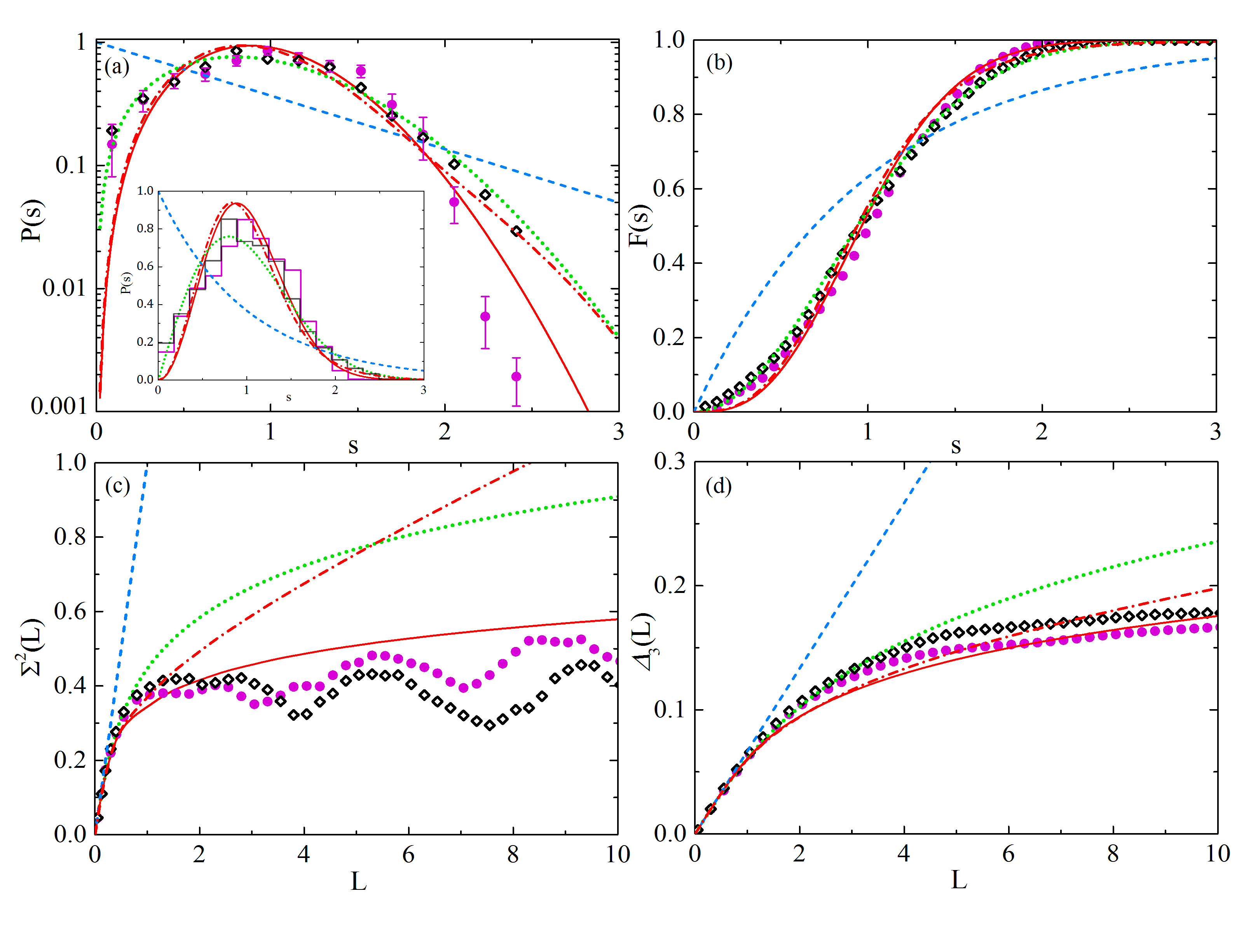}}
		\caption{Spectral statistics of the open GUE graph corresponding to the setup of Fig. \ref{fig:experiment}, evaluated over the frequency range $\nu \in [3.3, 5.3]$~GHz. The experimental results (pink full circles) are extracted from $30$ realizations and contain approximately $6\%$ missing levels; the numerical results (black open diamonds) are obtained with $6\%$ of missing levels as well. (a) NNSD $P(s)$ for the numerical (black histogram) and experimental (pink histogram) data, shown on a semi-logarithmic scale with the inset showing the same distributions on a linear scale. On the semi-logarithmic scale the small-spacing region reveals an approximately linear (GOE-like) level repulsion rather than the quadratic repulsion of the GUE. (b) CDF $F(s)$ for the numerical (black open diamonds) and experimental (pink full circles) data. Panels (a) and (b) are evaluated after local (polynomial) unfolding. (c) Level number variance $\Sigma^{2}(L)$ and (d) Dyson--Mehta spectral rigidity $\Delta_{3}(L)$ for the numerical (black diamonds) and experimental (pink circles) data, evaluated after global unfolding via the Weyl law. In all panels, the theoretical RMT curves for the Poisson (blue dashed), GOE (green dotted), and GUE (red solid) ensembles are shown for comparison, together with the GUE prediction corrected for a $6\%$ fraction of randomly missing levels (red dash-dotted); the latter remains close to the pure GUE curve and does not reproduce the GOE-like behavior of the data, confirming that the observed deviation is a genuine projection effect rather than an artifact of spectral incompleteness.}\label{fig:open}
	\end{center}
\end{figure*}

\textbf{Short-range statistical analysis:} Having established that the
internal dynamics of the closed graph belong to the GUE universality class,
also confirmed independently by the elastic enhancement factor, we now examine the spectral statistics of the
open quantum graph obtained from the real-axis projection of the complex
resonance spectrum. These statistics are measured experimentally and computed numerically over
the restricted frequency range $3.3$--$5.3$~GHz. The restriction to this
sub-band is physically motivated: microwave absorption grows with frequency
and the effective coupling of the resonances to the open ports becomes
frequency-dependent, so the stationary-channel assumption of the RMT model
is self-consistent only within this lower range. We isolate the real parts
of the resonances, $\nu_n = \mathrm{Re}(\tilde{\nu}_n)$, and apply the same
global scalar unfolding used for the closed graph. Figures \ref{fig:open}(a)
and \ref{fig:open}(b) show the NNSD $P(s)$ and CDF $F(s)$ for the
experimental (pink histogram and circles) and numerical (black histogram and
diamonds) datasets, compared against the Poisson, GOE, and GUE reference
surmises.

Two features were immediately apparent. First, the numerical and experimental
datasets are in close mutual agreement across the full spacing range,
confirming that the simulation captures the essential physics of the
microwave network. Second, and central to this work, neither dataset follows
the GUE statistics that governed the closed system. Instead, the real-axis
spacing distribution departs markedly from GUE toward GOE-like behavior: on
the semi-logarithmic scale of Fig. \ref{fig:open}(a), the small-spacing
region exhibits rather linear level repulsion, $P(s)\sim s$,
than the quadratic repulsion, $P(s)\sim s^2$, characteristic of GUE, and the
data closely track the GOE surmise at small $s$. The NNSD numerical peaks near the GOE/GUE position at $s\approx0.89$ display a reduced height of $P_{\max}\approx0.84$, compared to the GUE maximum of $\approx0.94$. The CDF in Fig.~\ref{fig:open}(b) shows the same excess without binning: it lies above the GUE curve at small $s$, close to the GOE curve for the numerical spectra and between the two curves for the measured ones.

We stress that this GOE-like signature does not constitute a Hermitian GOE
universality class, nor does it indicate any restoration of time-reversal
symmetry. The elastic enhancement factor (Sec. \ref{subsec:eef})
independently confirms that the open system remains within the GUE class.
Rather, the GOE-like distribution is the one-dimensional shadow of a
genuinely 2D resonance spectrum. Discarding the decay widths
$\Gamma_n$ projects the complex eigenvalues onto the real frequency axis;
resonances that are well separated in the imaginary direction but close in
real frequency are brought into near-coincidence on the real axis, weakening
the effective level repulsion. The real-axis marginal of such a
non-Hermitian spectrum is therefore not described by any single Hermitian
ensemble: it resembles GOE in its small-spacing slope while retaining a
variance distinct from the Hermitian classes, as quantified below. The
correct universality class is recovered only by analyzing the resonances in
their native complex plane (Sec. \ref{subsec:complex}).

This interpretation is reinforced by the spacing variance
$\sigma_s^2 = \langle s^2\rangle - 1$, which provides a model-independent
scalar measure intermediate between the GUE
($\sigma^2_{\mathrm{GUE}} = 3\pi/8 - 1 \approx 0.178$) and GOE
($\sigma^2_{\mathrm{GOE}} = 4/\pi - 1 \approx 0.273$) references. We obtain
$\sigma^2_{\mathrm{num}} = 0.240 \pm 0.031$ for the numerical data and
$\sigma^2_{\mathrm{exp}} = 0.196 \pm 0.028$ for the experiment, both lying
between the GUE and GOE values and well above the closed-graph GUE result,
consistent with the partial degradation of repulsion expected from the
projection.

Finally, we verify that the observed deviation is not an artifact of
unresolved levels. Approximately $6\%$ of the resonances are missing from
the experimental spectrum owing to finite measurement resolution and
signal-to-noise constraints. The red dash-dotted curve in
Fig. \ref{fig:open}(a) shows the GUE surmise modified to account for a $6\%$
random fraction of missing levels; it remains close to the pure GUE
prediction and does not reproduce the GOE-like behavior of the data. The
shift toward GOE-like statistics is therefore a genuine consequence of the
real-axis projection of the open, non-Hermitian spectrum, and cannot be
attributed to incomplete level resolution.

\textbf{Long-range statistical analysis:} To probe whether the projection anomaly identified in the preceding subsection extends beyond
nearest-neighbor interactions, we evaluate the long-range spectral correlations of the 1D real-axis projection using the level number variance $\Sigma^2(L)$ and the Dyson--Mehta spectral rigidity $\Delta_3(L)$. Both statistics are computed from the globally (Weyl) unfolded spectrum over
the $3.30$--$5.30$~GHz sub-band and averaged over all realizations; the
results are shown in Figs. \ref{fig:open}(c) and \ref{fig:open}(d) for the
numerical (black diamonds) and experimental (pink circles) datasets, compared
with the Poisson, GOE, and GUE predictions.

The long-range statistics of the real-axis projection are non-universal and do
not conform cleanly to either Wigner--Dyson class. The number variance
$\Sigma^2(L)$ lies below the GUE prediction at essentially all scales and
develops pronounced quasi-periodic oscillations for $L\gtrsim2$; averaged over
representative windows we obtain $\Sigma^2_{\mathrm{num}}\approx0.35$, $0.42$,
$0.41$ and $\Sigma^2_{\mathrm{exp}}\approx0.30$, $0.38$, $0.46$ for
$L\in[0,2]$, $[2,4]$, $[6,10]$, well below both the GUE ($0.32$, $0.46$,
$0.58$) and the GOE ($0.41$, $0.66$, $0.86$) references. The spectral rigidity
$\Delta_3(L)$ behaves differently across scales: it follows a GOE-like trend up
to $L\approx4$, where the numerical data lie on or slightly above the GOE
curve ($\Delta_3^{\mathrm{num}}\approx0.14$ for $L\in[2,4]$, against
$\Delta_3^{\mathrm{GOE}}\approx0.13$ and $\Delta_3^{\mathrm{GUE}}\approx0.11$),
and then saturates below the GUE logarithm at larger $L$. We emphasize that at these intermediate scales the GOE and GUE predictions for $\Delta_3$ differ only modestly (by $\approx 0.02$ for $L\in[2,4]$), far less than for $\Sigma^2$ (where the two classes differ by $\approx 0.2$ over the same window), so $\Delta_3$ is the weaker discriminator here and its GOE-like trend alone should not be read as a class assignment. Rather, the consistent message of both observables is that the long-range correlations are dominated by finite-size and periodic-orbit effects rather than by universal RMT behavior.

This non-universal, sub-asymptotic behavior is precisely what is expected for a
finite quantum graph. Universal RMT correlations hold only in the window
$1\ll L\ll L_{\max}$, beyond which the rigidity saturates at a non-universal
value fixed by the shortest periodic orbits, with $L_{\max}\propto 1/T_{\min}$~\cite{Berry1985}; in a graph these shortest orbits are confined to individual
bonds and do not probe the global chaotic dynamics, which is known to produce
systematic deviations of the long-range statistics from the universal curve~\cite{Dietz2017}. We note that the universal regime is
bounded by the finite-size Heisenberg scale $L_H\sim N/2\pi$~\cite{French1978},
with $N_{\mathrm{num}}\approx67$ levels per realization in the complete
numerical spectrum ($L_H\approx10.7$) and $N_{\mathrm{exp}}\approx63$ resolved
levels in the experiment ($L_H\approx10.0$); beyond $L_H$ the saturated plateau
is governed by the finite spectral length rather than by the level-repulsion
exponent, and we assign no symmetry class from this regime.

Taken together, the long-range analysis reveals nonuniversal real-axis correlations and behavior consistent with the finite-size and periodic-orbit effects observed in the closed graph, indicating that opening the system only weakly alters its long-range spectral correlations. The GOE-like short-range trend is compatible with real-axis projection, while the intermediate-scale rigidity is not a symmetry-class discriminator. Neither observation provides evidence for restored time-reversal invariance, consistent with the elastic enhancement factor (Sec.~\ref{subsec:eef}); the non-Hermitian symmetry class is tested directly by the complex-plane analysis developed in the following subsection.

\subsection{Spectral statistics of the resonances in the complex plane}\label{subsec:complex}
The measurement of the elastic enhancement factor $\mathcal{W}_{2}^{(2)}(\nu) \approx 1$
confirms that time-reversal symmetry remains broken even in the strongly
coupled open regime. The
GOE-like behavior found in the 1D real-axis statistics cannot, therefore, signal a restoration of time-reversal symmetry; it is instead
consistent with the projection of the 2D resonance spectrum onto the real
frequency axis (Sec.~\ref{subsubsec:res_real}),
which weakens the effective level repulsion at the nearest-neighbor scale.
To reveal the intrinsic spectral correlations of the effective non-Hermitian
Hamiltonian, we now analyze the complex resonances $\tilde{\nu}_n = \nu_n - i\gamma_n/2$ directly in the 2D complex
plane. 

Compared with reference ensembles of the effective Hamiltonian matched to
the data, the short-range correlations of the resonances assign the measured
resonance spectra to class A, in agreement with the elastic enhancement
factor (Sec.~\ref{subsec:eef}), which follows the unitary ($\beta=2$)
prediction~\cite{Savin2006,Lawniczak2010} and confirms that the scattering
dynamics remain in the $\mathcal T$-broken class. Class AI$^\dagger$, which the open graph would
realize if the circulator did not break time-reversal invariance, is rejected: for samples of $N_{\mathrm{eff}}=3$ independent realizations, the goodness-of-fit test rejects class AI$^\dagger$ but not
class A, and the log-likelihood ratio places the measured spectra in the far
tail of class AI$^\dagger$, $P_{\mathrm{AI}^\dagger}= 0.0019$. Class A is
rejected for none of the values $N_{\mathrm{eff}}=1$ to $10$ for the measured spectra. Numerical spectra of the same graph, whose time-reversal invariance is broken by construction, are assigned to class A for
$N_{\mathrm{eff}}=2$, $3$, and $5$ and are never assigned to class
AI$^\dagger$. 
The width distribution, which neither class reproduces, is matched only
in its dispersion, $\xi$ (Sec.~\ref{subsubsec:res_assign}). The class-A ensembles also reproduce the real-part gap ratio
of the resonances, which lies closer to the GOE rather than to the GUE value: the
GOE-like real-axis statistics are compatible with the projection of
class-A spectra onto the real axis and do not require a restoration of
time-reversal invariance (Sec.~\ref{subsubsec:res_real}).

Class A is the expected class. A transposition symmetry
$\hat H_{\mathrm{eff}}=\hat U\hat H_{\mathrm{eff}}^{T}\hat U^{-1}$ of the
effective Hamiltonian, Eq.~\eqref{eq:effectiveH}, with $\hat U$ unitary, would
imply the antiunitary symmetry $\hat H_0=\hat U\hat H_0^{*}\hat U^{-1}$ of its
Hermitian part, the Hamiltonian of the closed graph, whose GUE statistics
exclude it (Sec.~\ref{subsec:closed}). The real-axis statistics of the resonances, however, show more small spacings than the GUE
(Sec.~\ref{sec:Statistical_real_complex}). The complex-plane statistics test
the symmetry class directly on the resonances.

We analyze $N_{\mathrm r}=30$ measured and $349$ numerical realizations of the
graph in the band $3.30$--$5.3\,\mathrm{GHz}$. The numerical spectra, for
which the circulator breaks time-reversal invariance by construction, test the
procedure on spectra of known symmetry. Each set of spectra is compared with its
own reference ensembles of classes A and AI$^\dagger$
(Sec.~\ref{subsec:matched}), with the absorption set by the attenuation
coefficient $\alpha_0=0.00624\,\mathrm{m}^{-1/2}$, Eq.~\eqref{eq:kappa_abs},
and the coupling matched to the normalized width dispersion $\xi$ of the spectra, $\xi=0.328$ (measured) and $0.324$ (numerical). The matched
	couplings correspond to $T_c(g)=0.834$ (A) and $0.772$ (AI$^\dagger$) for the
	measured and $0.829$ and $0.769$ for the numerical spectra, against the
	measured $T_c=0.854(20)$ and the model value $0.854$. With a mean resonance
width of $0.75\Delta_{\mathrm W}$ ($\mathcal K=0.747$ and $0.744$), the imaginary parts within a realization
scatter by only $\xi\Delta_{\mathrm W}/2=0.16\Delta_{\mathrm W}$: the resonances form a narrow
band along the real axis. 

\subsubsection{Effective number of independent realizations}\label{subsubsec:res_neff}
Successive realizations are small deformations of the same graph: between
	adjacent realizations, one bond-length step apart, the real parts of the
	paired resonances move by only $0.071$ (measured) and $0.026$ (numerical)
	mean spacings rms. The
	realizations of a sequence therefore share part of their resonance
	configuration and carry fewer independent spectra than their number: the
	persistence of the resonance positions gives $N_{\mathrm{eff}}=1.4$ to $3.3$
	(Appendix~\ref{app:neff}). The tests use $N_{\mathrm{eff}}=3$, the value $3.32$ (measured) and $2.79$
	(numerical) of the three-pole model rounded to the nearest integer; the most conservative choice gives $1.54$ and $1.43$,
	at which the measured spectra are still assigned to class A, with
	$P_{\mathrm{AI}^\dagger}\approx0.02$, whereas the numerical spectra, with
	$P_{\mathrm{AI}^\dagger}\approx0.05$, are not (Sec.~\ref{subsubsec:res_assign}).
	Table~\ref{tab:assign} also gives $N_{\mathrm{eff}}=1$ and $2$, and
	Appendix~\ref{app:neff} the full dependence on $N_{\mathrm{eff}}$.

\subsubsection{Nearest-neighbor spacing distribution}\label{subsubsec:res_nnsd}
\begin{figure*}[t]
	\centering
	\rotatebox{0}{\includegraphics[width=1\textwidth,
	height=1\textheight, keepaspectratio]{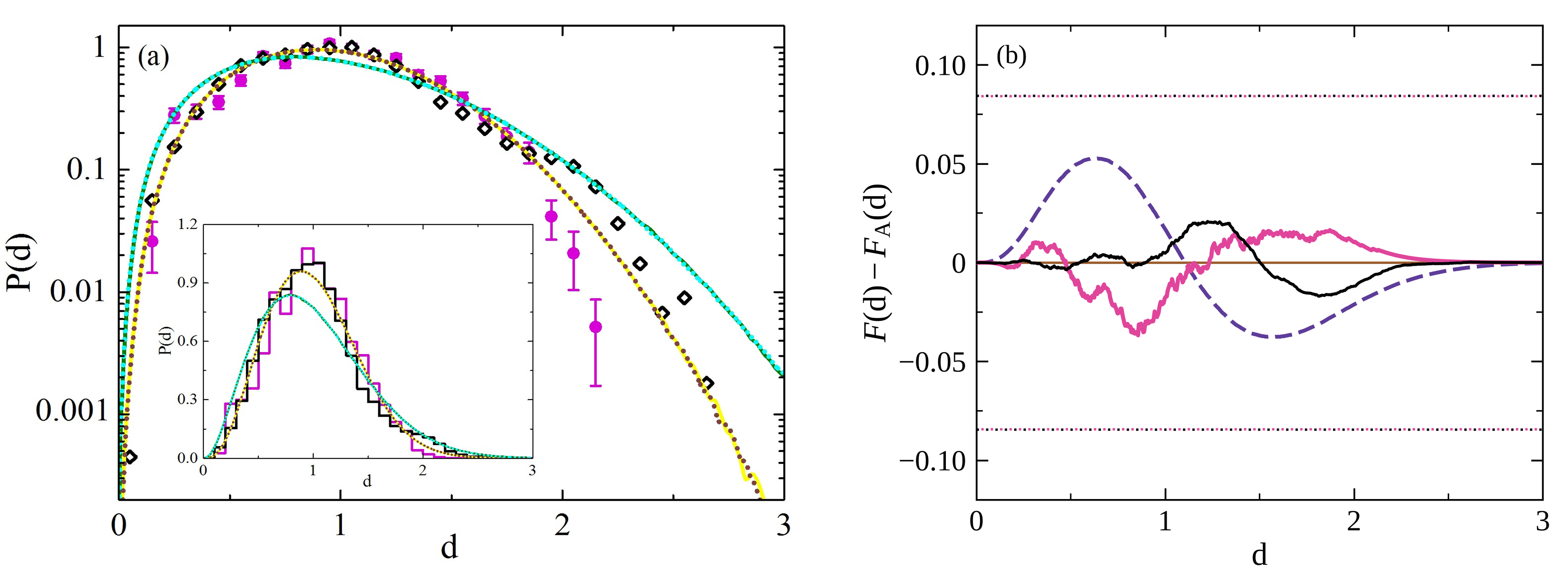}}
\caption{Nearest-neighbor spacing distribution of the
	unfolded spacings, pooled over the $N_{\mathrm r}=30$ measured and the $N_{\mathrm r}=349$
	numerical realizations. (a) $P(d)$ on a logarithmic scale for the measured
	(filled magenta circles, with counting errors of independent spacings) and numerical (open black diamonds) spectra, in bins of width $0.1$, and for the reference ensembles of class A matched to the numerical (yellow solid line) and measured (brown dotted line) spectra and of class AI$^\dagger$ matched to the numerical (green solid line) and measured (cyan dotted line) spectra; the two matchings of each class are indistinguishable. Inset: the same on a linear scale, with the measured (magenta) and numerical (black) distributions as histograms. (b) Residual cumulative distribution
	$F(d)-F_{\mathrm A}(d)$: difference between the empirical cumulative
	distribution $F(d)$ of the measured (thick magenta line) and numerical (thin black line) spectra and that of class A matched to them, $F_{\mathrm A}(d)$, so that class A itself is the horizontal brown line at zero; dashed purple: class difference
	$F_{\mathrm{AI}^\dagger}(d)-F_{\mathrm A}(d)$, the same for both matchings to within $0.002$. Dotted lines, in the colors of the data: $\pm0.084$, the $95\%$ quantile of the Kolmogorov--Smirnov distance from class A for samples of $N_{\mathrm{eff}}=3$ realizations of class A (both data sets).}
	\label{fig:nnsd}
\end{figure*}

The nearest-neighbor spacing distributions of the measured and numerical
spectra follow class A (Fig.~\ref{fig:nnsd}). Their Kolmogorov--Smirnov distances from class A, $0.037$ and $0.021$, are half or less those from class
AI$^\dagger$, $0.078$ and $0.052$. The classes differ mainly at small
spacings, where the weaker effective repulsion of class AI$^\dagger$ produces
an excess of spacings; in the residual cumulative distribution, which requires
no binning, the class difference $F_{\mathrm{AI}^\dagger}(d)-F_{\mathrm A}(d)$
reaches $0.053$ at $d\approx0.63$ (Fig.~\ref{fig:nnsd}(b)). Neither data set
shows this excess: for $d\lesssim1$ both residuals $F(d)-F_{\mathrm A}(d)$,
with $F(d)$ the empirical cumulative distribution, do not exceed $+0.010$, and the
largest deviation of the measured spectra, at $d\approx0.85$, has the sign
opposite to the class difference. These distances do not depend on $N_{\mathrm{eff}}$, which sets only their
significance. For samples of three realizations, the $95\%$ quantile of the
Kolmogorov--Smirnov distance from class A, $0.084$ [dotted lines in
Fig.~\ref{fig:nnsd}(b)], exceeds all four distances; this statistic resolves
neither class at this $N_{\mathrm{eff}}$. The Cram\'er--von Mises statistic, which accumulates the deviations over all
spacings, rejects class AI$^\dagger$ for the measured spectra from $N_{\mathrm{eff}}=3$ on (Holm-adjusted $p=0.024$ at $N_{\mathrm{eff}}=3$) and for the numerical spectra from $N_{\mathrm{eff}}=5$ on; at
$N_{\mathrm{eff}}=3$ the numerical spectra are assigned to class A by the
log-likelihood ratio (Sec.~\ref{subsubsec:res_assign}). Neither statistic
rejects class A for either set at any tested $N_{\mathrm{eff}}$; only the
Mahalanobis distance test does, for $N_{\mathrm{eff}}\ge10$ (numerical) and $15$ (measured)
(Table~\ref{tab:assign} and Appendix~\ref{app:neff}). Beyond $d\approx1.9$ the tails deviate from class A in opposite directions
(Fig.~\ref{fig:nnsd}(a)): the measured spectra hold $0.7\%$ and the numerical
spectra $3.8\%$ of the spacings, against $2.2\%$ for class A and $4.8\%$ for
class AI$^\dagger$, in line with their spacing variances (Table~\ref{tab:obs}).
Each deviation amounts to about one spacing per realization and is not
resolved.

\subsubsection{Spacing ratios, spacing variance, and the uncorrelated control}\label{subsubsec:res_obs}

\begin{figure*}[tb]
	\begin{center}
		\rotatebox{0}{\includegraphics[width=1\textwidth,
			height=1\textheight, keepaspectratio]{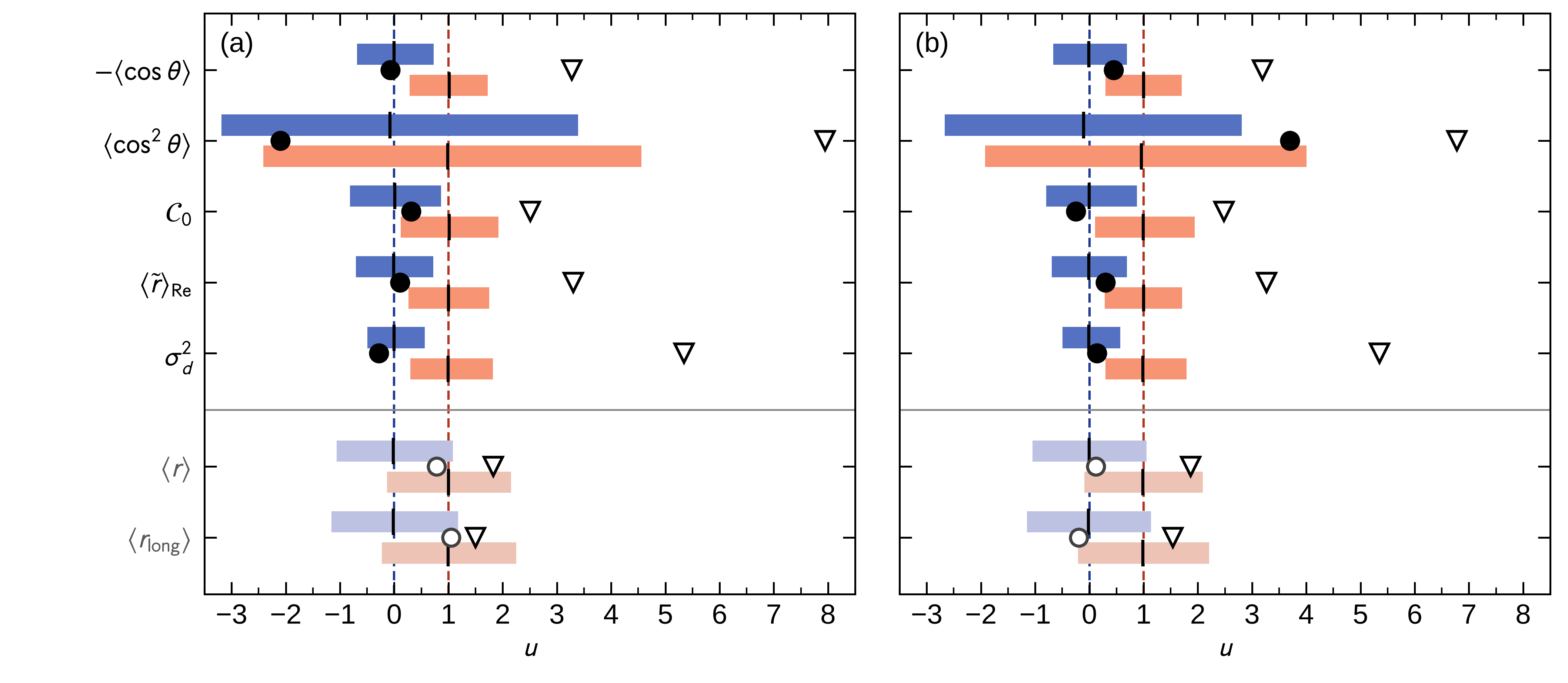}}
	\caption{Reduced coordinate $u$ (Table~\ref{tab:obs}) of the
		seven short-range observables for the measured (a) and numerical (b) spectra;
		$u=0$ and $u=1$ (blue and red dashed lines) are the means of classes A and
		AI$^\dagger$. Above the horizontal line, the five observables admitted to
		$\mathbf y$; below it, the two not admitted (names in gray). Circles: data, pooled over all
		realizations, filled for the admitted and open for the not admitted
		observables. Bars: central $90\%$ of $u$ over $9999$ samples, each of
		$N_{\mathrm{eff}}=3$ independent realizations, of class A (upper bar, blue) and class
		AI$^\dagger$ (lower bar, orange), pale for the observables not admitted; short
		vertical lines: medians. Downward triangles: uncorrelated control, at
		$u_{\mathrm P}=1+\delta_{\mathrm P}$, so that an observable is admitted if
		$u_{\mathrm P}>2$. All bars and symbols lie at their true positions on a linear axis,
		$-3.5\le u\le 8.5$; none is truncated. The class separation of
		$\langle\cos^2\theta\rangle$, $\Delta u=1$, is less than a fifth of the widths of its bars, the widest in the figure.}
		\label{fig:ucoord}
	\end{center}
\end{figure*}

On each observable admitted to the class comparison, the measured spectra lie
closer to class A than to class AI$^\dagger$ (Table~\ref{tab:obs},
Fig.~\ref{fig:ucoord}). Individually, the observables separate the classes by
at most three standard deviations of a sample of three realizations; the
assignment therefore rests on the log-likelihood ratio of their joint
distribution, which weights each observable by its class separation relative
to its fluctuations and accounts for their correlations.

Because the resonances form a narrow band along the real axis, their nearest
and next-to-nearest neighbors lie predominantly along this axis, and the
complex-plane observables depart from their two-dimensional values even
without spectral correlations. For uncorrelated points, the two displacements
are isotropic in two dimensions, $\langle\cos^2\theta\rangle=1/2$, and
collinear in one, $\cos^2\theta=1$, while $\langle r\rangle$ falls from $2/3$
to $1/2$~\cite{Sa2020,Akemann2026}. The uncorrelated control (Sec.~\ref{subsec:matched})
lies between these limits, $\langle\cos^2\theta\rangle=0.71$, whereas its
$\langle\tilde r\rangle_{\mathrm{Re}}$, which depends on the real parts alone,
keeps the Poisson value~\cite{Atas2013}. The two angular moments, the aligned
fraction $\mathcal C_0$, $\langle\tilde r\rangle_{\mathrm{Re}}$, and
$\sigma_d^2$ pass the admission rule. The radial moments $\langle r\rangle$ and $\langle r_{\mathrm{long}}\rangle$
do not qualify: their control lies within one class separation of class
AI$^\dagger$ (Table~\ref{tab:obs}). For a real spectrum the ratio is real, and
the anti-alignment of the neighbors on a rigid spectrum enters through its
sign~\cite{Sa2020}, which $\langle r\rangle$ discards. In the band, the planar measure~\cite{Sa2020} suppresses
distances between uncorrelated resonances below the transverse scale
$\xi\Delta_{\mathrm W}/2$ and raises their $\langle r\rangle$ toward class
AI$^\dagger$, whose small spacings are already suppressed by level repulsion.
Restricted to $|\mathrm{Im}\,\delta|\le|\mathrm{Re}\,\delta|$,
$\langle r_{\mathrm{long}}\rangle$ also discards the close pairs separated
mainly by their imaginary parts, which are most frequent in the control, and
brings it closer still to class AI$^\dagger$.

For every observable, the control, class AI$^\dagger$, and class A are ordered
monotonically, consistent with the correlations of the Hermitian part along
the band, GOE in class AI$^\dagger$ and GUE in class
A (Sec.~\ref{subsec:matched}). In both classes
$-\langle\cos\theta\rangle>0$: the two neighbors tend to lie on opposite sides
along the band; the uncorrelated control has the opposite sign, consistent with the
boundary-induced angular effects found for uncorrelated
points~\cite{Akemann2026}.

The measured values lie within $1.1$ standard deviations of class A on all
five admitted observables, and three of them, $-\langle\cos\theta\rangle$,
$\langle\tilde r\rangle_{\mathrm{Re}}$, and $\sigma_d^2$, lie $2.0$ to $2.8$
standard deviations from class AI$^\dagger$. The numerical spectra are closer
to class A on four of the five observables. The exception,
$\langle\cos^2\theta\rangle$, has the smallest class separation; there the
numerical value lies on the side of the uncorrelated control and the measured
value on the opposite side, $2.2$ standard deviations apart, a difference not
unusual among five observables. The two radial moments that are not admitted
lie closer to class AI$^\dagger$ for the measured spectra and closer to class
A for the numerical ones.	
	\begin{table*}
		\caption{\label{tab:obs}Short-range spectral observables for the data ($y$ is the value of each observable for the data, evaluated from all realizations together), the reference ensembles of classes A and AI$^\dagger$ ($\bar y_{\mathrm A}$, $\bar y_{\mathrm{AI}^\dagger}$, matched separately to each data set), and the uncorrelated control ($y_{\mathrm P}$). An
			observable is admitted if $\delta_{\mathrm P}=(y_{\mathrm P}-\bar y_{\mathrm{AI}^\dagger})/
			(\bar y_{\mathrm{AI}^\dagger}-\bar y_{\mathrm A})>1$, i.e., if the control lies
			beyond class AI$^\dagger$ by more than the class separation; the admitted values of
			$y$ form the data vector $\mathbf y$, compared with the class mean vectors
			$\bar{\mathbf y}_X$ (Sec.~\ref{subsec:matched}). The reduced coordinate
			$u=(y-\bar y_{\mathrm A})/(\bar y_{\mathrm{AI}^\dagger}-\bar y_{\mathrm A})$ is $0$
			for class A and $1$ for class AI$^\dagger$; $z_X=(y-\bar y_X)/s_X$ is the deviation
			from class $X$ in standard deviations $s_X$ of class-$X$ samples of three
			realizations, and scales approximately as $(N_{\mathrm{eff}}/3)^{1/2}$ for
			$N_{\mathrm{eff}}$ realizations. Where the class separation is smaller than
			$s_{\mathrm A}$, as for $\langle\cos^2\theta\rangle$, $|u|$ exceeds $|z_{\mathrm A}|$
			(Fig.~\ref{fig:ucoord}). Derived quantities are computed from unrounded values.}
		\small\setlength{\tabcolsep}{4pt}
		\begin{ruledtabular}
			\begin{tabular}{l@{\hspace{16pt}}cccccccccc}
				& \multicolumn{4}{c}{Value} & & Admission & & \multicolumn{3}{c}{Comparison with the classes} \\
				\cline{2-5}\cline{7-7}\cline{9-11}
				& Data & Class A & Class AI$^\dagger$ & Control & & & & Reduced & \multicolumn{2}{c}{Deviation from class} \\
				\cline{10-11}
				Observable & $y$ & $\bar y_{\mathrm A}$ & $\bar y_{\mathrm{AI}^\dagger}$ & $y_{\mathrm P}$
				& & $\delta_{\mathrm P}$ & & $u$ & $z_{\mathrm A}$ & $z_{\mathrm{AI}^\dagger}$ \\
				\hline
				\multicolumn{11}{l}{\vsev{Measured spectra}}\\
				\multicolumn{11}{l}{\quad\vsev{Admitted, $\delta_{\mathrm P}>1$: components of $\mathbf y$}}\\
				\qquad $-\langle\cos\theta\rangle$            & 0.424 & 0.413 & 0.261 & $-0.085$ & & 2.27 & & $-0.07$ & $+0.17$ & $+2.44$ \\
				\qquad $\langle\cos^2\theta\rangle$           & 0.841 & 0.813 & 0.799 & $\phantom{-}0.707$ & & 6.95 & & $-2.10$ & $+1.05$ & $+1.45$ \\
				\qquad $\mathcal C_0$                         & 0.221 & 0.203 & 0.261 & $\phantom{-}0.348$ & & 1.51 & & $+0.31$ & $+0.61$ & $-1.26$ \\
				\qquad $\langle\tilde r\rangle_{\mathrm{Re}}$ & 0.556 & 0.562 & 0.509 & $\phantom{-}0.387$ & & 2.30 & & $+0.11$ & $-0.24$ & $+1.97$ \\
				\qquad $\sigma_d^2$                           & 0.144 & 0.164 & 0.234 & $\phantom{-}0.535$ & & 4.35 & & $-0.29$ & $-0.89$ & $-2.81$ \\
				\multicolumn{11}{l}{\quad\vsev{Not admitted, $\delta_{\mathrm P}\le1$}}\\
				\qquad $\langle r\rangle$                     & 0.594 & 0.616 & 0.588 & $\phantom{-}0.564$ & & 0.83 & & $+0.78$ & $-1.20$ & $+0.31$ \\
				\qquad $\langle r_{\mathrm{long}}\rangle$     & 0.605 & 0.633 & 0.606 & $\phantom{-}0.593$ & & 0.50 & & $+1.05$ & $-1.48$ & $-0.06$ \\
				\hline
				\multicolumn{11}{l}{\vsev{Numerical spectra}}\\
				\multicolumn{11}{l}{\quad\vsev{Admitted, $\delta_{\mathrm P}>1$: components of $\mathbf y$}}\\
				\qquad $-\langle\cos\theta\rangle$            & 0.347 & 0.418 & 0.260 & $-0.085$ & & 2.19 & & $+0.45$ & $-1.08$ & $+1.29$ \\
				\qquad $\langle\cos^2\theta\rangle$           & 0.758 & 0.817 & 0.801 & $\phantom{-}0.710$ & & 5.78 & & $+3.70$ & $-2.21$ & $-1.49$ \\
				\qquad $\mathcal C_0$                         & 0.189 & 0.203 & 0.262 & $\phantom{-}0.350$ & & 1.48 & & $-0.25$ & $-0.49$ & $-2.29$ \\
				\qquad $\langle\tilde r\rangle_{\mathrm{Re}}$ & 0.547 & 0.563 & 0.509 & $\phantom{-}0.386$ & & 2.27 & & $+0.30$ & $-0.70$ & $+1.61$ \\
				\qquad $\sigma_d^2$                           & 0.174 & 0.165 & 0.234 & $\phantom{-}0.538$ & & 4.35 & & $+0.14$ & $+0.43$ & $-1.90$ \\
				\multicolumn{11}{l}{\quad\vsev{Not admitted, $\delta_{\mathrm P}\le1$}}\\
				\qquad $\langle r\rangle$                     & 0.613 & 0.616 & 0.587 & $\phantom{-}0.562$ & & 0.86 & & $+0.12$ & $-0.19$ & $+1.31$ \\
				\qquad $\langle r_{\mathrm{long}}\rangle$     & 0.638 & 0.633 & 0.606 & $\phantom{-}0.591$ & & 0.54 & & $-0.20$ & $+0.28$ & $+1.63$ \\
			\end{tabular}
		\end{ruledtabular}
	\end{table*}

\subsubsection{Symmetry-class assignment}\label{subsubsec:res_assign}
\begin{figure*}[tb]
	\begin{center}
		\rotatebox{0}{\includegraphics[width=1\textwidth,
			height=0.5\textheight, keepaspectratio]{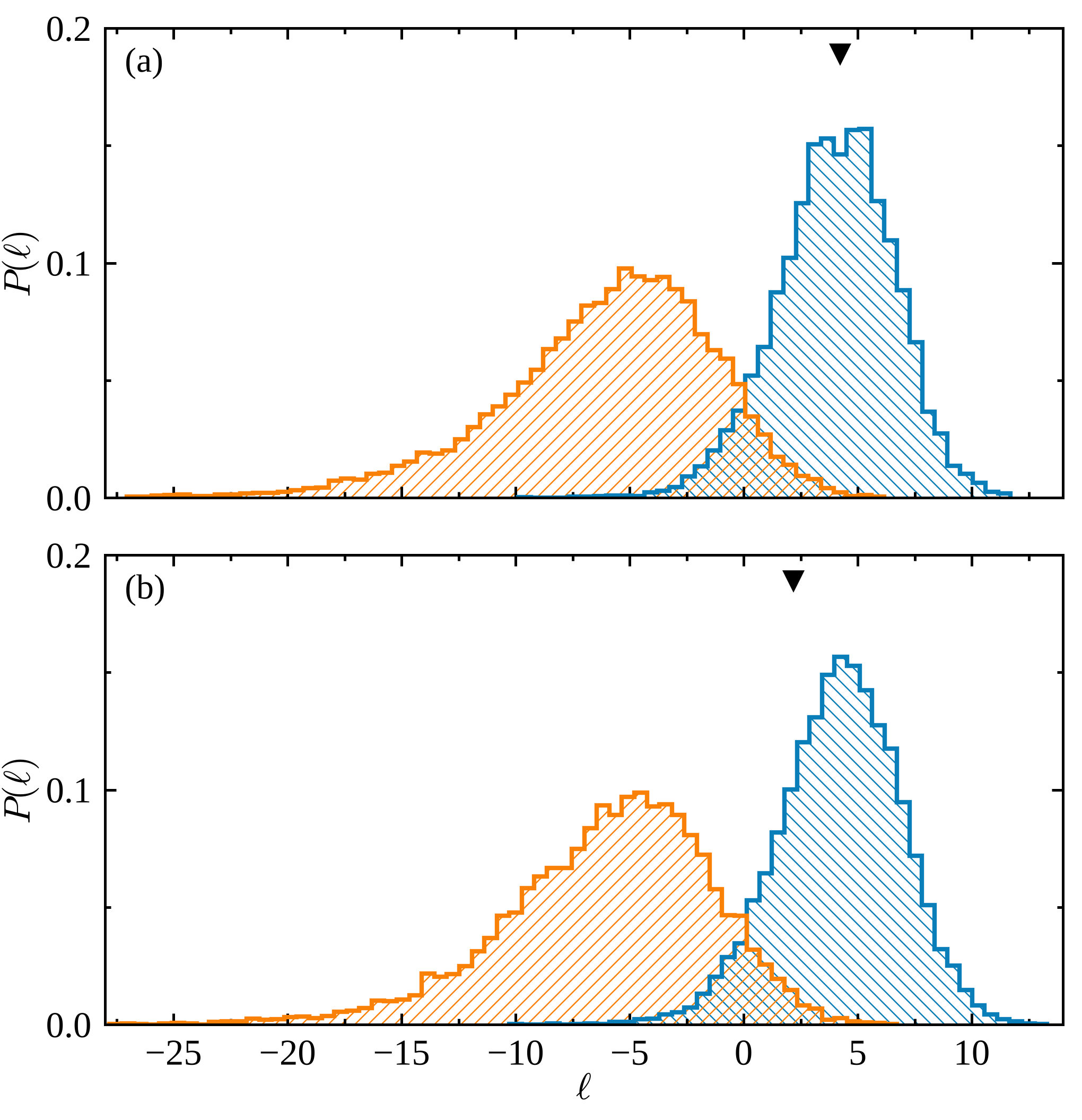}}
		\caption{Probability densities $P(\ell)$ of the log-likelihood ratio $\ell$,
			Eq.~\eqref{eq:loglr}, over $9999$ samples, each of $N_{\mathrm{eff}}=3$ independent realizations, of the reference ensembles of class A (blue, hatched from upper left to lower right) and class AI$^\dagger$ (orange, hatched from lower left to upper right) matched to the measured (a)
			and numerical (b) spectra; the cross-hatched region is the overlap of the two. Bin width $0.554$ (a) and $0.548$ (b); each density is normalized to unit area over all $9999$ values ($0.04\%$ (a) and $0.03\%$ (b) of the class-AI$^\dagger$ values lie below the plotted range, $\ell<-28$); $\ell>0$ favors class A. Black triangles at the top of the panels: $\ell_{\mathrm{obs}}$. The area of the class-AI$^\dagger$
			distribution to the right of $\ell_{\mathrm{obs}}$ $P_{\mathrm{AI}^\dagger}$, that of the class-A distribution to its left $P_{\mathrm A}$ (Table~\ref{tab:assign}).}
		\label{fig:llr}
	\end{center}
\end{figure*}

The joint distribution of the five admitted observables assigns both the
measured and the numerical spectra to class A (Table~\ref{tab:assign},
Fig.~\ref{fig:llr}). At $N_{\mathrm{eff}}=3$ the goodness-of-fit tests reject
class A for neither set of spectra and reject class AI$^\dagger$ for the
measured spectra, through the Cram\'er--von Mises statistic. The
log-likelihood ratio places the measured spectra at the center of the class-A
distribution, $P_{\mathrm A}=0.51$, and in the far tail of the
class-AI$^\dagger$ distribution, $P_{\mathrm{AI}^\dagger}=0.002$. The two
distributions are well separated: for spectra of class A the test reaches
$P_{\mathrm{AI}^\dagger}<0.05$ with a probability of about $0.9$.

Only the significance of the assignment depends on $N_{\mathrm{eff}}$. Class A is rejected for no $N_{\mathrm{eff}}$ from $1$ to $10$, three times
the larger persistence estimate, and the measured spectra are assigned to it
throughout; at the most conservative estimate, $N_{\mathrm{eff}}=1.54$,
interpolation gives $P_{\mathrm{AI}^\dagger}\approx0.02$
(Appendix~\ref{app:neff}).

Artifacts can favor class A only if they act like a stronger effective
repulsion: on every admitted observable the uncorrelated control lies beyond
class AI$^\dagger$, so that noise in the pole positions or a random loss of
resonances moves the data toward class AI$^\dagger$. The measured spectra have
fewer large spacings than class A, for reasons that remain open; a loss of resonances would add large spacings, whereas spurious poles in large gaps would remove them. This deficit places
$\sigma_d^2$ below class A but accounts for only about a fifth of its distance
from class AI$^\dagger$, and the Cram\'er--von Mises distance from class
AI$^\dagger$ arises at intermediate spacings, $0.5\lesssim d\lesssim1.1$
(Fig.~\ref{fig:nnsd}(b)). Of the observables not built from the unfolded
spacings, $-\langle\cos\theta\rangle$ and $\langle\tilde r\rangle_{\mathrm{Re}}$
lie closest to class A and farthest from class AI$^\dagger$
(Table~\ref{tab:obs}).

The resonance widths enter the comparison only through the matching of $\xi$,
the removal of the broadest resonances, and the transverse profile of the
band. Their distribution is nonuniversal: the lead widths fluctuate much less
than random-matrix theory predicts at the measured coupling, and neither class
reproduces it, for the measured and the numerical spectra alike
(Appendix~\ref{app:widths}). Because the numerical spectra share this lead-width mismatch and are never assigned to class AI$^\dagger$, the mismatch does not by itself cause these known class-A spectra to be assigned to class AI$^\dagger$. The coupling implied by $\xi$ gives a transmission coefficient within $0.7$ standard deviations of the measured one in class A and $2.2$ below it in class AI$^\dagger$, a
consistency check rather than a test, since the coupling is fixed by $\xi$.

	\begin{table*}
	\caption{\label{tab:assign}Class assignment for samples of
			$N_{\mathrm{eff}}=1$, $2$, and $3$ realizations of the reference ensembles.
			Goodness of fit: Monte Carlo $p$ values of the Kolmogorov--Smirnov
			($p_{\mathrm{KS}}$), Cram\'er--von Mises ($p_{\mathrm{CvM}}$), and
			Mahalanobis ($p_{D^2}$) statistics before the Holm correction
			(Sec.~\ref{subsec:matched}); an asterisk marks a Holm-adjusted $p$ value of
			at most $0.05$, which rejects the class. Log-likelihood ratio:
			$\ell_{\mathrm{obs}}$, Eq.~\eqref{eq:loglr}, and its tail probabilities
			$P_{\mathrm{AI}^\dagger}=P(\ell\ge\ell_{\mathrm{obs}}\,|\,\mathrm{AI}^\dagger)$
			and $P_{\mathrm A}=P(\ell\le\ell_{\mathrm{obs}}\,|\,\mathrm A)$ with Monte
			Carlo standard errors (binomial; between seeds, $\ell_{\mathrm{obs}}$
				varies by up to about $0.1$, Sec.~\ref{subsec:matched}). Class: assigned class; ---: none (numerical spectra,
			$N_{\mathrm{eff}}=1$: neither tail probability below $0.05$). The text uses
			$N_{\mathrm{eff}}=3$; Table~\ref{tab:neff} in
			Appendix~\ref{app:neff} adds $N_{\mathrm{eff}}=5$, $10$, and $15$.}
	\small\setlength{\tabcolsep}{3pt}
	\begin{ruledtabular}
		\begin{tabular}{ccccccccccc}
			& \multicolumn{3}{c}{Class A} & \multicolumn{3}{c}{Class AI$^\dagger$}
			& \multicolumn{4}{c}{Log-likelihood ratio} \\
			\cline{2-4}\cline{5-7}\cline{8-11}
			$N_{\mathrm{eff}}$ & $p_{\mathrm{KS}}$ & $p_{\mathrm{CvM}}$ & $p_{D^2}$
			& $p_{\mathrm{KS}}$ & $p_{\mathrm{CvM}}$ & $p_{D^2}$
			& $\ell_{\mathrm{obs}}$ & $P_{\mathrm{AI}^\dagger}$ & $P_{\mathrm A}$ & Class \\
			\hline
			\multicolumn{11}{l}{Measured spectra}\\
			1 & 0.9999 & 0.9978 & 0.9273 & 0.7623 & 0.2453 & 0.5588 & $+1.81$ & 0.0379(19) & 0.5716(49) & A \\
			2 & 0.9894 & 0.9121 & 0.7518 & 0.2994 & 0.0366 & 0.1843 & $+3.04$ & 0.0086(9) & 0.5458(50) & A \\
			3 & 0.9268 & 0.7450 & 0.5540 & 0.1026 & 0.0079 & 0.0484 & $+4.23$ & 0.0019(4) & 0.5136(50) & A \\
			\hline
			\multicolumn{11}{l}{Numerical spectra}\\
			1 & 1.0000 & 1.0000 & 0.8165 & 0.9893 & 0.5899 & 0.6482 & $+1.21$ & 0.0756(26) & 0.3861(49) & --- \\
			2 & 1.0000 & 0.9998 & 0.4608 & 0.8447 & 0.2067 & 0.2556 & $+1.63$ & 0.0334(18) & 0.2755(45) & A \\
			3 & 1.0000 & 0.9952 & 0.2480 & 0.6002 & 0.0757 & 0.0812 & $+2.18$ & 0.0146(12) & 0.2133(41) & A \\
		\end{tabular}
	\end{ruledtabular}
\end{table*}

\subsubsection{Projection onto the real axis}\label{subsubsec:res_real}

The assignment to class A is compatible with the GOE-like real-axis
statistics of the open graph (Sec.~\ref{sec:Statistical_real_complex}), which
seem to contradict its broken time-reversal invariance. The numerical
spectra, whose time-reversal invariance is broken by construction, show the
same GOE-like real-axis statistics; these statistics therefore do not indicate
time-reversal invariance of the open graph. Resonances separated by their
imaginary parts can have nearly equal real parts, which weakens the level
repulsion of the resonance positions~\cite{Poli2012} and decorrelates them as
the non-Hermiticity grows: in class A, as shown for the elliptic ensemble~\cite{Bothner2024},
the real-part statistics move from those of the GUE toward those of
uncorrelated levels and need not be those of the GOE. In the matched
ensembles, which include the removal of the broadest resonances,
$\langle\tilde r\rangle_{\mathrm{Re}}$ falls from the GUE value, $0.5996$, to
$0.562$ in class A, closer to the GOE value, $0.5307$~\cite{Atas2013}; class
AI$^\dagger$ gives $0.509$. The measured and numerical values, $0.556$ and
$0.547$, agree with class A, and the measured value lies $2.0$ standard
deviations from class AI$^\dagger$ (Table~\ref{tab:obs}). What misleads is the
comparison with the Hermitian ensembles: compared with the matched non-Hermitian ensembles, the real-part gap ratio favors class A, as does the joint complex-plane analysis (Sec.~\ref{subsubsec:res_assign}).

\subsection{Dependence of the spectral statistics on the circulator vertex model} \label{subsec:equivalence}

All results presented above were obtained with the frequency-independent
circulator matrix of Eq. (\ref{eq:circulator}). We now repeat the full analysis with the frequency-dependent model of Eq. (\ref{eq:continuation}), rebuilding the vertex matrix at every frequency, with the reference frequency at the center of the
analysis band, $\nu_0=4.3$~GHz, and using the same $349$ network realizations, the same absorption model, and the same resonance extraction and unfolding procedures as before.

\begin{figure*}[tb]
	\begin{center}
		\rotatebox{0}{\includegraphics[width=1\textwidth,
			height=0.9\textheight, keepaspectratio]{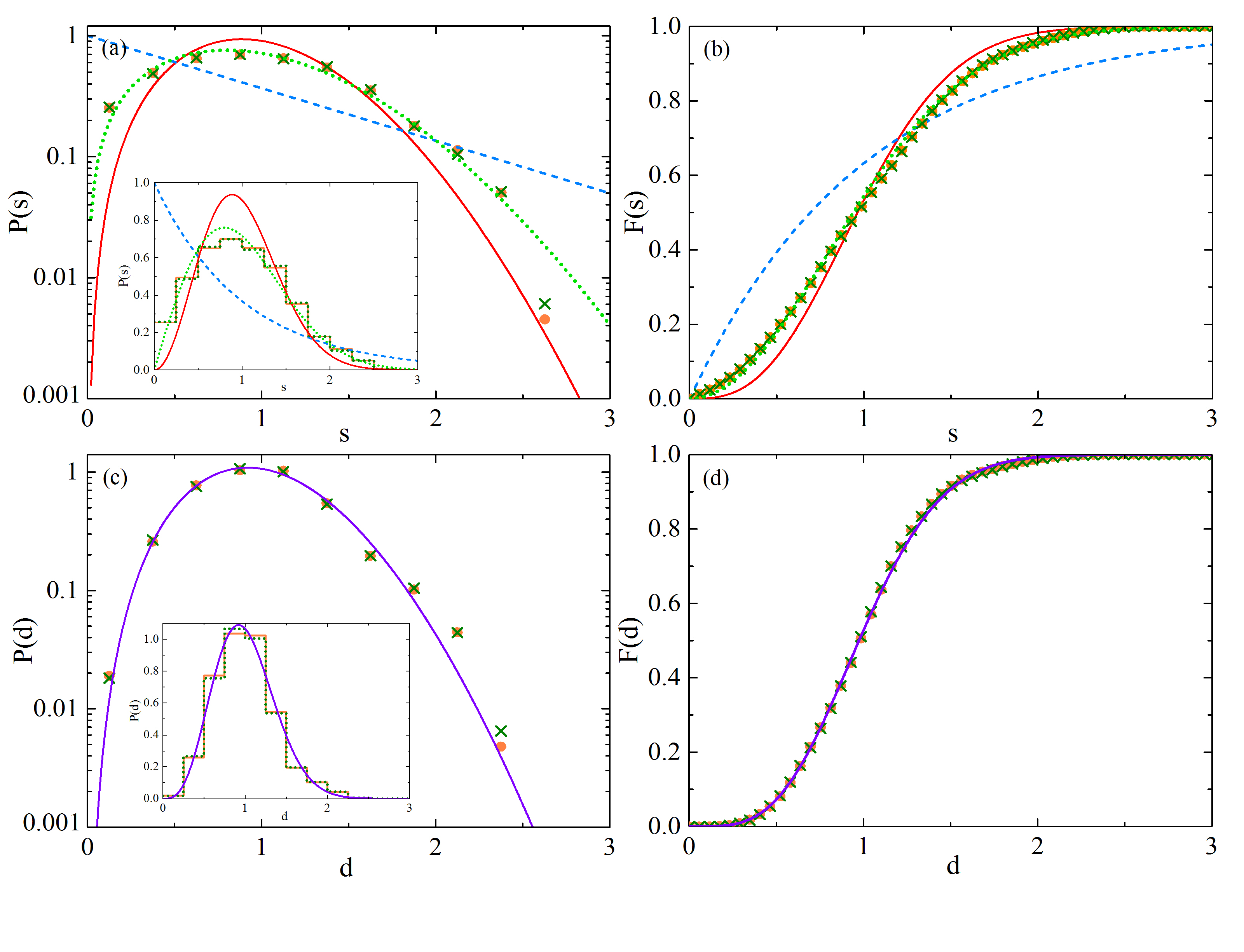}}
		\caption{Comparison of the frequency-independent (orange full circles) and frequency-dependent (dark green crosses) circulator models for the open quantum graph over $\nu\in[3.3,5.3]$~GHz, with the reference frequency of Eq. (\ref{eq:continuation}) at the band center, $\nu_0=4.3$~GHz. (a) Real-axis nearest-neighbor spacing distribution $P(s)$ on a semi-logarithmic scale, with the inset showing the same distribution on a linear scale. (b) Corresponding CDF $F(s)$. (c) Complex-plane spacing distribution $P(d)$ on a semi-logarithmic scale, with the inset showing the same distribution on a linear scale. (d) Corresponding CDF $F(d)$. In panels (a) and (b) the Poisson (blue dashed), GOE (green dotted), and GUE (red solid) references are shown for comparison; in panels (c) and (d) the solid purple curve is the GinUE surmise~\cite{Grobe1988}. The two models agree within the statistical uncertainties in all four panels.}
		\label{fig:equivalence}
	\end{center}
\end{figure*}

Figure \ref{fig:equivalence} compares the two models over the
$3.3$--$5.3$~GHz band. Panels (a) and (b) show the real-axis nearest-neighbor spacing distribution $P(s)$ and cumulative distribution function $F(s)$; panels (c) and (d) show the corresponding complex-plane distributions $P(d)$
and $F(d)$. In all four panels the two models agree within the statistical uncertainties. The real-axis distributions reproduce the same GOE-like behavior, with an approximately linear repulsion at small spacings, and the
two cumulative distributions coincide. The complex-plane distributions reproduce the same suppression of small spacings, consistent with the GinUE surmise (Eq.~\ref{eq:ghs}), and the cumulative distributions (Eq.~\ref{eq:ghs_cdf}) are indistinguishable.

The two models produce different individual eigenfrequencies, since the vertex scattering matrices coincide only at $\nu_0$. The agreement of the spectral statistics reflects the fact that the fluctuation properties are governed by
the symmetry class rather than by the detailed form of the vertex scattering matrix: both models are unitary and break time-reversal symmetry at every frequency.

The same agreement is obtained after removal of the broadest resonances, and for the closed graph over the full $3.3$--$8.0$~GHz range with $\nu_0=5.65$~GHz. The two models treat the circulator vertex differently, the frequency-independent matrix reproducing the flat response of the circulator over its operating band and Eq. (\ref{eq:continuation}) carrying the frequency
dependence of the quantum-graph vertex conditions. That both yield the same spectral statistics shows that the fluctuation properties reported in this work are not sensitive to this choice. In particular, the GOE-like behavior of the real-axis statistics and its resolution into GinUE statistics in the complex plane are not artifacts of the vertex model.
The results presented above further strengthen the experimentally verified observation~\cite{Lawniczak2010} that microwave networks containing a circulator are a good model for quantum graphs with $\mathcal{T}$-invariance violation.\\

\section{Summary and Conclusion}\label{sec:conclusion}

 In this study, we examined the spectral and scattering statistics of a chaotic microwave graph exhibiting broken time-reversal ($\mathcal T$) symmetry. We considered both closed, dissipation-free graphs and open graphs with internal absorption, possessing two single-mode leads with a transmission coefficient of $T_c = 0.854(20)$. We aimed to establish whether the symmetry class of an open system even with significant total absorption strength, $\gamma^{tot} \simeq 5.2$, could be identified based on its resonances and to understand why standard real-axis statistics suggest a change in symmetry class. The closed graph belongs to the GUE universality class. Its spacing variance, $\sigma_s^2\approx0.176$, is approximately equal to the GUE value, 0.178, and the level number variance and the Dyson--Mehta rigidity follow the GUE up to a saturation scale set by the shortest periodic orbits.
The situation is different for the open graph. The real-axis nearest-neighbor spacing distribution approaches a GOE-like form, and the long-range statistics were increased slightly, as expected for systems described by the missing level statistics. At the same time, the elastic enhancement factor, $\mathcal{W}^{(2)}_2(\nu)\approx1$, shows that the scattering dynamics remain in the $\mathcal T$-broken class. These two observations seem to contradict each other.

The comparison with matched non-Hermitian reference ensembles shows that the two observations are compatible. Since the resonances
are in the regime of weak non-Hermiticity, where no closed-form results for the spacing statistics are available, we compared them with reference ensembles of the effective Hamiltonian matched to the data, for class A (no transposition symmetry) and class AI$^\dagger$ (complex symmetric). Only observables for which uncorrelated resonances cannot mimic class AI$^\dagger$ were used, and the significance was evaluated for $N_{\mathrm{eff}}=3$ independent spectra, the value estimated from the persistence of the resonance configuration between realizations. The measured spectra are assigned to class A: for $N_{\mathrm{eff}}=3$ the goodness-of-fit test rejects class AI$^\dagger$ but not class A, and the log-likelihood ratio places them in the far tail of class AI$^\dagger$, $P_{\mathrm{AI}^\dagger}=0.0019(4)$. Numerical spectra of the same graph, which belong to class A by construction, are assigned to class A for $N_{\mathrm{eff}}=2$, $3$, and $5$ and are never assigned to class AI$^\dagger$. Class A also reproduces the measured real-part gap ratio: both values, $0.562$ and
$0.556$, lie between the GUE ($0.5996$) and GOE ($0.5307$) values, closer to the latter. Resonances separated by their imaginary parts can have nearly equal real parts, which decorrelates the real parts as the non-Hermiticity grows~\cite{Fyodorov1998,Poli2012}. The resonance widths cannot decide the class: the mean width of the complete numerical spectra follows the Moldauer--Simonius relation, but their lead widths fluctuate much less than random-matrix theory predicts at the measured coupling: the effective number of degrees of freedom, $\nu_{\mathrm{eff}}=5.0$, exceeds the class-A value at that coupling, $1.96$, and even the class-A upper bound for any coupling, $4$ ($p=0.03$ for three independent spectra). The measured lead widths deviate from the matched ensembles in the same way.

Our results show that, in open systems, real-axis statistics compared with those of closed systems can indicate a wrong symmetry class. Compared with reference ensembles of the effective Hamiltonian matched to the data, both the real-part gap ratio and the complex-plane observables favor class A, provided the observables are checked against uncorrelated resonances and the correlation between realizations is taken into account. This correlation, not the number of recorded spectra, sets the statistical resolution of the test: at the resolution of the few independent spectra that the realizations carry, the measured spectra are assigned to class A, whereas counting the realizations as independent would claim a resolution that the data do not have. Larger changes of the bond lengths would provide more independent spectra and a higher resolution, and the same graph without the circulator would test the converse case of class AI$^\dagger$. The narrow width distribution also calls for a theory of resonance widths that includes the bond lengths and the vertex scattering of the graph.

To our knowledge, this is the first test of the non-Hermitian symmetry class A against class AI$^\dagger$ from the local complex-plane correlations of measured scattering resonances. Earlier experiments compared resonance-width statistics with effective-Hamiltonian ensembles of an assumed class~\cite{Kuhl2008,Chen2021}, and complex spacing ratios have
been measured only for dissipative quantum maps reconstructed on a
superconducting processor~\cite{Wold2025}.

\begin{acknowledgments}
This research was funded partially by the National Science Centre, Poland, Grant No. 2024/53/B/ST2/00144.
\end{acknowledgments}

\section*{DATA AVAILABILITY}
The data are available upon reasonable request from the authors.

\appendix
 
\section{Persistence function and effective number of realizations}\label{app:neff}

\begin{figure*} 
	\rotatebox{0}{\includegraphics[width=0.9\textwidth,
		height=0.9\textheight, keepaspectratio]{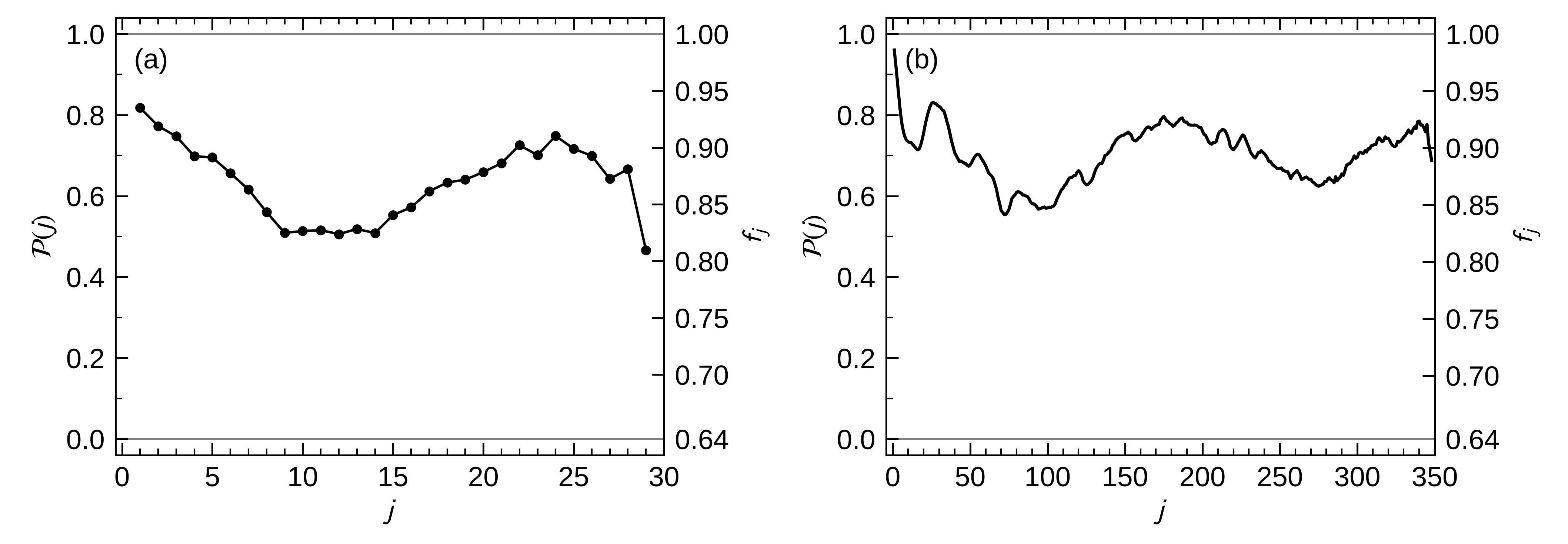}}
	\caption{Persistence function
		$\mathcal P(j)=(f_j-f_{\mathrm{rand}})/(1-f_{\mathrm{rand}})$ (left axes) of the measured (a), $N_{\mathrm r}=30$, and numerical (b), $N_{\mathrm r}=349$,
		sequences versus the separation $j$ between realizations; lines join the values at integer $j$. Right axes: $f_j$, the fraction of resonances that have a mutual nearest neighbor within $\Delta_{\mathrm W}/2$ in the realization $j$ steps away; $f_{\mathrm{rand}}=0.64$ ($0.643$ in (a), $0.644$ in (b)), its value for independent realizations of the reference ensembles, sits at $\mathcal P=0$. Horizontal lines: $\mathcal P=0$ ($f_j=f_{\mathrm{rand}}$), independent realizations, and $\mathcal P=1$ ($f_j=1$), every resonance matched. Over the second half of the separations, $j>N_{\mathrm r}/2$, the mean of $\mathcal P(j)$ is $\bar{\mathcal P}=0.65$ (a) and $0.71$ (b). At large $j$, where few of the $N_{\mathrm r}-j$ pairs of realizations contribute, $\mathcal P(j)$ fluctuates strongly; $\mathcal P(29)=0.47$ in (a) rests on a single pair.}
	\label{fig:persistence}
\end{figure*}

We estimate $\rho_j$ in Eq.~\eqref{eq:neff} from the persistence of the resonance positions between realizations. We quantify the correlation by the persistence function $\mathcal P(j)=(f_j-f_{\mathrm{rand}})/(1-f_{\mathrm{rand}})$, where $f_j$ is the fraction of resonances that have a mutual nearest neighbor
within $\Delta_{\mathrm W}/2$ in the realization $j$ steps away and $f_{\mathrm{rand}}=0.64$ is this fraction for independent realizations of the reference ensembles, so that $\mathcal P=0$ for independent and $\mathcal P=1$ for identical spectra. $\mathcal P(j)$ falls from $\mathcal P(1)=0.82$ (measured) and $0.96$ (numerical) but does not decay to zero: over the second half of the separations it fluctuates about $\bar{\mathcal{P}}=0.65$ and $0.71$ (Fig.~\ref{fig:persistence}). The bond-length changes accumulated over a whole sequence thus leave a fixed part of the resonance configuration common to all its realizations, and averaging over the
sequence does not remove the fluctuations of this common part. For such a plateau, Eq.~\eqref{eq:neff} gives an $N_{\mathrm{eff}}$ that approaches $1/\bar\rho$, with $\bar\rho$ the plateau value of $\rho_j$, and no longer grows with $N_{\mathrm r}$.

With negative values of $\mathcal P(j)$ set to zero, we consider two choices of $\rho_j$. All admitted observables and the unfolded spacings depend on at least three poles: the complex spacing ratio and $\langle\tilde r\rangle_{\mathrm{Re}}$ on a pole and its two nearest neighbors, and $d_n$ on a pole and its seven nearest neighbors, through $R_n^{(1)}$ and $R_n^{(7)}$, Eq.~\eqref{eq:knn}. If the poles persist independently, an observable of $n_{\mathrm p}\ge3$ poles stays fully correlated only while all $n_{\mathrm p}$ poles persist, which gives $\rho_j\approx\mathcal P(j)^{n_{\mathrm p}}\le\mathcal P(j)^3$, the three-pole model; poles that persist but move lower this value, and groups of poles
that persist in part raise it. A part of the configuration that persists collectively, as the plateau of $\mathcal P(j)$ suggests, raises $\rho_j$ toward $\mathcal P(j)$, the most conservative choice. With $\rho_j=\mathcal P(j)^3$, the $30$ measured realizations carry $N_{\mathrm{eff}}=3.32$ independent spectra and the $349$ numerical ones $2.79$; with $\rho_j=\mathcal P(j)$, $1.54$ and $1.43$. The principal tests use $N_{\mathrm{eff}}=3$. Because each Monte Carlo sample consists of whole realizations, $N_{\mathrm{eff}}$ must be an integer; $3$ is the integer nearest the three-pole estimates and lies above the conservative ones, so it is not a lower bound on the number of independent realizations. Table~\ref{tab:assign} gives the results down to $N_{\mathrm{eff}}=1$. The value $P_{\mathrm{AI}^\dagger}\approx0.02$ at the conservative estimate $N_{\mathrm{eff}}=1.54$, quoted in Secs.~\ref{subsubsec:res_neff} and \ref{subsubsec:res_assign}, is obtained by linear interpolation of $\ln P_{\mathrm{AI}^\dagger}$ between $N_{\mathrm{eff}}=1$ and $2$, over which $\ln P_{\mathrm{AI}^\dagger}$ is nearly linear in $N_{\mathrm{eff}}$.

\paragraph*{Samples of more realizations than the sequences carry.}
Table~\ref{tab:neff} extends Table~\ref{tab:assign} to $N_{\mathrm{eff}}=5$, $10$, and $15$. The measured spectra remain assigned to class A at $N_{\mathrm{eff}}=5$ and $10$, and the numerical ones at $N_{\mathrm{eff}}=5$. At larger $N_{\mathrm{eff}}$ the Mahalanobis test rejects class A, for the
numerical spectra from $N_{\mathrm{eff}}=10$ and for the measured ones at $N_{\mathrm{eff}}=15$, whereas the Kolmogorov--Smirnov and Cram\'er--von Mises statistics do not. This is expected for class-A spectra. If the data are the mean over $N_{\mathrm{ind}}$ independent realizations of class A, their deviation from the class mean has the covariance $\Sigma_1/N_{\mathrm{ind}}$,
with $\Sigma_1$ the class-A covariance for one realization, whereas the reference covariance for samples of $N_{\mathrm{eff}}$ realizations is $\Sigma_1/N_{\mathrm{eff}}$. For Gaussian observables,
$D^2_{\mathrm A}=(N_{\mathrm{eff}}/N_{\mathrm{ind}})\,\chi^2_5$, with $\chi^2_5$ a single draw of a $\chi^2$ variable with five degrees of freedom. The values at $N_{\mathrm{eff}}=3$, $D^2_{\mathrm A}=3.95$ (measured) and
$6.58$ (numerical), give $N_{\mathrm{ind}}\approx5N_{\mathrm{eff}}/D^2_{\mathrm A}=3.8$ and $2.3$, in line with the persistence estimates; the estimate is coarse, since the central $90\%$ of $\chi^2_5$ spans $0.23$ to $2.2$ times its mean. With the Holm-adjusted level $0.05/3$, the test rejects class A once $D^2_{\mathrm A}$ exceeds $13.8$, that is, from $N_{\mathrm{eff}}\approx10.5$ (measured) and $6.3$ (numerical) on, as observed. The rejection at large
$N_{\mathrm{eff}}$ is thus the expected consequence of overstating the number of independent spectra and does not indicate a departure from class A; deviations below this resolution, such as the nonuniversal effects known in graphs with few bonds~\cite{Dietz2017}, are neither established nor excluded.

The dependence of the log-likelihood ratio on $N_{\mathrm{eff}}$ follows from its construction. Let $z_\ell=\Phi^{-1}(P_{\mathrm A})$, with $\Phi$ the standard normal distribution function, be the position of $\ell_{\mathrm{obs}}$ in its class-A distribution in units of its standard deviation. For a fixed data vector the reference covariances shrink as $1/N_{\mathrm{eff}}$, so that $z_\ell$ grows asymptotically as $\sqrt{N_{\mathrm{eff}}}$: $z_\ell/\sqrt{N_{\mathrm{eff}}}$ lies between $-0.42$ and $-0.53$ for the numerical spectra ($N_{\mathrm{eff}}=2$ to $15$) and between $-0.03$ and $+0.02$ for the measured ones ($N_{\mathrm{eff}}=3$ to $15$). At smaller $N_{\mathrm{eff}}$ it is larger, $-0.29$ for the numerical spectra ($N_{\mathrm{eff}}=1$) and $+0.18$ and $+0.08$ for the measured ones ($N_{\mathrm{eff}}=1$ and $2$), because the class-A distribution of $\ell$ has a part that does not grow with $N_{\mathrm{eff}}$, set by the larger fluctuations of class AI$^\dagger$; it moves $\ell_{\mathrm{obs}}$ toward the center of the class-A distribution, not toward class AI$^\dagger$. For class-A spectra that carry $N_{\mathrm{ind}}$ independent realizations, $z_\ell/\sqrt{N_{\mathrm{eff}}}$ scatters with a standard deviation of about $N_{\mathrm{ind}}^{-1/2}$, $0.55$ to $0.84$ for the persistence estimates; both values lie within one standard deviation. The fall of $P_{\mathrm A}$ of the numerical spectra to $0.054$ at $N_{\mathrm{eff}}=10$ and $0.021$ at $15$ results from overstating $N_{\mathrm{eff}}$, and the rejection of class A for
the measured spectra at $N_{\mathrm{eff}}=15$ comes from deviations that do not move $\ell_{\mathrm{obs}}$ toward class AI$^\dagger$.

\begin{table*}
	\caption{\label{tab:neff}Class assignment for samples of
		$N_{\mathrm{eff}}=5$, $10$, and $15$ realizations, more than the sequences
		carry; columns as in Table~\ref{tab:assign}. $0.0001$ is the smallest
		attainable $p$ value; ---: no class assigned, both classes rejected.}
	\small\setlength{\tabcolsep}{3pt}
	\begin{ruledtabular}
		\begin{tabular}{ccccccccccc}
			& \multicolumn{3}{c}{Class A} & \multicolumn{3}{c}{Class AI$^\dagger$}
			& \multicolumn{4}{c}{Log-likelihood ratio} \\
			\cline{2-4}\cline{5-7}\cline{8-11}
			$N_{\mathrm{eff}}$ & $p_{\mathrm{KS}}$ & $p_{\mathrm{CvM}}$ & $p_{D^2}$
			& $p_{\mathrm{KS}}$ & $p_{\mathrm{CvM}}$ & $p_{D^2}$
			& $\ell_{\mathrm{obs}}$ & $P_{\mathrm{AI}^\dagger}$ & $P_{\mathrm A}$ & Class \\
			\hline
			\multicolumn{11}{l}{Measured spectra}\\
			5  & 0.6936 & 0.4643 & 0.2704 & 0.0114$^*$ & 0.0004$^*$ & 0.0026$^*$ & $+6.52$ & 0.0002(1) & 0.4973(50) & A \\
			10 & 0.2057 & 0.1278 & 0.0274 & 0.0001$^*$ & 0.0001$^*$ & 0.0001$^*$ & $+12.50$ & 0.0001 & 0.4600(50) & A \\
			15 & 0.0551 & 0.0361 & 0.0026$^*$ & 0.0001$^*$ & 0.0001$^*$ & 0.0001$^*$ & $+19.15$ & 0.0001 & 0.4655(50) & --- \\
			\hline
			\multicolumn{11}{l}{Numerical spectra}\\
			5  & 0.9976 & 0.9503 & 0.0613 & 0.2592 & 0.0109$^*$ & 0.0067$^*$ & $+3.25$ & 0.0020(4) & 0.1412(35) & A \\
			10 & 0.9171 & 0.6916 & 0.0016$^*$ & 0.0228$^*$ & 0.0001$^*$ & 0.0001$^*$ & $+5.93$ & 0.0001 & 0.0535(23) & --- \\
			15 & 0.7311 & 0.4551 & 0.0001$^*$ & 0.0018$^*$ & 0.0001$^*$ & 0.0001$^*$ & $+8.41$ & 0.0001 & 0.0209(14) & --- \\
		\end{tabular}
	\end{ruledtabular}
\end{table*}

\section{Resonance widths}\label{app:widths}

Of the width observables, only $\xi$ enters the class comparison
(Sec.~\ref{subsubsec:res_assign}); the others test the width model of the reference ensembles and the completeness of the spectra.

\paragraph*{Width observables.} Besides $\xi$, we compare (i) $\mathcal K$ of the complete numerical spectra with Eq.~\eqref{eq:kappa_budget}; (ii) $\mathcal K$, $c_v$, and the skewness $\gamma^s=\langle w^3\rangle$ of the widths standardized within each realization, $w=(\gamma-\langle\gamma\rangle^{(m)})/\sigma_\gamma^{(m)}$, which does not depend on a common width or on the width scale, with samples of $N_{\mathrm{eff}}$ realizations of the matched ensembles, the pair $(\mathcal K,c_v)$ jointly through the Mahalanobis test of Sec.~\ref{subsec:matched}; and (iii) $T_c(g)$ with the measured $T_c=1-|\langle S_{cc}\rangle|^2$, with $\langle S_{cc}\rangle$ averaged over frequency and realizations, in units of the combined standard deviation of $T_c$ and of $T_c(g)$, the latter from the scatter of $\xi$ between samples.

\paragraph*{Mean width.} The mean width carries no information on the class. The two leads, coaxial cables that each carry a single propagating mode, provide $M=2$ open channels with $T_c=0.854$, and
Eq.~\eqref{eq:kappa_budget} predicts $\mathcal K=\mathcal K_{\mathrm{leads}}+\bar{\mathcal K}_{\mathrm{abs}} =0.612+0.190=0.802$, with $\mathcal K_{\mathrm{leads}}=-(2\pi)^{-1}\sum_c\ln(1-T_c)$, for the complete spectrum of either class~\cite{FyodorovSavin2026, FyodorovSommers1997}, with $\bar{\mathcal K}_{\mathrm{abs}}$ the band average of $\mathcal K_{\mathrm{abs}}(\nu)$. For an idealized graph, whose vertex scattering and attenuation do not depend on frequency, the
relation is exact for any bond lengths. In the present graph the scattering of the circulator and the attenuation $\alpha_0k^{1/2}$ depend on frequency; the attenuation changes by $0.3\%$ per mean spacing and by $28\%$ across the band. Assuming that these quantities vary slowly on the scale of the mean spacing, we apply the relation to the local mean width, with the local $T_c$ and $\mathcal K_{\mathrm{abs}}(\nu)$; its band average is the
prediction above. The complete numerical spectra obey it: they hold $69$ resonances per realization, against $69.5$ from the Weyl law, and their summed width exceeds the prediction by $0.3\%$, or $0.002\Delta_{\mathrm W}$ per resonance; their $\mathcal K=0.810$ lies $1\%$ above $0.802$ because they hold $69$ instead of $69.5$ resonances, whereas $\mathcal K$ of one random-matrix spectrum of $69$ resonances scatters by $0.05$. Hence $\mathcal K$, set by $T_c$ and $\alpha_0$, cannot discriminate between the classes, and the numerical spectra are complete.

\paragraph*{Moldauer--Simonius relation for a graph.} Without absorption, the resonances are the zeros $\kappa_n$ of $Z(k)=\det[I-S_BD(k)]$, the left-hand side of Eq.~\eqref{eq:secular}, where $S_B$ is the $2B\times2B$ bond scattering matrix and
$D(k)=\mathrm{diag}(e^{ikL^{\mathrm{opt}}_b})$, with $b$ running over the $2B$ directed bonds and $\sum_bL^{\mathrm{opt}}_b=2L^{\mathrm{opt}}$. $Z$ is a finite sum of exponentials $a_je^{i\lambda_jk}$ with $0=\lambda_0<\dots<\lambda_J= 2L^{\mathrm{opt}}$, $a_0=1$, and coefficient of the largest exponent $a_J=\det(-S_B)=\det S_B$ ($2B$ even); it is an almost-periodic function~\cite{BarraGaspard2001,DaviesPushnitski2011}. With $k=k'+ik''$, Jessen's
theorem~\cite{Jessen1933} relates the density of its zeros with
$k''_1<k''<k''_2$ to the change of the slope of
$\Psi(k'')=\lim_{k_{\max}\to\infty}k_{\max}^{-1}\int_0^{k_{\max}}\ln|Z(k'+ik'')|\,dk'$ between $k''_1$ and $k''_2$. Since $\Psi\to\ln|a_0|$ for $k''\to+\infty$ and $\Psi\to\ln|a_J|+2L^{\mathrm{opt}}|k''|$ for $k''\to-\infty$, the zeros have the mean density $L^{\mathrm{opt}}/\pi$ and the mean imaginary part
$\ln|a_J/a_0|/(2L^{\mathrm{opt}})=\ln|\det S_B|/(2L^{\mathrm{opt}})$, independently of the bond lengths, provided $\det S_B\neq0$. Each of the $M=2$ leads carries a single mode and is attached to its own vertex. For a vertex $V$ without a lead, the vertex scattering matrix $S^{(V)}$ is unitary; for a vertex with a lead, the unitarity of its full scattering matrix, whose diagonal blocks are the lead reflection amplitude $r_c$ and the internal block $S^{(V)}$, makes all singular values
of $S^{(V)}$ equal to $1$ except one, $|r_c|$, so that $|\det S^{(V)}|=|r_c|$ and $|\det S_B|=\prod_V|\det S^{(V)}|=\prod_c|r_c|$. The average of $S$ over $k$ equals its value for $k''\to+\infty$, where only direct reflection at the lead vertices survives, so that $\langle S\rangle$ is diagonal, $\langle S_{cc}\rangle=r_c$, and $|r_c|^2=1-T_c$. With the mean spacing $\pi/L^{\mathrm{opt}}$ and $\Gamma_n=-2\,\mathrm{Im}\,\kappa_n$ in wavenumber units, this gives $\mathcal K=\mathcal K_{\mathrm{leads}}$, Eq.~\eqref{eq:kappa_budget} with $\mathcal K_{\mathrm{abs}}=0$. An attenuation $\alpha$ per unit optical length, uniform on the bonds and independent of $k$, replaces $D(k)$ by $D(k+i\alpha)$ and $Z(k)$ by $Z(k+i\alpha)$: every zero is shifted by exactly $-i\alpha$,
which adds $\mathcal K_{\mathrm{abs}}$. For $\alpha=\alpha_0k^{1/2}$, and for vertex scattering that depends on frequency, as that of the physical circulator, the determinant is no longer almost periodic and the theorem does not apply directly; each zero
is then shifted by $-i\alpha(k_n)$ to first order in $\alpha$, so that the absorption enters the local relation through
$\mathcal K_{\mathrm{abs}}(\nu)$. The zeros of $Z$ do not lie in the upper half-plane, because $S_B$ is subunitary and $|e^{ikL^{\mathrm{opt}}_b}|<1$ for $k''>0$.

\paragraph*{Deficits of the reference ensembles.} At the matched $\xi$, the mean width of the reference ensembles falls short of that of the graph by $0.10\Delta_{\mathrm W}$ (A) and $0.21\Delta_{\mathrm W}$ (AI$^\dagger$), and the bivariate test of $(\mathcal K,c_v)$ gives $p\le10^{-4}$, the smallest attainable value, for both classes and both sets of spectra at $N_{\mathrm{eff}}=3$ (Table~\ref{tab:widths}). Because $c_v\approx\xi/\mathcal K$ at matched $\xi$, this test is not independent of the mean-width deficit: both measure the relative dispersion of the widths. The width model of the reference ensembles thus fails for the numerical spectra, whose time-reversal invariance is broken by construction, as for the measured ones. For the complete spectrum, the mean width is fixed by the leads and the absorption, Eq.~\eqref{eq:kappa_budget}, whatever the width distribution, so that at matched $\xi$ a smaller mean width means a larger relative dispersion; the shape beyond the second moment is tested by the standardized skewness, which depends on neither the mean nor the scale of the widths and also departs from both classes (Table~\ref{tab:widths}). The random-matrix ensembles have stronger width fluctuations than the graph, so that matching $\xi$ lowers their coupling, to $T_c(g)=0.83$ (A) and $0.77$ (AI$^\dagger$), for which Eq.~\eqref{eq:kappa_budget} gives $\mathcal K=0.76$ and $0.66$ for the complete ensembles. The removal of the broadest $6\%$ of the resonances then lowers their mean width by $15\%$ and $19\%$, but that of the numerical
spectra by only $8.1\%$, less than even that of the $\chi^2$ distribution with $\beta M=4$, $10\%$ ($15\%$ for $\beta M=2$).
	\begin{table*}
	\caption{\label{tab:widths}Width observables of the measured and numerical spectra and of the reference ensembles A and AI$^\dagger$ matched to them in $\xi$. $\mathcal K$, $\xi$: Eq.~\eqref{eq:kappa_xi}; $c_v$: coefficient of variation of the pooled widths; $\gamma^s$: skewness of the widths standardized within each realization; for the ensembles, means over all samples, except $c_v$, a ratio of moments pooled within a sample, which depends on the sample size and is given for samples of three realizations ($N_{\mathrm{eff}}=3$), from which $z$ is computed. $T_c$: measured ($\pm0.020$), model parameter (numerical spectra), or $T_c(g)$ at the matched coupling (ensembles). $z$: deviation from the ensemble in units of its standard deviation for samples of three realizations ($N_{\mathrm{eff}}=3$); $p$: Monte Carlo $p$ value of the bivariate test of $(\mathcal K,c_v)$ for $N_{\mathrm{eff}}=3$; $0.0001$ is the smallest attainable value, reached when no sample deviates as much as the data.}
	\small\setlength{\tabcolsep}{3pt}
	\begin{ruledtabular}
		\begin{tabular}{lccccccccc}
			& $\mathcal K$ & $c_v$ & $\xi$ &  $\gamma^s$ & $T_c$
			& $z_{\mathcal K}$ & $z_{c_v}$ &  $z_{\gamma^s}$& $p$ \\
			\hline
			Measured             & 0.7472 & 0.4408 & 0.3277 & 0.346 & 0.854\phantom{0} &\ldots  & \ldots  & \ldots  & \ldots \\
			\quad A              & 0.6479 & 0.5100 & 0.3284 & 0.936 & 0.8341 & $+4.04$ & $-2.20$ & $-3.52$ & 0.0001\\
			\quad AI$^\dagger$   & 0.5326 & 0.6202 & 0.3274 & 1.192 & 0.7717 & $+8.45$ & $-4.36$ & $-4.56$ & 0.0001 \\
			\hline
			Numerical            & 0.7441 & 0.4329 & 0.3236 & 0.375 & 0.8537 & \ldots  & \ldots  & \ldots  & \ldots \\
			\quad A              & 0.6409 & 0.5050 & 0.3217 & 0.920 & 0.8288 & $+4.20$ & $-2.33$ & $-3.28$ & 0.0001 \\
			\quad AI$^\dagger$   & 0.5302 & 0.6174 & 0.3246 & 1.188 & 0.7689 & $+8.43$ & $-4.50$ & $-4.41$ & 0.0001 \\
		\end{tabular}
	\end{ruledtabular}
\end{table*}

\begin{figure*}[tb]
	\begin{center}
		\rotatebox{0}{\includegraphics[width=1\textwidth,
			height=0.5\textheight, keepaspectratio]{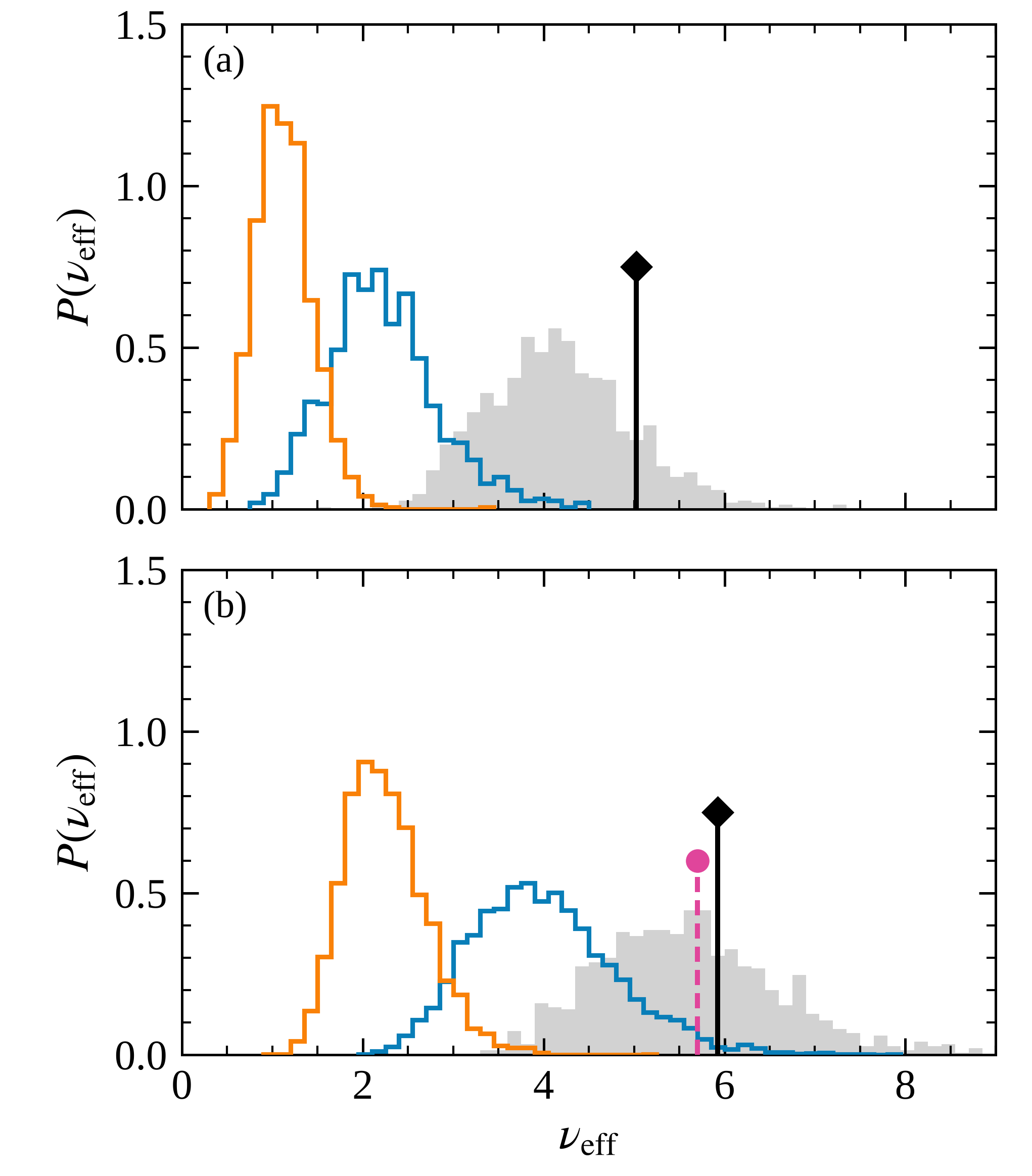}}
		\caption{Probability densities $P(\nu_{\mathrm{eff}})$ (bin width 0.15) of the effective number of degrees of freedom $\nu_{\mathrm{eff}}=2\langle x\rangle^2/\mathrm{var}(x)$ of the lead widths $x_n=\gamma_n/\Delta_{\mathrm W}-\mathcal K_{\mathrm{abs}}(\nu_n)$ over
			samples of one realization ($N_{\mathrm{eff}}=1$): class A (blue), class
			AI$^\dagger$ (orange), and the $T_c\to0$ limit of class A (gray, filled), in which the $x_n$ follow the $\chi^2$ distribution with $\beta M=4$ degrees of freedom and the same mean. Vertical lines: values of the data, which pool all realizations of a sequence, equivalent to $1.4$ to $3.3$ independent spectra (Sec.~\ref{subsubsec:res_neff}), so that the references for one realization give
			conservative $p$ values; the fraction of a
			distribution to the right of a line is the Monte Carlo $p$ value. (a) Complete
			spectra: $\hat H_{\mathrm{eff}}$ at $T_c=0.854$ with $M=2$ equivalent channels, $N=400$, and the $69$ eigenvalues nearest the band center, $1000$ samples per reference; black diamond on a solid line: complete numerical spectra, $\nu_{\mathrm{eff}}=5.0$. (b) After the removal of the broadest resonances, $4$ of $69$ per realization: ensembles matched to the measured spectra, $T_c(g)=0.83$ (A) and $0.77$ (AI$^\dagger$), $4000$ samples each, and the $\chi^2$ limit after the same removal; black diamond on a solid line and pink circle on a dashed line: numerical ($\nu_{\mathrm{eff}}=5.9$) and measured ($5.7$) spectra.}
		\label{fig:nu_eff}
	\end{center}
\end{figure*}

\paragraph*{Shape of the lead-width distribution.} Let
$x_n=\gamma_n/\Delta_{\mathrm W}-\mathcal K_{\mathrm{abs}}(\nu_n)$ be the lead width of resonance $n$, its width for escape through the leads. For $T_c\to0$ the lead width is a sum of $\beta M$ squared Gaussian coupling amplitudes and follows the Porter--Thomas, or $\chi^2$, distribution with $\beta M$ degrees of freedom~\cite{PorterThomas1956,FyodorovSommers1997}, for which
$\mathrm{var}(x)/\langle x\rangle^2=2/(\beta M)$. We therefore characterize the fluctuations of the lead widths at any coupling by the effective number of degrees of freedom $\nu_{\mathrm{eff}}=2\langle x\rangle^2/\mathrm{var}(x)$;
the smaller $\nu_{\mathrm{eff}}$, the stronger the fluctuations. The nearly common absorption width drops out of $\xi$, so that
$\mathcal K-\bar{\mathcal K}_{\mathrm{abs}}\approx\xi(\nu_{\mathrm{eff}}/2)^{1/2}$:
at matched $\xi$, a smaller $\nu_{\mathrm{eff}}$ means a smaller mean width. For class A and $M=2$, the distribution of $y=\pi x$, Eq.~(45) of Ref.~\cite{FyodorovSavin2026},
$P(y)=y\,d^2/dy^2[e^{-\bar g y}\sinh(y)/y]$ with $\bar g=2/T_c-1$, gives by integration by parts $\langle y\rangle=-\ln(1-T_c)$ and
$\langle y^2\rangle=3T_c^2/[2(1-T_c)]$, so that
$2/\nu_{\mathrm{eff}}=3T_c^2/[2(1-T_c)\ln^2(1-T_c)]-1$: $\nu_{\mathrm{eff}}$ decreases monotonically from $\beta M=4$ at $T_c\to0$ to $1.96$ at $T_c=0.854$, as the tail of large widths approaches the algebraic form $\propto y^{-2}$ reached for $T_c\to1$~\cite{FyodorovSavin2026}. One spectrum of $69$ resonances gives $\nu_{\mathrm{eff}}=2.2$ in class A, $1.1$ in class AI$^\dagger$, and $4.1$ in the $T_c\to0$ limit of class A (medians;
central $90\%$ ranges $1.3$--$3.3$, $0.6$--$1.7$, and $3.0$--$5.6$); the smaller $\nu_{\mathrm{eff}}$ of class AI$^\dagger$ explains its larger deficit. The complete numerical spectra give $\nu_{\mathrm{eff}}=5.0$, higher than in all $1000$ spectra of either class (Fig.~\ref{fig:nu_eff}(a)) and in the upper tail of the $T_c\to0$ limit, exceeded by $14.6\%$ of single spectra in that limit. Although $T_c=0.854$, the lead widths of the graph thus fluctuate no more than class A allows at any coupling.

\begin{figure*}
	 \includegraphics[width=0.9\textwidth,
	 height=0.5\textheight, keepaspectratio]{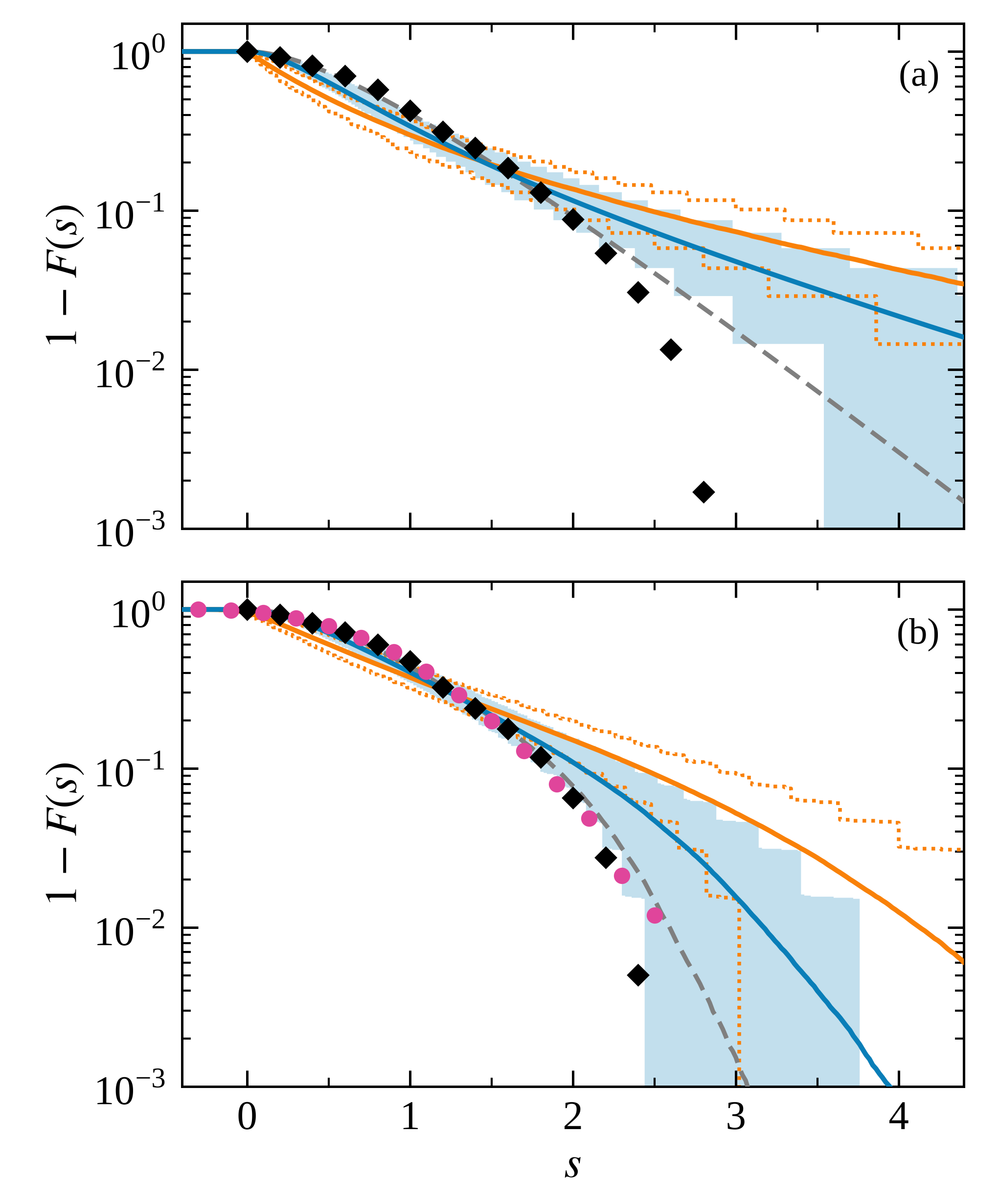}
	\caption{Survival function $1-F(s)$, the fraction of the normalized lead
			widths $x_n/\langle x\rangle$ that exceed $s$, with $\langle x\rangle$ the mean over all widths of a
			data set or pooled ensemble and over each sample for the bands. (a) Complete numerical spectra
			(black diamonds, $349\times69$ widths); lines: class-A width law at $T_c=0.854$ (blue), class AI$^\dagger$
			at $T_c=0.854$ from all $1000$ samples of $\hat H_{\mathrm{eff}}$ pooled
			(orange), and the $T_c\to0$ limit of class A (gray dashed). (b) Numerical spectra
			after the removal of the $6\%$ broadest resonances (black diamonds) and measured spectra (pink circles); lines: ensembles of classes A (blue) and AI$^\dagger$ (orange)
			matched to the measured spectra, all $4000$ samples pooled, and the $T_c\to0$ limit after the same removal (gray dashed). In both panels, shaded (light blue): pointwise central $90\%$ of samples of one realization of class A; dotted (orange): the same for class AI$^\dagger$. Symbols are shown every $\Delta s=0.2$, those of the measured spectra shifted by $0.1$. Measured poles below the absorption bound have $s<0$ ($3\%$ of the measured widths, down to $s\approx-0.25$). Below $1-F\approx1/69$ (a) and $1/65$ (b), less than one resonance per realization contributes.}
			\label{fig:widths_survival}
\end{figure*}

\paragraph*{Survival function of the lead widths.} Figure~\ref{fig:widths_survival}
compares the normalized lead widths $s=x/\langle x\rangle$ with the references of Fig.~\ref{fig:nu_eff}. The complete numerical spectra have $24\%$ of their lead widths below half the mean and $2.1\%$ above $2.5$ times the mean, against $36\%$ and $7.3\%$ for the class-A law at $T_c=0.854$ and $26\%$ and $4.0\%$ for its $T_c\to0$ limit; they lie above the $90\%$ band of class A for $0.4\lesssim s\lesssim1$ and below it for $s\gtrsim2.1$. After the removal, the measured and numerical curves are close up to $s_{\mathrm w}\approx2.2$. They lie above the matched class-A one-realization band for $0.5\lesssim s_{\mathrm w}\lesssim1.0$ and at or below its lower edge for $1.8\lesssim s_{\mathrm w}\lesssim2.4$. For $0.1\lesssim s_{\mathrm w}\lesssim3$ they lie outside the matched class-AI$^\dagger$ band, except for $1.1\lesssim s_{\mathrm w}\lesssim1.5$, where both data curves lie within both bands; there the pooled class-A and class-AI$^\dagger$ survival curves cross ($s_{\mathrm w}\approx1.25$), so that this range does not distinguish the classes.

\paragraph*{After the removal of the broadest resonances.} The measured and numerical spectra give $\nu_{\mathrm{eff}}=5.7$ and $5.9$ (Fig.~\ref{fig:nu_eff}(b)). Both lie in the upper tail of the matched class-A ensembles, $\nu_{\mathrm{eff}}=3.9$ ($2.8$--$5.5$; exceeded by $3\%$ and $2\%$ of single spectra), far above the matched class-AI$^\dagger$ ensembles, $2.2$ ($1.6$--$3.1$; none of $4000$ samples), and at the center of the $T_c\to0$
limit after the same removal, $5.8$ ($4.3$--$7.7$). The measured lead widths thus have the shape of the numerical ones, and both depart from the matched class-A ensembles by the same amount; the agreement with the $T_c\to0$ limit, which does not apply at $T_c=0.854$, is no evidence on the symmetry class.

\bibliography{references}

@article{Wigner1955,
  author       = {E. P. Wigner},
  title        = {Characteristic vectors of bordered matrices with infinite dimensions},
  journal      = {Ann. Math.},
  volume       = {62},
  pages        = {548--564},
  year         = {1955},
  doi          = {10.2307/1970079}
}

@article{Gnutzmann2004,
  author       = {S. Gnutzmann and A. Altland},
  title        = {Universal spectral statistics in quantum graphs},
  journal      = {Phys. Rev. Lett.},
  volume       = {93},
  pages        = {194101},
  year         = {2004},
  doi          = {10.1103/PhysRevLett.93.194101}
}

@article{Lawniczak2023,
  author       = {M. {\L}awniczak and A. Akhshani and O. Farooq and M. Bia{\l}ous and S. Bauch and B. Dietz and L. Sirko},
  title        = {Distributions of the {W}igner reaction matrix for microwave networks with symplectic symmetry in the presence of absorption},
  journal      = {Phys. Rev. E},
  volume       = {107},
  pages        = {024203},
  year         = {2023},
  doi          = {10.1103/PhysRevE.107.024203}
}

@article{Kuhl2008,
  author  = {U. Kuhl and R. H\"ohmann and J. Main and H.-J. St\"ockmann},
  title   = {Resonance widths in open microwave cavities studied by harmonic inversion},
  journal = {Phys. Rev. Lett.},
  volume  = {100},
  pages   = {254101},
  year    = {2008},
  doi     = {10.1103/PhysRevLett.100.254101}
}

@misc{Signor2025,
  author  = {E. M. Signor and M. A. {Prado Reynoso} and B. Vijaywargia and S. D. Prado and L. F. Santos},
  title   = {Universal spectral correlations in open {F}loquet systems with localized leaks},
  journal = {Phys. Rev. E},
  volume  = {114},
  pages   = {054128},
  year    = {2026},
  doi     = {10.1103/ptz2-4xtx}
}

@misc{Ermann2026,
  author  = {L. Ermann and P. Sesin and A. M. F. Rivas and P. D. Bergamasco and G. G. Carlo},
  title   = {Complex spacing ratio statistics in the partially open asymmetric quantum baker map},
  journal = {Phys. Rev. E},
  volume  = {114},
  pages   = {054203},
  year    = {2026},
  doi     = {10.1103/q5fx-y7zr},
}

@article{Poli2012,
  author  = {C. Poli and G. A. Luna-Acosta and H.-J. St\"ockmann},
  title   = {Nearest level spacing statistics in open chaotic systems: Generalization of the {W}igner surmise},
  journal = {Phys. Rev. Lett.},
  volume  = {108},
  pages   = {174101},
  year    = {2012},
  doi     = {10.1103/PhysRevLett.108.174101}
}

@article{Dietz2019a,
  author       = {B. Dietz and T. Klaus and M. Miski-Oglu and A. Richter and M. Wunderle},
  title        = {Partial time-reversal invariance violation in a flat, superconducting microwave cavity with the shape of a chaotic {A}frica billiard},
  journal      = {Phys. Rev. Lett.},
  volume       = {123},
  pages        = {174101},
  year         = {2019},
  doi          = {10.1103/PhysRevLett.123.174101}
}

@article{Bohigas1984,
  author       = {O. Bohigas and M. J. Giannoni and C. Schmit},
  title        = {Characterization of chaotic quantum spectra and universality of level fluctuation laws},
  journal      = {Phys. Rev. Lett.},
  volume       = {52},
  pages        = {1--4},
  year         = {1984},
  doi          = {10.1103/PhysRevLett.52.1}
}

@book{Haake2010,
  author       = {F. Haake},
  title        = {Quantum Signatures of Chaos},
  edition      = {3rd},
  series       = {Springer Series in Synergetics},
  volume       = {54},
  year         = {2010},
  publisher    = {Springer},
  address      = {Berlin, Heidelberg},
  doi          = {10.1007/978-3-642-05428-0}
}

@article{Ginibre1965,
  author       = {J. Ginibre},
  title        = {Statistical ensembles of complex, quaternion, and real matrices},
  journal      = {J. Math. Phys.},
  volume       = {6},
  pages        = {440--449},
  year         = {1965},
  doi          = {10.1063/1.1704292}
}

@article{Kawabata2019,
  author       = {K. Kawabata and K. Shiozaki and M. Ueda and M. Sato},
  title        = {Symmetry and topology in non-{H}ermitian physics},
  journal      = {Phys. Rev. X},
  volume       = {9},
  pages        = {041015},
  year         = {2019},
  doi          = {10.1103/PhysRevX.9.041015}
}

@article{Grobe1988,
  author       = {R. Grobe and F. Haake and H.-J. Sommers},
  title        = {Quantum distinction of regular and chaotic dissipative motion},
  journal      = {Phys. Rev. Lett.},
  volume       = {61},
  pages        = {1899--1902},
  year         = {1988},
  doi          = {10.1103/PhysRevLett.61.1899}
}

@article{Akemann2019,
  author       = {G. Akemann and M. Kieburg and A. Mielke and T. Prosen},
  title        = {Universal signature from integrability to chaos in dissipative open quantum systems},
  journal      = {Phys. Rev. Lett.},
  volume       = {123},
  pages        = {254101},
  year         = {2019},
  doi          = {10.1103/PhysRevLett.123.254101}
}

@article{Grobe1989,
  author       = {R. Grobe and F. Haake},
  title        = {Universality of cubic-level repulsion for dissipative quantum chaos},
  journal      = {Phys. Rev. Lett.},
  volume       = {62},
  pages        = {2893--2896},
  year         = {1989},
  doi          = {10.1103/PhysRevLett.62.2893}
}

@article{Hamazaki2020,
  author       = {R. Hamazaki and K. Kawabata and N. Kura and M. Ueda},
  title        = {Universality classes of non-{H}ermitian random matrices},
  journal      = {Phys. Rev. Res.},
  volume       = {2},
  pages        = {023286},
  year         = {2020},
  doi          = {10.1103/PhysRevResearch.2.023286}
}

@article{Pauling1936,
  author       = {L. Pauling},
  title        = {The diamagnetic anisotropy of aromatic molecules},
  journal      = {J. Chem. Phys.},
  volume       = {4},
  pages        = {673--677},
  year         = {1936},
  doi          = {10.1063/1.1749766}
}

@article{Kottos1997,
  author       = {T. Kottos and U. Smilansky},
  title        = {Quantum chaos on graphs},
  journal      = {Phys. Rev. Lett.},
  volume       = {79},
  pages        = {4794--4797},
  year         = {1997},
  doi          = {10.1103/PhysRevLett.79.4794}
}

@article{Kottos2003,
  author       = {T. Kottos and U. Smilansky},
  title        = {Quantum graphs: A simple model for chaotic scattering},
  journal      = {J. Phys. A},
  volume       = {36},
  pages        = {3501--3524},
  year         = {2003},
  doi          = {10.1088/0305-4470/36/12/337}
}

@article{Gnutzmann2006,
  author       = {S. Gnutzmann and U. Smilansky},
  title        = {Quantum graphs: Applications to quantum chaos and universal spectral statistics},
  journal      = {Adv. Phys.},
  volume       = {55},
  pages        = {527--625},
  year         = {2006},
  doi          = {10.1080/00018730600908042}
}

@article{Hul2004,
  author       = {O. Hul and S. Bauch and P. Pako{\'n}ski and N. Savytskyy and K. {\. Z}yczkowski and L. Sirko},
  title        = {Experimental simulation of quantum graphs by microwave networks},
  journal      = {Phys. Rev. E},
  volume       = {69},
  pages        = {056205},
  year         = {2004},
  doi          = {10.1103/PhysRevE.69.056205}
}

@article{Dietz2017,
  author       = {B. Dietz and V. Yunko and M. Bia{\l}ous and S. Bauch and M. {\L}awniczak and L. Sirko},
  title        = {Nonuniversality in the spectral properties of time-reversal-invariant microwave networks and quantum graphs},
  journal      = {Phys. Rev. E},
  volume       = {95},
  pages        = {052202},
  year         = {2017},
  doi          = {10.1103/PhysRevE.95.052202}
}

@article{DaviesPushnitski2011,
  author  = {Davies, E. B. and Pushnitski, A.},
  title   = {Non-{W}eyl resonance asymptotics for quantum graphs},
  journal = {Anal. PDE},
  volume  = {4},
  pages   = {729--756},
  year    = {2011},
  doi     = {10.2140/apde.2011.4.729}
}

@article{BarraGaspard2001,
  author  = {Barra, F. and Gaspard, P.},
  title   = {Transport and dynamics on open quantum graphs},
  journal = {Phys. Rev. E},
  volume  = {65},
  pages   = {016205},
  year    = {2001},
  doi     = {10.1103/PhysRevE.65.016205}
}

@article{Jessen1933,
  author  = {Jessen, B.},
  title   = {{{\"U}ber die Nullstellen einer analytischen fastperiodischen Funktion. Eine Verallgemeinerung der Jensenschen Formel}},
  journal = {Math. Ann.},
  volume  = {108},
  pages   = {485--516},
  year    = {1933},
  doi     = {10.1007/BF01452849}
}

@article{Hul2012,
  author       = {O. Hul and M. {\L}awniczak and S. Bauch and A. Sawicki and M. Ku{\'s} and L. Sirko},
  title        = {Are scattering properties of graphs uniquely connected to their shapes?},
  journal      = {Phys. Rev. Lett.},
  volume       = {109},
  pages        = {040402},
  year         = {2012},
  doi          = {10.1103/PhysRevLett.109.040402}
}

@article{Mitchell2010,
  author       = {G. E. Mitchell and A. Richter and H. A. Weidenm{\"u}ller},
  title        = {Random matrices and chaos in nuclear physics: Nuclear reactions},
  journal      = {Rev. Mod. Phys.},
  volume       = {82},
  pages        = {2845--2901},
  year         = {2010},
  doi          = {10.1103/RevModPhys.82.2845}
}

@article{Bialous2016,
  author       = {M. Bia{\l}ous and V. Yunko and S. Bauch and M. {\L}awniczak and B. Dietz and L. Sirko},
  title        = {Power spectrum analysis and missing level statistics of microwave graphs with violated time reversal invariance},
  journal      = {Phys. Rev. Lett.},
  volume       = {117},
  pages        = {144101},
  year         = {2016},
  doi          = {10.1103/PhysRevLett.117.144101}
}

@article{Kottos1999,
  author       = {T. Kottos and U. Smilansky},
  title        = {Periodic orbit theory and spectral statistics for quantum graphs},
  journal      = {Ann. Phys. (N.Y.)},
  volume       = {274},
  pages        = {76--124},
  year         = {1999},
  doi          = {10.1006/aphy.1999.5904}
}

@book{Stockmann2006,
  author       = {H.-J. St{\"o}ckmann},
  title        = {Quantum Chaos: An Introduction},
  year         = {1999},
  publisher    = {Cambridge University Press},
  address      = {Cambridge},
  doi          = {10.1017/CBO9780511524622}
}

@article{Fyodorov2004,
  author       = {Y. V. Fyodorov and D. V. Savin},
  title        = {Statistics of impedance, local density of states, and reflection in quantum chaotic systems with absorption},
  journal      = {JETP Lett.},
  volume       = {80},
  pages        = {725--729},
  year         = {2004},
  doi          = {10.1134/1.1868794}
}

@article{Savin2005,
  author       = {D. V. Savin and H.-J. Sommers and Y. V. Fyodorov},
  title        = {Universal statistics of the local {G}reen's function in wave chaotic systems with absorption},
  journal      = {JETP Lett.},
  volume       = {82},
  pages        = {544--548},
  year         = {2005},
  doi          = {10.1134/1.2150877}
}

@article{Bohigas2004,
  author       = {O. Bohigas and M. P. Pato},
  title        = {Missing levels in correlated spectra},
  journal      = {Phys. Lett. B},
  volume       = {595},
  pages        = {171--176},
  year         = {2004},
  doi          = {10.1016/j.physletb.2004.05.065}
}

@article{Verbaarschot1986,
  author       = {J. J. M. Verbaarschot},
  title        = {Investigation of the formula for the average of two {S}-matrix elements in compound nucleus reactions},
  journal      = {Ann. Phys. (N.Y.)},
  volume       = {168},
  pages        = {368--386},
  year         = {1986},
  doi          = {10.1016/0003-4916(86)90036-9}
}

@article{Kharkov2013,
  author       = {Y. A. Kharkov and V. V. Sokolov},
  title        = {Elastic enhancement factor as a quantum chaos probe},
  journal      = {Phys. Lett. B},
  volume       = {718},
  pages        = {1562--1565},
  year         = {2013},
  doi          = {10.1016/j.physletb.2012.12.054}
}

@article{Bialous2020,
  author       = {M. Bia{\l}ous and B. Dietz and L. Sirko},
  title        = {How time-reversal-invariance violation leads to enhanced backscattering with increasing openness of a wave-chaotic system},
  journal      = {Phys. Rev. E},
  volume       = {102},
  pages        = {042206},
  year         = {2020},
  doi          = {10.1103/PhysRevE.102.042206}
}

@article{Bialous2022,
  author       = {M. Bia{\l}ous and L. Sirko},
  title        = {Enhancement factor in the regime of semi-{P}oisson statistics in a singular microwave cavity},
  journal      = {Phys. Rev. E},
  volume       = {106},
  pages        = {064208},
  year         = {2022},
  doi          = {10.1103/PhysRevE.106.064208}
}

@article{Bialous2019,
  author       = {M. Bia{\l}ous and B. Dietz and L. Sirko},
  title        = {Experimental investigation of the elastic enhancement factor in a microwave cavity emulating a chaotic scattering system with varying openness},
  journal      = {Phys. Rev. E},
  volume       = {100},
  pages        = {012210},
  year         = {2019},
  doi          = {10.1103/PhysRevE.100.012210}
}

@article{Sa2020,
  author       = {L. S{\'a} and P. Ribeiro and T. Prosen},
  title        = {Complex spacing ratios: A signature of dissipative quantum chaos},
  journal      = {Phys. Rev. X},
  volume       = {10},
  pages        = {021019},
  year         = {2020},
  doi          = {10.1103/PhysRevX.10.021019}
}

@misc{Wold2025,
  author       = {K. Wold and Z. Zhu and F. Jin and X. Zhu and Z. Bao and J. Zhong and F. Shen and P. Zhang and H. Li and Z. Wang and C. Song and Q. Guo and S. Denisov and L. S{\'a} and H. Wang and P. Ribeiro},
  title        = {Experimental detection of dissipative quantum chaos},
  eprint = {2506.04325},
  year = {2025},
  archivePrefix = {arXiv}
}

@article{Lawniczak2010,
  author       = {M. {\L}awniczak and S. Bauch and O. Hul and L. Sirko},
  title        = {Experimental investigation of the enhancement factor for microwave irregular networks with preserved and broken time reversal symmetry in the presence of absorption},
  journal      = {Phys. Rev. E},
  volume       = {81},
  pages        = {046204},
  year         = {2010},
  doi          = {10.1103/PhysRevE.81.046204}
}

@article{Rehemanjiang2016,
  author       = {A. Rehemanjiang and M. Allgaier and C. H. Joyner and S. M{\"u}ller and M. Sieber and U. Kuhl and H.-J. St{\"o}ckmann},
  title        = {Microwave realization of the {G}aussian symplectic ensemble},
  journal      = {Phys. Rev. Lett.},
  volume       = {117},
  pages        = {064101},
  year         = {2016},
  doi          = {10.1103/PhysRevLett.117.064101}
}

@article{Savin2006,
  author  = {D. V. Savin and Y. V. Fyodorov and H.-J. Sommers},
  title   = {Correlation functions of impedance and scattering matrix elements in chaotic absorbing cavities},
  journal = {Acta Phys. Pol. A},
  volume  = {109},
  pages   = {53--64},
  year    = {2006},
  doi     = {10.12693/APhysPolA.109.53}
}

@article{Gomez2002,
  author       = {J. M. G. G{\'{o}}mez and R. A. Molina and A. Rela{\~n}o and J. Retamosa},
  title        = {Misleading signatures of quantum chaos},
  journal      = {Phys. Rev. E},
  volume       = {66},
  pages        = {036209},
  year         = {2002},
  doi          = {10.1103/PhysRevE.66.036209}
}

@article{AbulMagd2014,
  author       = {A. A. Abul-Magd and A. Y. Abul-Magd},
  title        = {Unfolding of the spectrum for chaotic and mixed systems},
  journal      = {Physica A},
  volume       = {396},
  pages        = {185--194},
  year         = {2014},
  doi          = {10.1016/j.physa.2013.11.012}
}

@book{Mehta2004,
  author       = {M. L. Mehta},
  title        = {Random Matrices},
  edition      = {3rd},
  series       = {Pure and Applied Mathematics},
  volume       = {142},
  year         = {2004},
  publisher    = {Elsevier/Academic Press},
  address      = {Amsterdam}
}

@article{Berry1985,
  author       = {M. V. Berry},
  title        = {Semiclassical theory of spectral rigidity},
  journal      = {Proc. R. Soc. London, Ser. A},
  volume       = {400},
  pages        = {229--251},
  year         = {1985},
  doi          = {10.1098/rspa.1985.0078}
}

@article{Dietz2010,
  author       = {B. Dietz and T. Friedrich and H. L. Harney and M. Miski-Oglu and A. Richter and F. Sch{\"a}fer and H. A. Weidenm{\"u}ller},
  title        = {Quantum chaotic scattering in microwave resonators},
  journal      = {Phys. Rev. E},
  volume       = {81},
  pages        = {036205},
  year         = {2010},
  doi          = {10.1103/PhysRevE.81.036205}
}

@article{French1978,
  author       = {J. B. French and P. A. Mello and A. Pandey},
  title        = {Statistical properties of many-particle spectra. {II}. Two-point correlations and fluctuations},
  journal      = {Ann. Phys. (N.Y.)},
  volume       = {113},
  pages        = {277--293},
  year         = {1978},
  doi          = {10.1016/0003-4916(78)90205-1}
}

@article{Barra2000,
  author  = {Barra, F. and Gaspard, P.},
  title   = {On the level spacing distribution in quantum graphs},
  journal = {J. Stat. Phys.},
  volume  = {101},
  pages   = {283--319},
  year    = {2000},
  doi     = {10.1023/A:1026495012522}
}

@article{Pluhar2014,
  author  = {Pluha\v{r}, Z. and Weidenm\"uller, H. A.},
  title   = {Universal quantum graphs},
  journal = {Phys. Rev. Lett.},
  volume  = {112},
  pages   = {144102},
  year    = {2014},
  doi     = {10.1103/PhysRevLett.112.144102}
}

@article{Sokolov2015,
	author = {V. V. Sokolov and O. V. Zhirov},
	title = {Elastic enhancement factor: From mesoscopic systems to macroscopic analogous devices},
	journal = {Phys. Rev. E},
	volume = {91},
	pages = {052917},
	year = {2015},
	doi = {10.1103/PhysRevE.91.052917}
}

@article{Lawniczak2015,
	author = {M. \L{}awniczak and M. Bia\l{}ous and V. Yunko and S. Bauch and L. Sirko},
	title = {Experimental investigation of the elastic enhancement factor in a transient region between regular and chaotic dynamics},
	journal = {Phys. Rev. E},
	volume = {91},
	pages = {032925},
	year = {2015},
	doi = {10.1103/PhysRevE.91.032925}
}

@book{BerkolaikoKuchment2013,
	author    = {G. Berkolaiko and P. Kuchment},
	title     = {Introduction to Quantum Graphs},
	series    = {Mathematical Surveys and Monographs},
	volume    = {186},
	publisher = {American Mathematical Society},
	address   = {Providence, RI},
	year      = {2013},
	doi       = {10.1090/surv/186}
}

@article{Lawniczak2020,
	author    = {M. {\L}awniczak and B. {van Tiggelen} and L. Sirko},
	title     = {Experimental investigation of distributions of the off-diagonal elements of the scattering matrix and {W}igner's $\hat{K}$ matrix for networks with broken time reversal invariance},
	journal   = {Phys. Rev. E},
	volume    = {102},
	pages     = {052214},
	year      = {2020},
	doi       = {10.1103/PhysRevE.102.052214}
}

@book{MahauxWeidenmuller1969,
  author    = {C. Mahaux and H. A. Weidenm\"uller},
  title     = {Shell-Model Approach to Nuclear Reactions},
  publisher = {North-Holland},
  address   = {Amsterdam},
  year      = {1969}
}

@article{Lawniczak2018,
  title = {Missing-level statistics and analysis of the power spectrum of level fluctuations of three-dimensional chaotic microwave cavities},
  author = {M. \L{}awniczak and M. Bia\l{}ous and V. Yunko and S. Bauch and L. Sirko},
  journal = {Phys. Rev. E},
  volume = {98},
  pages = {012206},
  year = {2018},
  doi = {10.1103/PhysRevE.98.012206}
}

@article{Exner2018,
  author  = {P. Exner and M. Tater},
  title   = {Quantum graphs with vertices of a preferred orientation},
  journal = {Phys. Lett. A},
  volume  = {382},
  pages   = {283--287},
  year    = {2018},
  doi     = {10.1016/j.physleta.2017.11.028}
}

@article{MadrasSokal1988,
  author  = {N. Madras and A. D. Sokal},
  title   = {The pivot algorithm: {A} highly efficient {Monte Carlo} method for the self-avoiding walk},
  journal = {J. Stat. Phys.},
  volume  = {50},
  pages   = {109--186},
  year    = {1988},
  doi     = {10.1007/BF01022990}
}

@book{DavisonHinkley1997,
  author    = {A. C. Davison and D. V. Hinkley},
  title     = {Bootstrap Methods and Their Application},
  publisher = {Cambridge University Press},
  address   = {Cambridge},
  series    = {Cambridge Series in Statistical and Probabilistic Mathematics},
  volume    = {1},
  year      = {1997},
  doi       = {10.1017/CBO9780511802843}
}

@article{Holm1979,
  author  = {S. Holm},
  title   = {A simple sequentially rejective multiple test procedure},
  journal = {Scand. J. Stat.},
  volume  = {6},
  pages   = {65--70},
  year    = {1979},
  url     = {https://www.jstor.org/stable/4615733}
}

@article{Jaiswal2019,
  author  = {A. B. Jaiswal and A. Pandey and R. Prakash},
  title   = {Universality classes of quantum chaotic dissipative systems},
  journal = {Europhys. Lett.},
  volume  = {127},
  pages   = {30004},
  year    = {2019},
  doi     = {10.1209/0295-5075/127/30004}
}

@article{Akemann2022,
  author  = {G. Akemann and A. Mielke and P. P{\"a}{\ss}ler},
  title   = {Spacing distribution in the two-dimensional {C}oulomb gas: Surmise and symmetry classes of non-{H}ermitian random matrices at noninteger $\beta$},
  journal = {Phys. Rev. E},
  volume  = {106},
  pages   = {014146},
  year    = {2022},
  doi     = {10.1103/PhysRevE.106.014146}
}

@article{Akemann2026,
  author        = {G. Akemann and G. Angermann and N. Ayg{\"u}n and A. Mielke and P. P{\"a}{\ss}ler and C. Raitzig and T. Winkler},
  title         = {Three non-{H}ermitian random matrix universality classes of complex edge statistics: Spacing ratios and distributions},
  journal       = {J. Phys. A},
  volume        = {59},
  pages         = {255201},
  year          = {2026},
  doi           = {10.1088/1751-8121/ae777d}
}

@article{Oganesyan2007,
  author  = {V. Oganesyan and D. A. Huse},
  title   = {Localization of interacting fermions at high temperature},
  journal = {Phys. Rev. B},
  volume  = {75},
  pages   = {155111},
  year    = {2007},
  doi     = {10.1103/PhysRevB.75.155111}
}

@article{Li2021,
  author  = {J. Li and T. Prosen and A. Chan},
  title   = {Spectral statistics of non-{H}ermitian matrices and dissipative quantum chaos},
  journal = {Phys. Rev. Lett.},
  volume  = {127},
  pages   = {170602},
  year    = {2021},
  doi     = {10.1103/PhysRevLett.127.170602}
}

@article{Atas2013,
  author  = {Y. Y. Atas and E. Bogomolny and O. Giraud and G. Roux},
  title   = {Distribution of the ratio of consecutive level spacings in random matrix ensembles},
  journal = {Phys. Rev. Lett.},
  volume  = {110},
  pages   = {084101},
  year    = {2013},
  doi     = {10.1103/PhysRevLett.110.084101}
}

@article{Fyodorov1997,
  author  = {Y. V. Fyodorov and B. A. Khoruzhenko and H.-J. Sommers},
  title   = {Almost-{H}ermitian random matrices: Crossover from {W}igner-{D}yson to {G}inibre eigenvalue statistics},
  journal = {Phys. Rev. Lett.},
  volume  = {79},
  pages   = {557--560},
  year    = {1997},
  doi     = {10.1103/PhysRevLett.79.557}
}

@article{Fyodorov1998,
  author  = {Y. V. Fyodorov and H.-J. Sommers and B. A. Khoruzhenko},
  title   = {Universality in the random matrix spectra in the regime of weak non-{H}ermiticity},
  journal = {Ann. Inst. Henri Poincar{\'e}, Phys. Th{\'e}or.},
  volume  = {68},
  pages   = {449--489},
  year    = {1998},
  url     = {http://www.numdam.org/item/AIHPA_1998__68_4_449_0/}
}

@article{FyodorovSommers1997,
  author  = {Y. V. Fyodorov and H.-J. Sommers},
  title   = {Statistics of resonance poles, phase shifts and time delays in quantum chaotic scattering: Random matrix approach for systems with broken time-reversal invariance},
  journal = {J. Math. Phys.},
  volume  = {38},
  pages   = {1918--1981},
  year    = {1997},
  doi     = {10.1063/1.531919}
}

@article{Sommers1999,
  author  = {H.-J. Sommers and Y. V. Fyodorov and M. Titov},
  title   = {$S$-matrix poles for chaotic quantum systems as eigenvalues of complex symmetric random matrices: From isolated to overlapping resonances},
  journal = {J. Phys. A},
  volume  = {32},
  pages   = {L77--L85},
  year    = {1999},
  doi     = {10.1088/0305-4470/32/5/003}
}

@article{Kottos2000,
  author    = {T. Kottos and U. Smilansky},
  title     = {Chaotic scattering on graphs},
  journal   = {Phys. Rev. Lett.},
  volume    = {85},
  pages     = {968--971},
  year      = {2000},
  doi       = {10.1103/PhysRevLett.85.968}
}

@article{Gnutzmann2013,
  author    = {S. Gnutzmann and H. Schanz and U. Smilansky},
  title     = {Topological resonances in scattering on networks (graphs)},
  journal   = {Phys. Rev. Lett.},
  volume    = {110},
  pages     = {094101},
  year      = {2013},
  doi       = {10.1103/PhysRevLett.110.094101}
}

@misc{Lu2024,
  author  = {J. Lu and T. Hofmann and H.-J. St{\"o}ckmann and U. Kuhl},
  title   = {Non-{W}eyl behavior induced by superradiance: A microwave graph study},
  eprint = {2406.11606},
  year = {2024},
  archivePrefix = {arXiv}
}

@article{PorterThomas1956,
  author  = {Porter, C. E. and Thomas, R. G.},
  title   = {Fluctuations of nuclear reaction widths},
  journal = {Phys. Rev.},
  volume  = {104},
  pages   = {483--491},
  year    = {1956},
  doi     = {10.1103/PhysRev.104.483}
}

@article{KottosSchanz2004,
  author  = {T. Kottos and H. Schanz},
  title   = {Statistical properties of resonance widths for open quantum graphs},
  journal = {Waves Random Media},
  volume  = {14},
  pages   = {S91--S105},
  year    = {2004},
  doi     = {10.1088/0959-7174/14/1/013}
}

@article{FyodorovKhoruzhenko1999,
  author  = {Y. V. Fyodorov and B. A. Khoruzhenko},
  title   = {Systematic analytical approach to correlation functions of resonances in quantum chaotic scattering},
  journal = {Phys. Rev. Lett.},
  volume  = {83},
  pages   = {65--68},
  year    = {1999},
  doi     = {10.1103/PhysRevLett.83.65}
}

@article{FyodorovSommers2003,
  author  = {Y. V. Fyodorov and H.-J. Sommers},
  title   = {Random matrices close to {H}ermitian or unitary: Overview of methods and results},
  journal = {J. Phys. A},
  volume  = {36},
  pages   = {3303--3347},
  year    = {2003},
  doi     = {10.1088/0305-4470/36/12/326}
}

@misc{FyodorovSavin2026,
  author        = {Y. V. Fyodorov and D. V. Savin},
  title         = {Random matrix theory for chaotic wave scattering and transport},
  eprint        = {2606.10957},
  archivePrefix = {arXiv},
  year          = {2026},
  note          = {Chapter in \textit{Comprehensive Quantum Mechanics}, Quantum Chaos volume, edited by S. Gnutzmann and K. {\.Z}yczkowski (Elsevier, to be published)}
}

@article{Moldauer1967,
  author  = {P. A. Moldauer},
  title   = {Unitary models of nuclear resonance reactions},
  journal = {Phys. Rev.},
  volume  = {157},
  pages   = {907--921},
  year    = {1967},
  doi     = {10.1103/PhysRev.157.907}
}

@article{Simonius1974,
  author  = {M. Simonius},
  title   = {Unitarity and the energy averaged {S}-matrix},
  journal = {Phys. Lett. B},
  volume  = {52},
  pages   = {279--281},
  year    = {1974},
  doi     = {10.1016/0370-2693(74)90040-9}
}

@article{Che2022,
  author  = {J. Che and X. Zhang and W. Zhang and B. Dietz and G. Chai},
  title   = {Fluctuation properties of the eigenfrequencies and scattering matrix of closed and open unidirectional graphs with chaotic wave dynamics},
  journal = {Phys. Rev. E},
  volume  = {106},
  pages   = {014211},
  year    = {2022},
  doi     = {10.1103/PhysRevE.106.014211}
}

@article{Chen2021,
  author  = {L. Chen and S. M. Anlage and Y. V. Fyodorov},
  title   = {Statistics of complex {W}igner time delays as a counter of {$S$}-matrix poles: Theory and experiment},
  journal = {Phys. Rev. Lett.},
  volume  = {127},
  pages   = {204101},
  year    = {2021},
  doi     = {10.1103/PhysRevLett.127.204101}
}

@article{BayleyHammersley1946,
  author  = {Bayley, G. V. and Hammersley, J. M.},
  title   = {The ``effective'' number of independent observations in an autocorrelated time series},
  journal = {Suppl. J. R. Stat. Soc.}, 
  volume = {8}, 
  pages = {184--197}, 
  year = {1946},
  doi     = {10.2307/2983560}
}

@book{Pozar2011,
  author    = {D. M. Pozar},
  title     = {Microwave Engineering},
  edition   = {4th},
  publisher = {Wiley},
  address   = {Hoboken, NJ},
  year      = {2012}
}

@article{Bothner2024,
  author  = {T. Bothner and A. Little},
  title   = {The complex elliptic {G}inibre ensemble at weak non-{H}ermiticity: Bulk spacing distributions},
  journal = {J. Phys. A},
  volume  = {57},
  pages   = {255201},
  year    = {2024},
  doi     = {10.1088/1751-8121/ad508b}
}

\end{document}